\documentclass[aps,prb,reprint,floatfix,superscriptaddress,amsmath,amssymb,nobibnotes,nofootinbib]{revtex4-2}
\usepackage[T1]{fontenc}
\usepackage{lmodern}
\usepackage{amsthm,mathtools}
\usepackage{graphicx,microtype,booktabs,array}
\usepackage{tikz}
\usetikzlibrary{arrows.meta,plotmarks}
\definecolor{pathink}{HTML}{1C4967}
\definecolor{markink}{HTML}{A34320}
\definecolor{baseink}{HTML}{667887}
\definecolor{linkink}{HTML}{125C64}
\usepackage[colorlinks=true,linkcolor=linkink,citecolor=linkink,urlcolor=linkink]{hyperref}
\hypersetup{pdftitle={Nonlocal unitary symmetries and spectral multiplicities of the open colorless Motzkin chain},
  pdfauthor={Pramod Padmanabhan, Debi Prasad Mohapatra, and Vladimir Korepin},bookmarksnumbered=true}
\newtheorem{lemma}{Lemma}[section]
\newtheorem{proposition}[lemma]{Proposition}
\newtheorem{theorem}[lemma]{Theorem}
\newcommand{\ket}[1]{\lvert #1\rangle}
\newcommand{\bra}[1]{\langle #1\rvert}
\newcommand{\HH}{\mathcal H}
\newcommand{\CC}{\mathcal C}
\newcommand{\A}{\mathcal A}
\newcommand{\id}{\mathbf 1}
\newcommand{\HM}{H_{\mathrm M}}
\newcommand{\HB}{H_{\mathrm{bulk}}}
\newcommand{\Hend}{H_{\partial}}
\newcommand{\Sz}{S^z_{\mathrm{tot}}}
\newcommand{\red}{\operatorname{red}}
\newcommand{\emptyword}{\varepsilon}
\newcommand{\marked}[1]{{\color{markink}\mathbf{#1}}}
\newcommand{\arxiv}[1]{\mbox{\href{https://arxiv.org/abs/#1}{arXiv:#1}}}
\renewcommand{\arraystretch}{1.09}

\newcommand{\twostep}[4]{%
  \begin{scope}[shift={(#1,0)}]
    \draw[baseink!50,thin] (0,0)--(2,0);
    \draw[pathink,line width=1.2pt,line join=round] (0,0)--(1,#2)--(2,#3);
    \foreach \x/\y in {0/0,1/#2,2/#3}
      \fill[pathink] (\x,\y) circle (1.45pt);
    \node at (1,-1.65) {\(#4\)};
  \end{scope}}
\newcommand{\movepanel}[7]{%
  \begin{tikzpicture}[x=4.45mm,y=5mm,font=\small,inner sep=1.4pt]
    \node at (2.85,1.78) {\(#1\)};
    \twostep{0}{#2}{#3}{#4}
    \draw[{Latex[length=1.25mm]}-{Latex[length=1.25mm]},semithick]
       (2.20,0)--(3.50,0);
    \twostep{3.7}{#5}{#6}{#7}
  \end{tikzpicture}}

\begin{document}

\title{Nonlocal unitary symmetries and spectral multiplicities\texorpdfstring{\\}{ }of the open colorless Motzkin chain}

\author{Pramod Padmanabhan}
\email{pramod23phys@gmail.com}
\affiliation{Department of Physics, School of Basic Sciences, Indian Institute of Technology Bhubaneswar, Bhubaneswar 752050, India}

\author{Debi Prasad Mohapatra}
\email{dpmohapatra47@gmail.com}
\affiliation{Department of Physics, School of Basic Sciences, Indian Institute of Technology Bhubaneswar, Bhubaneswar 752050, India}

\author{Vladimir Korepin}
\email{vladimir.korepin@stonybrook.edu}
\affiliation{C. N. Yang Institute for Theoretical Physics, Stony Brook University, Stony Brook, New York 11794, USA}

\begin{abstract}
We identify nonlocal unitary symmetries of the open spin-one
Motzkin chain that relate eigenstates with different magnetizations.
In the path representation, the sequence of unmatched up and down
steps labels mutually orthogonal invariant sectors. With both
boundary terms present, unitary rotations among equivalent sectors
give rise to two commuting angular momentum algebras. We construct
their generators and derive the spectral multiplicities associated
with singlets, doublets and higher spin multiplets.
We reconstruct the full spectrum by diagonalizing one smaller matrix
for each family of equivalent sectors. The number of matrices is
twice the chain length. For a fixed number of sites outside the
unmatched sequence, at most two matrices suffice, each of polynomial
dimension in the chain length. We solve the first two cases
analytically. When every step is unmatched, the boundaries alone
determine the energies of the frozen product states. When all but
one step are unmatched, a single flat step moves along the chain.
We determine all energies, eigenstates and multiplicities within
this family and identify states localized at the ends.
\end{abstract}

\maketitle

\section{Introduction}\label{sec:intro}

The open spin-1 Motzkin chain has a frustration-free Hamiltonian
with a unique ground state. We represent the local spin states
by the steps \(u\) (up), \(d\) (down) and \(f\) (flat). The ground
state is an equal superposition of all paths that start and end
at height zero and never go below it~\cite{BCMNS}. In enumerative
combinatorics these are the \emph{Motzkin paths}~\cite{StanleyEC}.
On \(L\) sites their number is the \(L\)-th Motzkin number~\cite{DS}.
The half-chain entanglement
entropy of this state grows logarithmically with
\(L\)~\cite{BCMNS,Movassagh}. Giving each matched pair of up and
down steps a choice of two or more colors changes this growth to
\(\sqrt L\)~\cite{MS,MGM}. Both chains are gapless and hence lie
outside the scope of the area law for gapped one-dimensional
systems, which bounds the entropy independently of the chain
length~\cite{Hastings}.

The spin-\(1/2\) counterpart of the Motzkin chain is the Fredkin
chain~\cite{DSBTK,SKFredkin}. On an even number of sites its ground
state is an equal superposition of \emph{Dyck paths}, which are
Motzkin paths without flat steps. Here too the entropy grows
logarithmically in the colorless chain and as \(\sqrt L\) in its
colored extensions~\cite{SKFredkin}. For both models, the path
description also gives access to the R\'enyi entropies~\cite{SKRenyi}
and the mutual information between distant intervals~\cite{DellAnna}.
After a local quench, the spread of correlations depends on the
number of colors and on the spin component measured~\cite{DSBTK,DBT}.

The relative weights of the paths matter as well. Giving greater
weight to paths with a larger area beneath them can make the entropy
grow linearly with \(L\) in both colored models~\cite{ZAK,SUZKKK}.
In this regime, the Fredkin gap is at most exponentially small in
\(L\)~\cite{UK}. Favoring paths of smaller area opens a spectral gap
in the Motzkin chain~\cite{BDTK,ALM,WL}. Extensions based on symmetric
inverse semigroups illustrate how changing the allowed paths affects
the ground-state entanglement~\cite{SP,SPK,PSK}.

What can the paths tell us about excited states? Numerical studies
of the two undeformed chains reveal unusually slow low-energy
dynamics~\cite{CFW}. In the spin-\(1/2\) Fredkin chain, the motion
of two unmatched spins helps explain this slow relaxation~\cite{ABSlow}.
The low-lying levels have also been followed away from the
frustration-free point~\cite{ABDeform}. For both periodic chains,
a conserved charge built from matched steps gives an upper bound of
order \(L^{-5/2}\) on the gap~\cite{MSGV}.

Much less is known about the rest of the spectrum of the open
spin-1 Motzkin chain. One approach is to look for integrable limits.
Suppressing the local move \(ff\leftrightarrow ud\) that creates or
removes a peak gives the free Motzkin chain, which is integrable
with periodic boundary conditions~\cite{SalPK}. Subsequent work
gave a Lax pair for the open free chain~\cite{TSHK} and a functional
Bethe ansatz solution for the periodic free chain~\cite{HSK}.
With all three moves present, the periodic chain admits no
nontrivial local conserved charges of range
\(3\leq r\leq L/2\)~\cite{Fan,SW}.

This leaves open the possibility of nonlocal symmetries. For the
periodic chain, a pair of nonlocal ladder operators was proposed
to connect ground states whose magnetizations differ by one.
The operators were conjectured to commute with the Hamiltonian
and to generate the Lie algebra
\(C_L\simeq\mathfrak{sp}_{2L}\)~\cite{Pronko}. The predicted
ground-state degeneracy of \(2L+1\), with one state for each
magnetization, was subsequently proved~\cite{SW}. In the periodic
colored chain, the cyclic order of unmatched colors provides a
classification of the ground states and leads to exact spin-wave
excitations for configurations with one flat step~\cite{SKB}.

How much of the spectrum of the open colorless Motzkin chain
can we determine from its paths? The sequence \(d^pu^q\) of
\(p\) unmatched downs and \(q\) unmatched ups, which we call the
\emph{reduced word}, labels the connected sectors of the
Hamiltonian~\cite{BCMNS}. The same classification has been used
to study Hilbert space fragmentation in deformed Motzkin
chains~\cite{RP}. The reduced length \(k=p+q\) is a nonlocal
conserved charge~\cite{MM}. With the right boundary projector
omitted, all sectors with \(p>0\) at fixed \(k\) have identical
spectra~\cite{BCMNS}. Which equivalences survive when both
boundary projectors are present?

We construct a common path basis in which the bulk Hamiltonian
acts identically on all \(k+1\) sectors at fixed \(k\). For the
full open chain, reflection combined with spin inversion pairs
eigenstates in the \(d^k\) and \(u^k\) sectors into doublets for \(k>0\).
For \(k\geq2\), the \(k-1\) sectors with \(p,q>0\) have identical
Hamiltonian matrices. Each eigenvector of their common matrix
gives a spin-\((k-2)/2\) multiplet. We construct the nonlocal
\(SU(2)\times SU(2)\) symmetry acting on these doublets and
multiplets and show how it arises from independent \(U(2)\) and
\(U(k-1)\) rotations of equivalent sectors. Thus \(2L\) smaller
matrices suffice to reconstruct the spectrum of the
\(3^L\times3^L\) Hamiltonian.

How does this help us find exact eigenstates? Let \(s=L-k\)
count the sites outside the reduced word. At fixed \(s\), the
symmetries reduce \(L-s+1\) sectors to at most two eigenvalue
problems. Counting paths gives their common dimension
\(D_{L,L-s}\sim L^s/s!\) as \(L\) grows. Solving one representative
gives the eigenstates in every sector of its family. For
\(s=0\) we obtain \(L+1\) frozen product states. For \(s=1\)
we solve for the motion of a single flat step and obtain all
\(L^2\) eigenstates at \(k=L-1\) for \(L\geq2\).

The paper has two parts. In the first, Sections~\ref{sec:prelim}--\ref{sec:common},
we develop the path description, identify the invariant sectors
and derive the spectral multiplicities guaranteed by symmetry.
We quantify the reduction by comparing the dimensions of the
representative matrices with that of the full Hamiltonian.

In the second part we apply these results to the spectrum.
Section~\ref{sec:one-flat} gives the exact spectrum of a single
flat step, including states bound to the ends. The lowest energy at
\(k=L-1\) tends to \(1/3\) as \(L\) grows, whereas the gap of
the full chain vanishes~\cite{BCMNS}. Section~\ref{sec:six-site}
tests the solution and reconstructs the six-site spectrum from
twelve matrices. Section~\ref{sec:hidden-su2} gives the symmetry
generators and their action on the eigenstates. We conclude in
Section~\ref{sec:conclusion}. Appendices~\ref{app:dimensions}--\ref{app:bulk-ladder}
give the counting and scaling arguments, the one-flat solution,
the six-site eigenstates at \(E=2\) and the normalization of the
ladder operators, respectively.

\section{Preliminaries}\label{sec:prelim}
We begin by describing the Hilbert space for the colorless Motzkin's spin chain
and the local moves that make up the Hamiltonian density of this system.
We then represent spin configurations as words and ask what remains
``frozen'' under these local moves. To understand this, we introduce the notion
of balanced Motzkin words and the matching of up and down steps. These
concepts help separate a word into balanced blocks and unmatched letters.
The blocks can change and the unmatched letters can move, but the latter's
sequence is fixed. Then distinct sequences of unmatched letters label mutually
orthogonal invariant sectors of the Hamiltonian.

\subsection{The colorless Motzkin Hamiltonian}\label{sec:model}

Consider an open chain of \(L\) spin-1 degrees of freedom with Hilbert space
\(\HH_L=(\mathbb C^3)^{\otimes L}\).
We denote the basis on each site by \(\ket{u},\ket{f},\ket{d}\), the orthonormal eigenstates of \(S^z\),  
with eigenvalues \(s(u)=1\), \(s(f)=0\) and \(s(d)=-1\), respectively. A word \(w=w_1\cdots w_L\) in the alphabet \(\A=\{u,f,d\}\) labels the product state
\begin{equation}\label{eq:word}
  \ket{w}=\ket{w_1}\otimes\cdots\otimes\ket{w_L}.
\end{equation}
For example, \(\ket{ufdduf}=\ket{u}\otimes\ket{f}\otimes\ket{d}\otimes
\ket{d}\otimes\ket{u}\otimes\ket{f}\). We use juxtaposition for concatenation
and \(a^r\) for \(r\) successive copies of the letter \(a\).

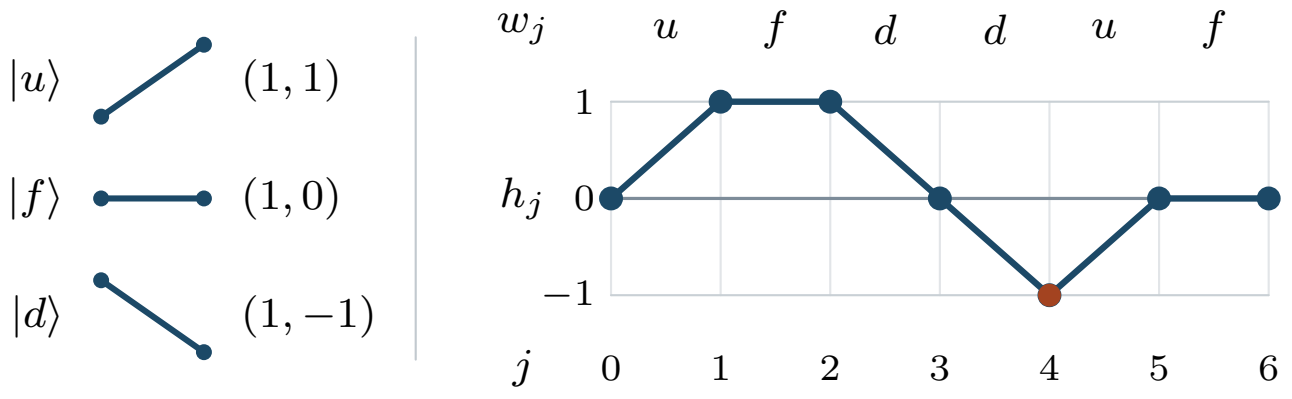
\begin{figure}[!htbp]
\centering
\begin{tikzpicture}[font=\footnotesize,x=.68cm,y=.82cm,inner sep=1.6pt,line cap=round,line join=round]
  \foreach \letter/\rise/\level in {u/1/.95,f/0/0,d/-1/-.95}{
    \node[anchor=east] at (0,\level) {\(\ket{\letter}\)};
    \draw[pathink,line width=1.15pt]
      (.27,{\level-.29*\rise}) -- (1.27,{\level+.29*\rise});
    \fill[pathink] (.27,{\level-.29*\rise}) circle (1.5pt);
    \fill[pathink] (1.27,{\level+.29*\rise}) circle (1.5pt);
    \node[anchor=west] at (1.54,\level) {\((1,\rise)\)};
  }
  \draw[baseink!40,thin] (3.33,-1.30)--(3.33,1.30);
  \begin{scope}[shift={(5.23,0)},x=.725cm,y=.64cm]
    \foreach \j in {0,...,6}{
      \draw[baseink!19,thin] (\j,-1)--(\j,1);
      \node[font=\scriptsize] at (\j,-1.75) {\(\j\)};
    }
    \foreach \h in {-1,0,1}{
      \draw[baseink!35,thin] (0,\h)--(6,\h);
      \node[anchor=east,font=\scriptsize] at (-.06,\h) {\(\h\)};
    }
    \draw[baseink!85,semithick] (0,0)--(6,0);
    \node at (-.80,0) {\(h_j\)};
    \node at (-.80,1.75) {\(w_j\)};
    \node at (-.80,-1.75) {\(j\)};
    \foreach \j/\letter in {1/u,2/f,3/d,4/d,5/u,6/f}
      \node at (\j-.5,1.75) {\(\letter\)};
    \draw[pathink,line width=1.2pt]
      plot[mark=*,mark size=1.65pt] coordinates
        {(0,0) (1,1) (2,1) (3,0) (4,-1) (5,0) (6,0)};
    \fill[markink] (4,-1) circle (2.15pt);
  \end{scope}
\end{tikzpicture}
\caption{The three single-site states and the path for \(\ket{ufdduf}\).
The two consecutive downs take the path from height \(1\) to \(0\) and then
to \(-1\). The next up brings it back to zero.}
\label{fig:wordpath}
\end{figure}

Each word also describes a path in the plane. Starting at the origin,
we read from left to right and take a step \((1,1)\) for \(u\) (up),
\((1,0)\) for \(f\) (flat) and \((1,-1)\) for \(d\) (down). All \(3^L\) paths are
allowed, including those that visit negative heights, as in Fig.~\ref{fig:wordpath}.

After the first \(j\) sites the path reaches the point \((j,h_j(w))\).
Its \emph{height} is
\begin{equation}\label{eq:height}
  h_0(w)=0,\qquad h_j(w)=\sum_{\ell=1}^{j}s(w_\ell),\qquad 1\leq j\leq L.
\end{equation}
We call \(h_1(w),\ldots,h_L(w)\) the \emph{successive heights} of \(w\).
The final height \(h_L(w)\) is the \emph{magnetization} of the word.
Writing \(N_a(w)\) for the number of occurrences of \(a\), we have
\begin{equation}\label{eq:mag}
 \begin{gathered}
  \Sz\ket{w}=h_L(w)\ket{w},\quad
   \Sz=\sum_{i=1}^L S_i^z,\\
  h_L(w)=N_u(w)-N_d(w).
 \end{gathered}
\end{equation}
In Fig.~\ref{fig:wordpath} the successive heights are \(1,1,0,-1,0,0\),
so \(ufdduf\) has zero magnetization.

Next we move to the Hamiltonian.
We use the projector normalization of the spin-1 Motzkin Hamiltonian
of Bravyi \emph{et al.}~\cite{BCMNS}. With \(P_i^a=(\ket a\bra a)_i\), the
bulk and boundary contributions are
\begin{equation}\label{eq:ham}
 \begin{aligned}
  \HM&=\HB+\Hend,\\
  \HB&=\sum_{i=1}^{L-1}(U_i+D_i+F_i),\\
  \Hend&=P_1^d+P_L^u.
 \end{aligned}
\end{equation}
The three operators on the bond \((i,i+1)\) are
\begin{equation}\label{eq:bonds}
 \begin{aligned}
 U_i&=\tfrac12\big[(\ket{uf}-\ket{fu})(\bra{uf}-\bra{fu})\big]_{i,i+1},\\
 D_i&=\tfrac12\big[(\ket{df}-\ket{fd})(\bra{df}-\bra{fd})\big]_{i,i+1},\\
 F_i&=\tfrac12\big[(\ket{ff}-\ket{ud})(\bra{ff}-\bra{ud})\big]_{i,i+1}.
 \end{aligned}
\end{equation}
\par

\begin{figure}[!htbp]
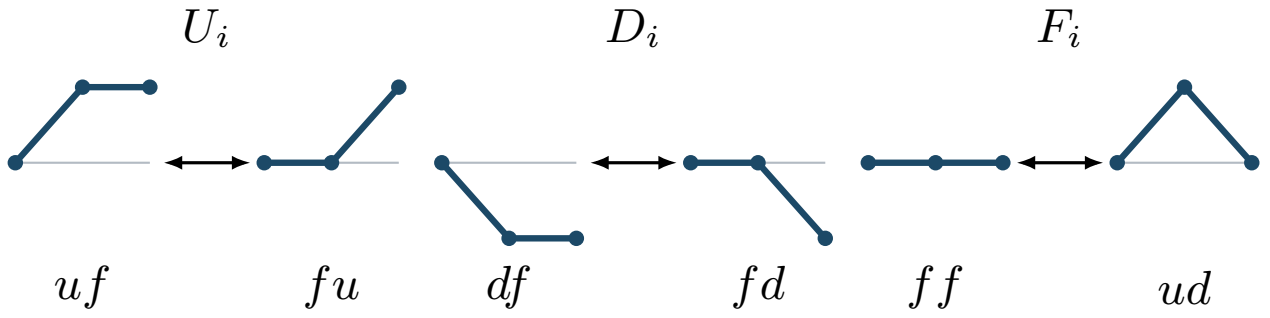

\centering
\movepanel{U_i}{1}{1}{uf}{0}{1}{fu}\hfil
\movepanel{D_i}{-1}{-1}{df}{0}{-1}{fd}\hfil
\movepanel{F_i}{0}{0}{ff}{1}{0}{ud}
\caption{The three two-site moves. Each path starts at the same reference
height within a panel. The first two moves translate a flat past an up or a
down. The third interchanges two flats with a peak. The two endpoints remain
fixed in every move.}\label{fig:moves}
\end{figure}

\noindent
The identity on all other sites is understood. The factor \(1/2\) normalizes
each rank-one projector, since the two states in each difference are
orthogonal and have unit norm.
Suppressing the spectator sites and the bond index, we obtain the actions of these operators,
\begin{equation}\label{eq:actions}
 \begin{aligned}
 U\ket{uf}&=\tfrac12(\ket{uf}-\ket{fu}),&
 U\ket{fu}&=\tfrac12(\ket{fu}-\ket{uf}),\\
 D\ket{df}&=\tfrac12(\ket{df}-\ket{fd}),&
 D\ket{fd}&=\tfrac12(\ket{fd}-\ket{df}),\\
 F\ket{ff}&=\tfrac12(\ket{ff}-\ket{ud}),&
 F\ket{ud}&=\tfrac12(\ket{ud}-\ket{ff}).
 \end{aligned}
\end{equation}
Each projector annihilates the other seven two-site basis states. On the
span of its two indicated words it has matrix
\(\tfrac12\bigl(\begin{smallmatrix}1&-1\\-1&1\end{smallmatrix}\bigr)\).
Its off-diagonal entries generate the moves in Fig.~\ref{fig:moves}.

The boundary projectors act diagonally,
\begin{equation}\label{eq:ends}
 P_1^d\ket w=\delta_{w_1,d}\ket w,\qquad
 P_L^u\ket w=\delta_{w_L,u}\ket w.
\end{equation}
The first two moves in Fig.~\ref{fig:moves} merely exchange adjacent
letters. The third, \(ff\leftrightarrow ud\), creates or removes one up and
one down together, implying that the net height is left unchanged. Thus all three operators preserve \(h_L=N_u-N_d\). The diagonal
boundary terms in \eqref{eq:ends} also preserve the magnetization. Hence
\[
 [\Sz,\HB]=[\Sz,\Hend]=0, \Rightarrow [\Sz,\HM]=0.
\]
The total magnetization \(\Sz\) generates a global \(U(1)\) symmetry of
the open chain~\cite[Sec.~II B]{Movassagh}. Rotating every spin through
the same angle \(\theta\) about the \(z\)-axis gives
\[
 R_z(\theta)\ket{w}=e^{-i\theta\Sz}\ket{w}
                  =e^{-i\theta h_L(w)}\ket{w}.
\]
Two basis states whose paths end at the same height therefore acquire
the same phase. 

The conservation of total magnetization allows us to decompose the Hilbert space into mutually orthogonal invariant sectors, each characterized by a fixed value of the magnetization. This simplifies the spectral problem, as we can diagonalize the Hamiltonian independently in each of these sectors. It is now natural to ask whether a further simplification is possible. In particular, can any two words with the same magnetization be transformed into one another by a sequence of local Motzkin moves? The answer is already negative for a chain of two sites. Consider the peak \(ud\) and the
valley \(du\) paths. Both have zero magnetization, yet
\begin{equation}\label{eq:valley}
 \begin{aligned}
  \HM\ket{ud}&=\tfrac12(\ket{ud}-\ket{ff}),\\
  \HM\ket{du}&=2\ket{du}\quad (L=2).
 \end{aligned}
\end{equation}
The down at the left end and the up at the right each contribute one unit
to the energy of \(du\). The peak \(ud\) can turn into \(ff\), whereas the
valley \(du\) admits no move at all. Thus, conservation of the total magnetization alone is insufficient to characterize the configurations connected by the local Motzkin moves. To understand what distinguishes these configurations, we shall examine the geometrical properties of their associated paths.

\subsection{Balanced Motzkin words}\label{sec:balanced}
The paths \(ud\) and \(du\) both return to height zero. The first stays
at or above its starting height, whereas the second falls below it at
the very first step. This distinction leads to the following definition.
A word \(w=w_1\cdots w_n\) is a \emph{balanced Motzkin word} if
\begin{equation}\label{eq:balanced}
  h_j(w)\geq0\quad(0\leq j\leq n),\qquad h_n(w)=0.
\end{equation}

To express these two conditions in terms of the letters of \(w\), imagine
reading the word from left to right and stopping after \(j\) letters.
The part read so far, \(w^{(j)}=w_1\cdots w_j\), is the \emph{prefix of
length \(j\)}. For example, the first three letters of \(ufudd\) form
the prefix \(ufu\). The letters \(fud\) also occur consecutively, but they start
at the second site and hence do not form a prefix. We set
\(w^{(0)}=\emptyword\), the empty word, and \(w^{(n)}=w\).

Each \(u\) raises the height by one, each \(d\) lowers it by one and
each \(f\) leaves it unchanged. Thus, using the counting notation
of \eqref{eq:mag}, we have
\[
   h_j(w)=N_u\bigl(w^{(j)}\bigr)-N_d\bigl(w^{(j)}\bigr).
\]
The first condition in \eqref{eq:balanced} therefore requires that
\emph{every prefix} contain at least as many ups as downs. This keeps
the path at or above its starting height. The second condition requires
equal numbers of ups and downs in the \emph{whole word}, so that the
path returns to its starting height. A shorter prefix may well contain
more ups than downs. We include the empty word \(\emptyword\) among
the balanced words, since its only height is \(h_0=0\).

\noindent
For \(w=ufudd\), the successive prefixes and their heights are
\[
\begin{array}{@{}lcccccc@{}}
\toprule
 j & 0 & 1 & 2 & 3 & 4 & 5\\
 w^{(j)} & \emptyword & u & uf & ufu & ufud & ufudd\\
\midrule
 N_u(w^{(j)}) & 0 & 1 & 1 & 2 & 2 & 2\\
 N_d(w^{(j)}) & 0 & 0 & 0 & 0 & 1 & 2\\
 h_j(w) & 0 & 1 & 1 & 2 & 1 & 0\\
\bottomrule
\end{array}
\]

\noindent
At the third site the prefix \(ufu\) contains two ups and no downs,
so the height is two. The last two downs bring the path back to zero
without ever taking it below zero. Thus \(ufudd\) is balanced.

Both conditions are needed to define a balanced word.
Consider first the word \(uddu\). Its two ups and two downs give
\(h_4=0\). However, the prefix \(udd\) contains one up and two downs,
so \(h_3=1-2=-1\). The last up restores the height to zero, but the
path has already crossed below its starting height.

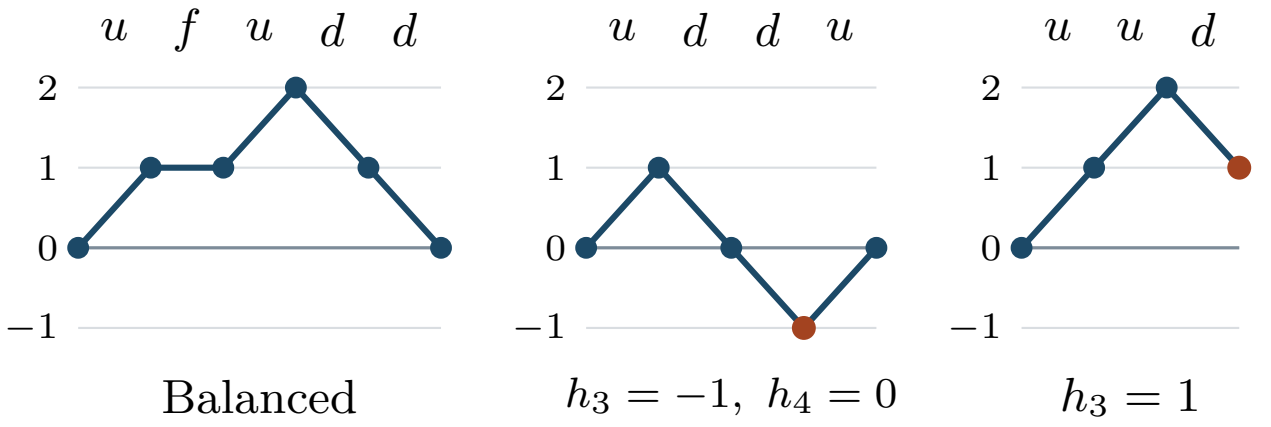
\begin{figure}[!htbp]
\centering
\begin{tikzpicture}[x=0.48cm,y=0.53cm,inner sep=1.5pt]
  \newcommand{\balanceaxes}[1]{%
    \foreach \h in {-1,0,1,2}{
      \draw[baseink!25,thin] (0,\h)--(#1,\h);
      \node[anchor=east,font=\scriptsize] at (-.15,\h) {\(\h\)};
    }
    \draw[baseink!85,semithick] (0,0)--(#1,0);
  }
  \newcommand{\balancepath}[2]{%
    \foreach \i/\a in {#1}
       \node[font=\small] at (\i-.5,2.72) {\(\a\)};
    \draw[pathink,line width=1.15pt,line join=round,line cap=round]
      plot[mark=*,mark size=1.48pt] coordinates {#2};
  }
  \begin{scope}
    \balanceaxes{5}
    \balancepath{1/u,2/f,3/u,4/d,5/d}{(0,0) (1,1) (2,1) (3,2) (4,1) (5,0)}
    \node[font=\small] at (2.5,-1.86) {Balanced};
  \end{scope}
  \begin{scope}[shift={(7,0)}]
    \balanceaxes{4}
    \balancepath{1/u,2/d,3/d,4/u}{(0,0) (1,1) (2,0) (3,-1) (4,0)}
    \fill[markink] (3,-1) circle (2.25pt);
    \node[font=\footnotesize] at (2,-1.86) {\(h_3=-1,\ h_4=0\)};
  \end{scope}
  \begin{scope}[shift={(13,0)}]
    \balanceaxes{3}
    \balancepath{1/u,2/u,3/d}{(0,0) (1,1) (2,2) (3,1)}
    \fill[markink] (3,1) circle (2.25pt);
    \node[font=\small] at (1.5,-1.86) {\(h_3=1\)};
  \end{scope}
\end{tikzpicture}
\caption{Each vertex gives the height of a prefix. The path for \(uddu\)
returns to zero after dipping below it. The path for \(uud\) stays
nonnegative but ends above zero.}\label{fig:balance}
\end{figure}

Now consider \(uud\). Its successive heights are \(1,2,1\).
Every prefix contains at least as many ups as downs, yet the entire
word has one more up than down. The path ends at \(h_3=1\).
Thus either condition in \eqref{eq:balanced} can hold without the other,
as illustrated in Fig.~\ref{fig:balance}.

Table~\ref{tab:balanced} gives further examples. In particular, \(udud\)
and \(uddu\) contain the same letters and both return to zero after the
first two steps. The third step takes \(udud\) up to height one and
\(uddu\) down to height \(-1\). Only the former is balanced.

\begin{table}[!htbp]
\centering
\caption{Examples of the two conditions in \eqref{eq:balanced}.
The common initial height \(h_0=0\) is omitted.}\label{tab:balanced}
\footnotesize
\setlength{\tabcolsep}{3.25pt}
\begin{tabular}{@{}c@{\quad}l@{\quad}l@{}}
\toprule
Word & Successive heights & Balanced Motzkin word?\\
\midrule
\(f\)     & \(0\)            & Yes\\
\(ud\)    & \(1,0\)          & Yes\\
\(du\)    & \(-1,0\)         & No, \(h_1<0\)\\
\(ufd\)   & \(1,1,0\)        & Yes\\
\(uudd\)  & \(1,2,1,0\)      & Yes\\
\(udud\)  & \(1,0,1,0\)      & Yes\\
\(uddu\)  & \(1,0,-1,0\)     & No, \(h_3<0\)\\
\(ufudd\) & \(1,1,2,1,0\)    & Yes\\
\(uud\)   & \(1,2,1\)        & No, \(h_3\ne0\)\\
\bottomrule
\end{tabular}
\end{table}

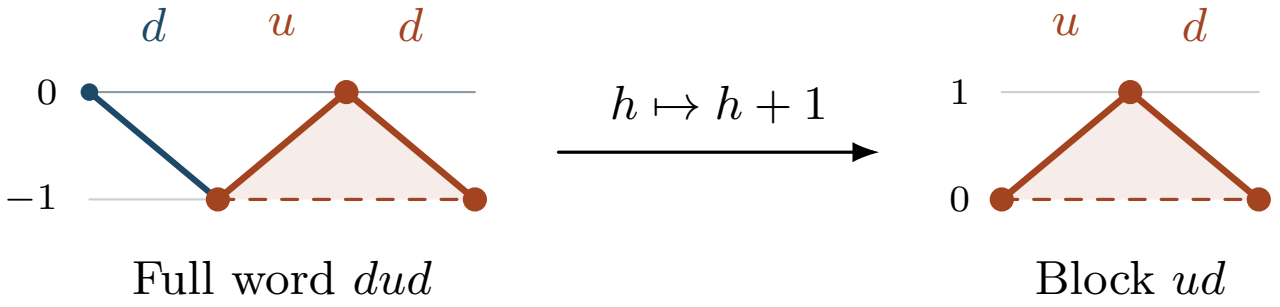
\begin{figure}[!htbp]
\centering
\begin{tikzpicture}[x=.85cm,y=.71cm,line join=round,line cap=round,font=\small]
  \newcommand{\blockpeak}{%
    \fill[markink!10] (0,0)--(1,1)--(2,0)--cycle;
    \draw[markink,dashed,semithick] (0,0)--(2,0);
    \draw[markink,line width=1.25pt]
      plot[mark=*,mark size=1.65pt] coordinates {(0,0) (1,1) (2,0)};
    \node[markink] at (.5,1.63) {\(u\)};
    \node[markink] at (1.5,1.63) {\(d\)};
  }
  \draw[baseink!75,thin] (0,1)--(3,1);
  \draw[baseink!35,thin] (0,0)--(1,0);
  \node[anchor=east,font=\scriptsize] at (-.11,1) {\(0\)};
  \node[anchor=east,font=\scriptsize] at (-.11,0) {\(-1\)};
  \draw[pathink,line width=1.15pt] (0,1)--(1,0);
  \fill[pathink] (0,1) circle (1.65pt);
  \node[pathink] at (.5,1.63) {\(d\)};
  \begin{scope}[shift={(1,0)}]
    \blockpeak
  \end{scope}
  \node at (1.5,-.73) {Full word \(dud\)};
  \draw[-{Latex[length=1.8mm]},semithick] (3.65,.44)--(6.15,.44)
    node[midway,above=2pt] {\(h\mapsto h+1\)};
  \begin{scope}[shift={(7.1,0)}]
    \draw[baseink!35,thin] (0,1)--(2,1);
    \node[anchor=east,font=\scriptsize] at (-.11,1) {\(1\)};
    \node[anchor=east,font=\scriptsize] at (-.11,0) {\(0\)};
    \blockpeak
    \node at (1,-.73) {Block \(ud\)};
  \end{scope}
\end{tikzpicture}
\caption{The shaded block \(ud\) starts at height \(-1\) in \(dud\).
It stays on or above the dashed line and returns to it. Taking this
line as height zero gives the balanced path on the right.}
\label{fig:embedded}
\end{figure}

We can also obtain balanced words within a longer word.
When we examine a consecutive block of letters, we measure heights
relative to the height at which the block begins. For example, in
Fig.~\ref{fig:embedded} the first \(d\) in \(d(ud)\) takes the path to
height \(-1\). The block \(ud\) then visits the heights \(-1,0,-1\),
including its starting point. Subtracting its starting height gives
\(0,1,0\). Hence this block is balanced even though the full word
\(dud\) is not.

\subsection{Matching and unmatched letters}\label{sec:matching}
We now introduce a matching rule to decide whether local moves in
Fig.~\ref{fig:moves} can transform one word into another. The words \(ud\)
and \(du\) both have zero magnetization, yet \(ud\) can turn into \(ff\)
while \(du\) admits no move. This suggests pairing an up with a
\emph{later} down. The two do not need to be adjacent, as the sequence
\(ufd\leftrightarrow fud\leftrightarrow fff\) illustrates.

In \(du\) the down has no earlier up and the up has no later down.
Therefore, both letters remain \emph{unmatched}. In
Section~\ref{sec:reduced} we shall show that two words of the same length
are connected precisely when their unmatched letters, read from left
to right, form the same sequence.

To uniquely specify the matching, consider \(u\) as an opening parentheses
and \(d\) as a closing parentheses. Scan the word from left to right,
keeping a list of available up positions, initially empty. On reading
\(u\), add its position to the list. On reading \(d\), pair it with
the most recent available up and remove that entry. If the list is
empty, leave the down unmatched. A flat leaves the list unchanged.
The ups still on the list at the end are unmatched.

For instance in \(uudd\), site 3 pairs with site 2 and site 4 with site 1, giving
the nested pairs \((2,3)\) and \((1,4)\). In \(duud\), the first down
has no partner. The last down pairs with the more recent up at site 3.
Only at the end of the scan do we know that the up at site 2 remains unmatched.

We now introduce an example, an eleven-site word, that we shall use throughout the paper to
illustrate the main ideas. Table~\ref{tab:matching} shows how the matching
rule applies at each site of this eleven-site word
\begin{equation}\label{eq:sample}
 w_\ast=u\,d\,d\,f\,d\,u\,u\,d\,d\,u\,f.
\end{equation}

The three matched pairs are \((1,2),(7,8),(6,9)\). The unmatched letters
are the downs at sites \(3,5\) and the up at site \(10\). We denote their
respective counts by \(p\) and \(q\), and write \(k=p+q\).
In this example \((p,q,k)=(2,1,3)\).

In Subsection~\ref{sec:balanced}, we characterized the balanced
Motzkin words in terms of the heights of their associated
paths. Can we recognize a balanced Motzkin word directly
from the matching procedure described above? To answer this question, let us examine how the list of
available ups changes as we traverse a word from left to
right. Each up increases the size of this list by one,
each matched down decreases it by one, and a flat leaves
it unchanged. These are precisely the changes in the
height of the associated path. Thus, as long as we have
not encountered an unmatched down, the height of the path
at any site is equal to the number of available ups at
that site. It follows that the first unmatched down occurs precisely
when the path falls below zero for the first time.
Furthermore, if all downs are matched, the final height
of the path is equal to the number of unmatched ups.
We can therefore express the two conditions in
\eqref{eq:balanced} entirely in terms of our matching
rule. A word is a balanced Motzkin word if and only if
all its ups and downs are matched.

\begin{table}[!htbp]
\centering
\caption{Available ups after each site of \(w_\ast\). The most recent up appears last.}\label{tab:matching}
\footnotesize
\setlength{\tabcolsep}{3.25pt}
\begin{tabular}{@{}cccl@{}}
\toprule
 Site \(j\)& Letter & Available up positions & Action at site \(j\)\\
\midrule
 1 & \(u\) & \([1]\)   & Add 1 to list\\
 2 & \(d\) & \([]\)    & Match \((1,2)\)\\
 3 & \(d\) & \([]\)    & Leave down unmatched\\
 4 & \(f\) & \([]\)    & Keep the list unchanged\\
 5 & \(d\) & \([]\)    & Leave down unmatched\\
 6 & \(u\) & \([6]\)   & Add 6 to list\\
 7 & \(u\) & \([6,7]\) & Add 7 to list\\
 8 & \(d\) & \([6]\)   & Match \((7,8)\)\\
 9 & \(d\) & \([]\)    & Match \((6,9)\)\\
10 & \(u\) & \([10]\)  & Add 10 to list\\
11 & \(f\) & \([10]\)  & Keep the list unchanged\\
\bottomrule
\end{tabular}
\end{table}

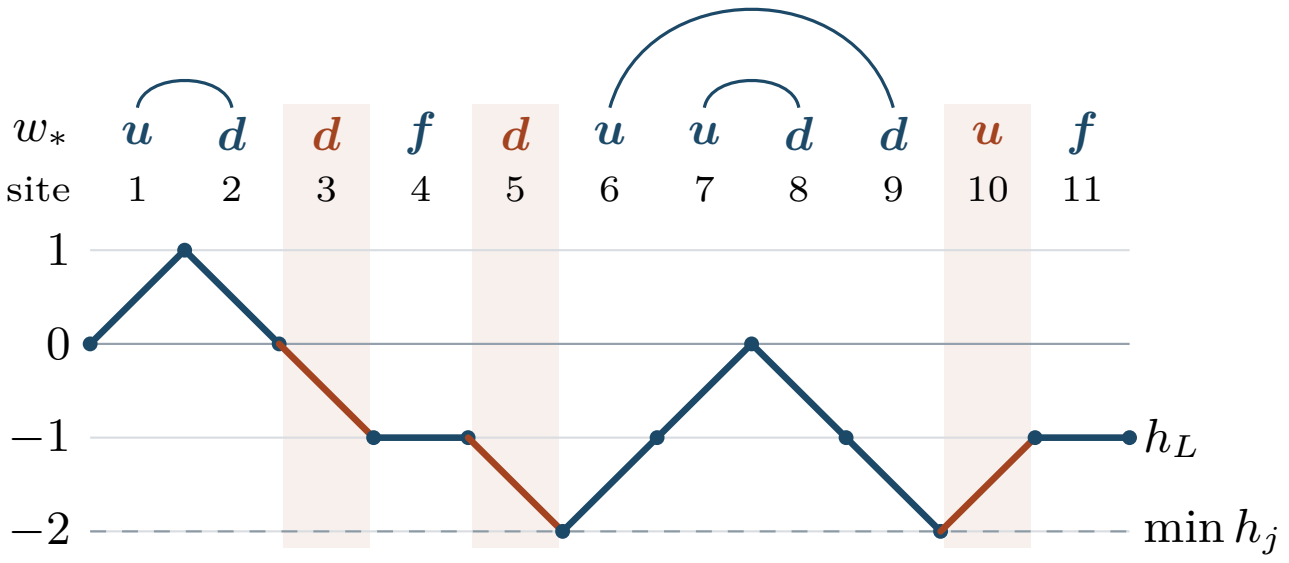
\begin{figure}[!htbp]
\centering
\begin{tikzpicture}[x=.625cm,y=.62cm,inner sep=1.7pt,>=Latex]
  \foreach \i in {3,5,10}
    \fill[markink!8] (\i-0.96,-2.17) rectangle (\i-0.04,2.56);
  \foreach \h in {-2,-1,0,1}{
    \draw[baseink!25,thin] (0,\h)--(11,\h);
    \node[anchor=east,font=\small] at (-.10,\h) {\(\h\)};
  }
  \draw[baseink!70] (0,0)--(11,0);
  \draw[baseink!75,dashed] (0,-2)--(11,-2);
  \foreach \i/\y/\z/\a in {1/0/1/u,2/1/0/d,3/0/-1/d,4/-1/-1/f,5/-1/-2/d,
        6/-2/-1/u,7/-1/0/u,8/0/-1/d,9/-1/-2/d,10/-2/-1/u,11/-1/-1/f}{
    \def\stepcol{pathink}
    \ifnum\i=3 \def\stepcol{markink}\fi
    \ifnum\i=5 \def\stepcol{markink}\fi
    \ifnum\i=10 \def\stepcol{markink}\fi
    \draw[\stepcol,line width=1.25pt,line cap=round] (\i-1,\y)--(\i,\z);
    \fill[pathink] (\i,\z) circle (1.4pt);
    \node[\stepcol] at (\i-.5,2.25) {\(\boldsymbol{\a}\)};
    \node[font=\scriptsize] at (\i-.5,1.65) {\(\i\)};
  }
  \fill[pathink] (0,0) circle (1.4pt);
  \node[anchor=east] at (-.1,2.25) {\(w_\ast\)};
  \node[anchor=east,font=\scriptsize] at (-.1,1.65) {site};
  \draw[pathink,semithick] (.5,2.52) to[out=80,in=100] (1.5,2.52);
  \draw[pathink,semithick] (6.5,2.52) to[out=80,in=100] (7.5,2.52);
  \draw[pathink,semithick] (5.5,2.52) .. controls (5.9,3.92) and
                                  (8.1,3.92) .. (8.5,2.52);
  \node[anchor=west,font=\small] at (11.04,-1) {\(h_L\)};
  \node[anchor=west,font=\small] at (11.04,-2) {\(\min h_j\)};
\end{tikzpicture}
\caption{Arcs join matched letters in \(w_\ast\). Shading marks unmatched steps.
The downs at sites 3 and 5 set new minima. The down at site 9 returns to the
minimum and matches the up at site 6.}\label{fig:height}
\end{figure}

\section{Reduced words and connected invariant sectors}\label{sec:reduced}
In Fig.~\ref{fig:height}, the unmatched letters of \(w_\ast\) form the
sequence \(ddu\). Can the local Motzkin moves take \(w_\ast\) to
\emph{every} eleven-site word with this sequence? We show that each such
word can be transformed into \(d^2f^8u\). Since every move is reversible,
any two of these words are connected. We extend this argument to chains
of arbitrary length and use the sequence of unmatched letters, called the
\emph{reduced word}, to label the mutually orthogonal invariant sectors
of the Hamiltonian.

\subsection{The form of a reduced word}\label{sec:form}
To obtain the reduced word \(\red(w)\), delete all flats and both members
of each matched pair in \(w\), keeping the remaining letters in their
original order. For example,
\[
 \red(uudd)=\emptyword,\qquad
 \red(duud)=du,\qquad
 \red(w_\ast)=ddu.
\]
This deletion process extracts a sequence of unmatched letters
that we shall later use to label mutually orthogonal invariant
sectors of the Hamiltonian. The resulting reduced word may be
shorter than the original word. The local Motzkin moves, on the
other hand, always preserve the length \(L\) of the word, since
each move replaces two letters by two other letters.

\begin{lemma}\label{lem:order}
For any word \(w\), the unmatched downs precede the unmatched ups. Thus
\begin{equation}\label{eq:reduction}
 \red(w)=d^pu^q,\qquad k=|\red(w)|=p+q.
\end{equation}
\end{lemma}
\begin{proof}
This can be proved by assuming the contrary. Suppose an unmatched up at \(i\) preceded an unmatched down at \(j>i\).
The up at \(i\) would still be available when the scan reached \(j\), since
it survives to the end. The list at \(j\) would then be nonempty and the
down would acquire a partner, a contradiction.
\end{proof}

At fixed \(k\), the sole choice is where the string of downs ends.
Each \(p=0,\ldots,k\) gives a different word with \(q=k-p\). The first
few possibilities, ordered by increasing \(p\), are
\begin{equation*}
\begin{array}{c@{\qquad}l}
 k & \text{Reduced words}\\ \hline
 0 & \emptyword\\
 1 & u,\ d\\
 2 & uu,\ du,\ dd\\
 3 & uuu,\ duu,\ ddu,\ ddd\\
 4 & uuuu,\ duuu,\ dduu,\ dddu,\ dddd .
\end{array}
\end{equation*}
There are therefore \(k+1\) reduced words of length \(k\). For example, of
the eight length-three strings in \(u,d\), the four missing from the row
\(k=3\) each contain an adjacent \(ud\) and reduce to a single letter.

\subsection{Reading the reduction from the path}\label{sec:minimum}
By Lemma~\ref{lem:order}, we need only count the unmatched downs and ups
to determine \(\red(w)\). Can we read off both counts from the path
without identifying the individual pairs? Let \(h_j=h_j(w)\) and write
\(m_j=\min_{0\leq r\leq j}h_r\) for the \emph{running minimum}, the lowest
height among the successive heights visited up to and including site \(j\). Since we include \(h_0=0\),
we have \(m_j\leq 0\). We shall show that the minimum \(m_L\) of the
entire path and its final height \(h_L\) determine the reduction,
\begin{equation}\label{eq:minima}
 p=-m_L,\qquad q=h_L-m_L,\qquad k=h_L-2m_L.
\end{equation}
Thus \(p\) is the vertical distance from the starting point down to the
minimum, and \(q\) is the vertical distance from the minimum up to the
endpoint. Their sum \(k\) is the length of the reduced word.

\begin{figure}[!htbp]
\centering
\begin{tikzpicture}[x=.53cm,y=.54cm,inner sep=1.5pt,>=Latex]
  \foreach \h in {1,0,-1,-2}{
    \draw[baseink!30,thin] (0,\h)--(11,\h);
    \node[anchor=east,font=\scriptsize] at (-.10,\h) {\(\h\)};
  }
  \draw[baseink!75,thin] (0,0)--(11,0);
  \draw[baseink,dashed,thin] (-1.04,-2)--(-.63,-2) (0,-2)--(11.68,-2);
  \draw[baseink,thin] (-1.04,0)--(-.63,0) (11,-1)--(11.68,-1);
  \draw[<->,semithick] (-1.04,0)--(-1.04,-2)
       node[midway,left,font=\small] {\(p=2\)};
  \draw[<->,semithick] (11.68,-2)--(11.68,-1)
       node[midway,right,font=\small] {\(q=1\)};
  \draw[pathink,line width=1.2pt,line join=round,line cap=round]
    plot[mark=*,mark size=1.45pt] coordinates
      {(0,0) (1,1) (2,0) (3,-1) (4,-1) (5,-2)
       (6,-1) (7,0) (8,-1) (9,-2) (10,-1) (11,-1)};
  \foreach \j in {0,...,11}
    \node[font=\scriptsize] at (\j,-2.85) {\(\j\)};
  \node[anchor=east,font=\scriptsize] at (-.47,-2.85) {\(j\)};
  \foreach \x/\y in {3/-1,5/-2}
    \fill[markink] (\x,\y) circle (2.45pt);
  \draw[pathink,line width=.8pt,fill=white] (9,-2) circle (2.15pt);
\end{tikzpicture}
\caption{Reading \(p\) and \(q\) from the path of \(w_\ast\).
The downs at sites 3 and 5 set new minima. The down at site 9
(open circle) returns to the minimum already reached at site 5.}
\label{fig:distances}
\end{figure}
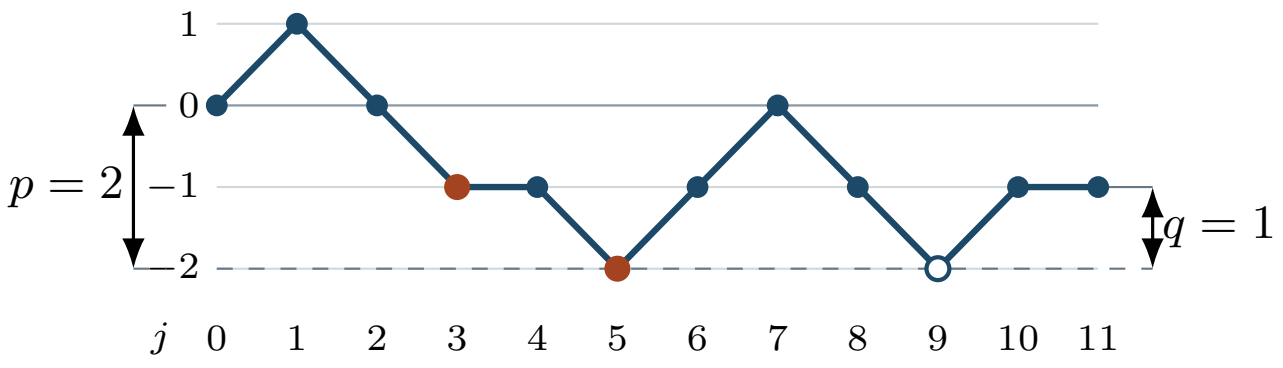

For \(w_\ast\), Fig.~\ref{fig:distances} gives \(m_L=-2\) and \(h_L=-1\).
Thus \(p=2\), \(q=-1-(-2)=1\) and \(k=3\). We recover
\(\red(w_\ast)=ddu\) directly from the two distances.\par

\noindent
First we see why the minimum counts unmatched downs.
Stop the matching procedure after reading the first \(j\) letters. Let
\(p_j\) be the number of unmatched downs encountered so far and \(b_j\)
the number of ups still available for matching. A down that finds no
available up can never acquire a partner. An available up can still be
matched by a later down. Thus \(p_j\) can only increase or stay fixed,
whereas \(b_j\) can also decrease. At the end of the scan \(p_L=p\)
and \(b_L=q\).

Each pair formed within the prefix contributes zero to its height.
The available ups contribute \(b_j\) and the unmatched downs contribute
\(-p_j\). Since \(b_j\geq0\) and \(p_j\leq p\), we obtain
\[
 h_j=b_j-p_j\ \geq\ -p_j\ \geq\ -p .
\]
Can the path actually reach \(-p\)? If \(p>0\), let \(j_\ast\) be the
site of the last unmatched down. The list of available ups was empty
when this down was encountered and remains empty immediately afterwards.
Thus \(b_{j_\ast}=0\) and \(p_{j_\ast}=p\), giving \(h_{j_\ast}=-p\).
If \(p=0\), the bound is attained at the starting point. In either case
\(m_L=-p\).

At the endpoint \(h_L=q-p\), so \(q=h_L+p=h_L-m_L\). Adding \(p\)
and \(q\) gives \(k=h_L-2m_L\), completing the proof of
\eqref{eq:minima}. Applying the same argument to the prefix of length
\(j\) gives
\[
 p_j=-m_j,\qquad b_j=h_j-m_j .
\]
The count \(p_j\) increases by one whenever \(m_j\) decreases by one,
and conversely. Thus a down is unmatched precisely when it takes the
path \emph{strictly below} its previous minimum. The height above the
running minimum counts the available ups.

\begin{table}[!htbp]
\centering
\caption{Prefixes of \(w_\ast\), starting with the empty prefix.
Bold entries mark new minima.}\label{tab:running}
\footnotesize
\setlength{\tabcolsep}{2pt}
\begin{tabular}{@{}l*{12}{c}@{}}
\toprule
Site \(j\) & 0 & 1 & 2 & 3 & 4 & 5 & 6 & 7 & 8 & 9 & 10 & 11\\
Letter & --- & \(u\)& \(d\)& \(d\)& \(f\)& \(d\)& \(u\)& \(u\)& \(d\)& \(d\)& \(u\)& \(f\)\\
\midrule
Height \(h_j\) & 0 & 1 & 0 & \(-1\)& \(-1\)& \(-2\)& \(-1\)& 0 & \(-1\)& \(-2\)& \(-1\)& \(-1\)\\
Minimum \(m_j\)& 0 & 0 & 0 & \(\color{markink}\boldsymbol{-1}\)& \(-1\)& \(\color{markink}\boldsymbol{-2}\)& \(-2\)& \(-2\)& \(-2\)& \(-2\)& \(-2\)& \(-2\)\\
Unmatched downs \(p_j\)& 0 & 0 & 0 & 1 & 1 & 2 & 2 & 2 & 2 & 2 & 2 & 2\\
Available ups \(b_j\)& 0 & 1 & 0 & 0 & 0 & 0 & 1 & 2 & 1 & 0 & 1 & 1\\
\bottomrule
\end{tabular}
\end{table}

In Table~\ref{tab:running}, the path reaches \(-2\) at both sites 5
and 9. At site 5 the down sets a new minimum and is unmatched.
At site 7, \(b_7=h_7-m_7=0-(-2)=2\). The two available ups are
at sites 6 and 7. The downs at sites 8 and 9
match them in reverse order. The return to \(-2\) at site 9 therefore
leaves \(p_j\) unchanged. Only the up at site 10 survives to the end.

The magnetization \(h_L=q-p\) fixes the difference between the two
counts, but it alone cannot help us deduce the reduced word. For instance, \(w_\ast\) and \(df^{10}\) both end at \(-1\),
but the latter has minimum \(-1\) and reduces to \(d\).
Table~\ref{tab:samemag} gives four words with three ups and three downs
each. Changing their order changes the minimum while leaving the
magnetization zero.

\begin{table}[!htbp]
\centering
\caption{Six-site words, all of zero magnetization but different reduced words. The initial height
\(h_0=0\) is omitted.}\label{tab:samemag}
\footnotesize
\setlength{\tabcolsep}{3.25pt}
\begin{tabular}{@{}clcccc@{}}
\toprule
Word & Successive heights & \(h_L\) & \(m_L\) & \((p,q)\) & \(\red(w)\)\\
\midrule
\(uuuddd\)& \(1,2,3,2,1,0\)        & 0 & \(0\)  & \((0,0)\) & \(\emptyword\)\\
\(duuddu\)& \(-1,0,1,0,-1,0\)     & 0 & \(-1\) & \((1,1)\) & \(du\)\\
\(dduduu\)& \(-1,-2,-1,-2,-1,0\)  & 0 & \(-2\) & \((2,2)\) & \(d^2u^2\)\\
\(ddduuu\)& \(-1,-2,-3,-2,-1,0\)  & 0 & \(-3\) & \((3,3)\) & \(d^3u^3\)\\
\bottomrule
\end{tabular}
\end{table}

For any chain length, we can therefore identify a reduced word by two
conditions on the path,
\[
 \red(w)=d^pu^q
  \;\Longleftrightarrow\;
  m_L(w)=-p\;\text{and}\; h_L(w)=q-p.
\]
The positions of the unmatched letters can still vary. For example,
\(df\) and \(fd\) both have \(m_2=h_2=-1\), but their unmatched down
occupies a different site in each word. Also note that both the above operations, finding \(m_L\) and \(h_L\) are non-local.\par

\subsection{The unique decomposition into balanced words}\label{sec:cuts}
The reduction records which letters remain unmatched. To recover the
original word we also need the pieces before, between and after those
letters. We give the factorization used in Ref.~\cite{BCMNS} (Supplemental
Material, immediately after Eq.~(25)) together with its converse.

\begin{proposition}\label{prop:factor}
Every word \(w\) with \(\red(w)=d^pu^q\) admits a unique factorization
\begin{equation}\label{eq:factor}
 \begin{gathered}
  w=M_0a_1M_1a_2M_2\cdots a_kM_k,\\
  a_1a_2\cdots a_k=d^pu^q,
 \end{gathered}
\end{equation}
where each \(M_j\) is a balanced Motzkin word, possibly empty. Conversely,
in any concatenation of this form the displayed \(a_j\) are precisely
the unmatched letters.
\end{proposition}

\begin{proof}
First, a matched pair cannot enclose an unmatched letter. Let the up
at \(i\) be paired with the down at \(j>i\), and consider a site \(r\)
with \(i<r<j\). If \(w_r=d\), the up at \(i\) is still on the list at
site \(r\). Thus the down at \(r\) has an available partner. If \(w_r=u\)
and this up were unmatched, it would still be on the list at \(j\), above
the up at \(i\). The down at \(j\) could then never select \(i\).
These two cases exclude an unmatched letter between the endpoints of the pair.

Let \(i_1<\cdots<i_k\) be the unmatched positions and set \(i_0=0\),
\(i_{k+1}=L+1\). Cutting at those positions gives
\[
 \begin{aligned}
  a_j&=w_{i_j}\quad(1\leq j\leq k),\\
  M_j&=w_{i_j+1}\cdots w_{i_{j+1}-1}\quad(0\leq j\leq k).
 \end{aligned}
\]
Every non-flat letter in a piece \(M_j\) has a partner, and the previous
argument places this partner in the same piece. In any prefix of \(M_j\)
each down has its own earlier up in that prefix. Thus all relative prefix
heights are nonnegative, and pairing makes the final relative height zero.
Thus each \(M_j\) is balanced.

Conversely, scan a balanced word \(M_j\) starting with an arbitrary list
of available ups. At each down the prefix condition supplies an unclosed
up belonging to \(M_j\) itself. This up is more recent than every entry
on the incoming list. All the ups of \(M_j\) close by its end, so the
outgoing list is identical to the incoming one. The scan of
\eqref{eq:factor} therefore matches the intervening letters exactly as it
would in the string \(d^pu^q\) alone. None of those letters can be paired.
It follows that every such factorization cuts at the same unmatched
positions, proving uniqueness.
\end{proof}

For the example word \(w_\ast\) the cuts are
\begin{equation}\label{eq:cuts-example}
 w_\ast=
 \underbrace{ud}_{M_0}\,
 \underbrace{\marked{d}}_{a_1}\,
 \underbrace{f}_{M_1}\,
 \underbrace{\marked{d}}_{a_2}\,
 \underbrace{uudd}_{M_2}\,
 \underbrace{\marked{u}}_{a_3}\,
 \underbrace{f}_{M_3}.
\end{equation}
The unmatched sites \((i_1,i_2,i_3)=(3,5,10)\) give
\[
 \begin{aligned}
  (M_0,M_1,M_2,M_3)&=(ud,f,uudd,f),\\
  (a_1,a_2,a_3)&=(d,d,u).
 \end{aligned}
\]
Here \(M_2\) starts at height \(-2\) in the full path. Its relative heights
are \(1,2,1,0\), so it is balanced even though the corresponding segment
in Fig.~\ref{fig:height} lies at or below zero. The four lengths satisfy
\(2+1+4+1=8=11-3\). In general,
\begin{equation}\label{eq:gaplength}
   |M_j|=i_{j+1}-i_j-1,\qquad \sum_{j=0}^k|M_j|=L-k.
\end{equation}

For an example with empty pieces, consider \(duud\). The two unmatched
letters occupy sites 1 and 2, so
\[
 duud=\underbrace{\emptyword}_{M_0}\,
       \marked d\,\underbrace{\emptyword}_{M_1}\,
       \marked u\,\underbrace{ud}_{M_2}.
\]
The final down pairs with the up at site 3, leaving the up at site 2
unmatched. Finally the two extreme situations occur when, \(k=0\) means that \(M_0=w\) is balanced,
and \(k=L\) forces every \(M_j\) to be empty.

\par
\subsection{Local moves and connectivity}\label{sec:connect}
In \eqref{eq:factor} we separated a word into balanced blocks and
unmatched letters. How much of this decomposition can the local Motzkin
moves change? Consider the word \(duud\) from the preceding example.
Can we transform it into \(uddu\) by a sequence of local moves?
Can we also transform it into \(uudd\)? All three words contain two ups and two downs, so magnetization alone
cannot distinguish them. Their decompositions, however, give
\[
  \marked d\marked u(ud),\qquad
  (ud)\marked d\marked u,\qquad
  (uudd),
\]
where parentheses enclose the nonempty balanced blocks and the bold
letters are unmatched. The first two words have the same reduced word
\(du\), although the unmatched letters occupy different sites. The third
word is balanced and reduces to \(\emptyword\).

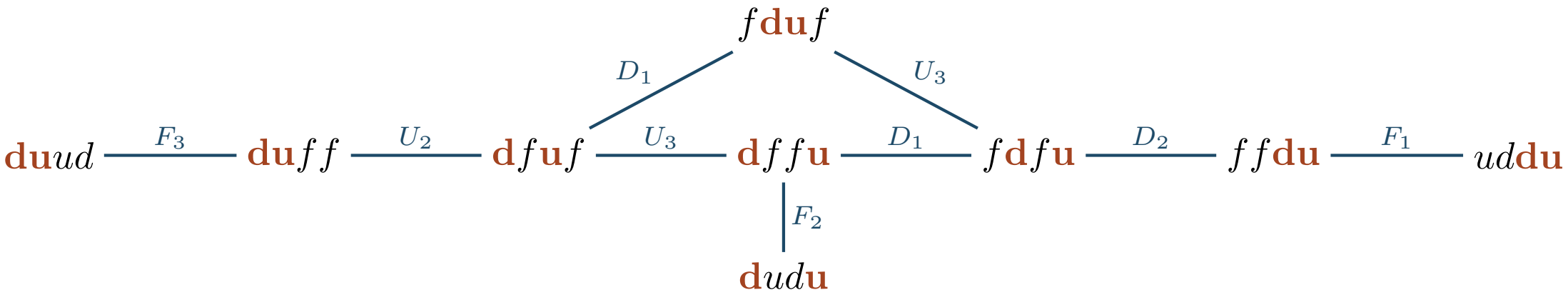
\begin{figure*}[tp]
\centering
\begin{tikzpicture}[x=2.27cm,y=1.08cm,
    word/.style={inner sep=2.5pt,font=\normalsize},
    link/.style={draw=pathink,line width=.8pt},
    op/.style={font=\scriptsize,text=pathink,inner sep=1.4pt}]
  \node[word] (duud) at (0,0) {\(\marked d\marked u ud\)};
  \node[word] (duff) at (1,0) {\(\marked d\marked u ff\)};
  \node[word] (dfuf) at (2,0) {\(\marked d f\marked u f\)};
  \node[word] (dffu) at (3,0) {\(\marked d ff\marked u\)};
  \node[word] (fdfu) at (4,0) {\(f\marked d f\marked u\)};
  \node[word] (ffdu) at (5,0) {\(ff\marked d\marked u\)};
  \node[word] (uddu) at (6,0) {\(ud\marked d\marked u\)};
  \node[word] (fduf) at (3,1.12) {\(f\marked d\marked u f\)};
  \node[word] (dudu) at (3,-1.03) {\(\marked d ud\marked u\)};
  \draw[link] (duud)--node[op,above] {\(F_3\)} (duff);
  \draw[link] (duff)--node[op,above] {\(U_2\)} (dfuf);
  \draw[link] (dfuf)--node[op,above] {\(U_3\)} (dffu);
  \draw[link] (dffu)--node[op,above] {\(D_1\)} (fdfu);
  \draw[link] (fdfu)--node[op,above] {\(D_2\)} (ffdu);
  \draw[link] (ffdu)--node[op,above] {\(F_1\)} (uddu);
  \draw[link] (dfuf)--node[op,above left] {\(D_1\)} (fduf);
  \draw[link] (fduf)--node[op,above right] {\(U_3\)} (fdfu);
  \draw[link] (dffu)--node[op,right] {\(F_2\)} (dudu);
\end{tikzpicture}
\caption{All nine four-site words with reduced word \(du\) shown as the vertices of a connectivity graph. Each line
represents one reversible move. Its label identifies the projector
that couples the two words. For example, \(F_3\) labels the move
\(ud\leftrightarrow ff\) on sites 3 and 4.}\label{fig:component}
\end{figure*}

Each local move replaces two adjacent letters according to one of the
three rules
\begin{equation}\label{eq:moves}
   uf\longleftrightarrow fu,\qquad
   df\longleftrightarrow fd,\qquad
   ud\longleftrightarrow ff .
\end{equation}
So no single move can convert \(duud\) to \(uddu\).
But instead moving from \(duud\) to \(uddu\) can happen through a sequence of these local moves. For instance, we can replace
the final \(ud\) by \(ff\), slide both flats past the unmatched letters
and create an \(ud\) at the left end. The horizontal sequence in
Fig.~\ref{fig:component} shows the six moves required to convert \(duud\) to \(uddu\).

There are six ways to choose the sites of the unmatched \(d\) and \(u\),
in that order, when the other two letters are flats. Alternatively,
the other two letters can form a balanced block \(ud\) before, between
or after the unmatched letters. This accounts for all nine words in
Fig.~\ref{fig:component}.

We can draw such a graph for any length \(L\). In the graph
\(\mathcal G_L\), each word in \(\A^L\) is a \emph{vertex}. An
\emph{edge} joins two words if a single move in \eqref{eq:moves}
takes one to the other. By \eqref{eq:actions}, an edge between distinct
words \(w,w'\) means precisely that \(\bra{w'}\HM\ket w\ne0\).
The boundary terms in \eqref{eq:ends} are diagonal and add no edges.

We write \(w\sim w'\) if we can reach \(w'\) from \(w\) by following
a finite sequence of edges, allowing zero moves when \(w=w'\). All
words reachable from \(w\) form its \emph{connected component}.
How can we find this component without drawing a graph with \(3^L\)
vertices? The following proposition provides the answer.

\begin{proposition}[Connectivity {\cite[Lemma 1]{BCMNS}}]\label{prop:connected}
Two words of length \(L\) are connected by local Motzkin moves if and
only if they have the same reduced word,
\begin{equation}\label{eq:connected}
 w\sim w'\quad\Longleftrightarrow\quad\red(w)=\red(w').
\end{equation}
Every word with reduction \(d^pu^q\) can be transformed into the same
representative \(c_{p,q}=d^pf^{L-p-q}u^q\). Each component contains
exactly one word of this form.
\end{proposition}

For instance, \(du\) is the two-letter label of the component in
Fig.~\ref{fig:component}, whereas \(c_{1,1}=dffu\) is a four-site word
in that component. The word \(uudd\) lies outside it. The proposition
rules out \emph{every} sequence of moves from \(duud\) to \(uudd\).

\begin{proof}
First we show that connected words have the same reduction.
It suffices to check one move, since we can then apply the result at
every step along a path. Let \(h\) be the height just before the two
sites on which the move acts. For each side of the move we list the
starting height and the heights after the first and second steps.
\begingroup\small
\[
 \begin{array}{@{}c@{\quad}c@{\quad}c@{\quad}c@{}}
 \text{Move} & \text{Left path} & \text{Right path} & \shortstack{Common\\minimum}\\
 \hline
  uf\leftrightarrow fu & (h,h+1,h+1) & (h,h,h+1) & h\\
  df\leftrightarrow fd & (h,h-1,h-1) & (h,h,h-1) & h-1\\
  ud\leftrightarrow ff & (h,h+1,h)   & (h,h,h)   & h
 \end{array}
\]
\endgroup
Both paths end at the same height, so all subsequent heights are
unchanged. The two paths also have the same minimum on the bond.
Hence the global minimum \(m_L\) and the endpoint \(h_L\) are preserved.
By \eqref{eq:minima} every move preserves the reduced word.

The matching rule gives the same conclusion. Moving a flat leaves the
order of the non-flat letters unchanged. In \(ud\) the two letters pair
with each other, so reading \(ud\) leaves the available ups and unmatched
downs unchanged, just as reading \(ff\) does.

\smallskip
\noindent
Then we see that words with the same reduction are connected.
Invariance alone would still allow several disconnected components
with the same label. To exclude this possibility, we give an explicit
sequence of moves from any word \(w\) with \(\red(w)=d^pu^q\) to the
same representative \(c_{p,q}\).

\emph{First, replace each balanced block by flats.}
Consider a block \(M_j\) of \eqref{eq:factor} containing at least one
pair. Its first down must have an earlier up in the block, since the
block is balanced. Take the last up preceding this first down. Only
flats can lie between these two letters. If there are \(r\) such flats,
we move the up to the right \(r\) times and then replace \(ud\) by \(ff\),
\begin{equation}\label{eq:remove}
  uf^rd\xrightarrow{\ r\ \mathrm{hops}\ } f^rud
         \xrightarrow{\ ud\,\to\,ff\ } f^{r+2}.
\end{equation}
The block remains balanced, since the moves preserve its minimum and
its endpoint relative to its starting height. Each application of
\eqref{eq:remove} removes one matched pair and preserves the length.
Repeating it turns \(M_j\) into \(f^{|M_j|}\). For instance,
\[
  uudd\xrightarrow{F_2} uffd\xrightarrow{U_1} fufd
       \xrightarrow{U_2} ffud\xrightarrow{F_3} ffff .
\]

\emph{Next, collect the flats in the middle.}
The only non-flat letters left are the \(p\) downs followed by the
\(q\) ups. By \eqref{eq:gaplength} there are \(L-p-q\) flats.
Use \(fd\to df\) to move the downs to the left end and \(uf\to fu\)
to move the ups to the right end. This gives \(c_{p,q}\) without
ever exchanging a down with an up.

Apply the same procedure to a second word \(w'\) of length \(L\)
with \(\red(w')=d^pu^q\). This gives two paths with a common endpoint,
\[
  w \xrightarrow{\ \text{sequence of moves}\ }
  d^p f^{L-p-q}u^q
  \xleftarrow{\ \text{sequence of moves}\ } w'.
\]
Starting at \(w\), follow the first path to \(c_{p,q}\) and then
follow the second path backwards to \(w'\). This proves \(w\sim w'\).
Finally, \(\red(c_{p,q})=d^pu^q\). 
\end{proof}

Lets now return to the eleven-site word to illustrate this procedure.
The positions of the unmatched letters and the sizes of the balanced
blocks can change in a single move. Parentheses below delimit the
blocks \(M_j\). Starting independently from \(w_\ast\), the moves on
bonds 3 and 7 give
\begin{equation}\label{eq:moves-example}
 \begin{aligned}
 (ud)\marked d(f)\marked d(uudd)\marked u(f)
 &\xrightarrow{D_3} (udf)\marked d(\emptyword)\marked d(uudd)\marked u(f),\\
 (ud)\marked d(f)\marked d(uudd)\marked u(f)
 &\xrightarrow{F_7} (ud)\marked d(f)\marked d(uffd)\marked u(f).
 \end{aligned}
\end{equation}
The first move transfers a flat across an unmatched down. The second
changes the matching inside \(M_2\). Both words reduce to \(ddu\).

For \(w_\ast\) the four balanced blocks in \eqref{eq:cuts-example} have
lengths \(2,1,4,1\). Replacing them by flats and then collecting the
eight flats in the middle gives
\[
  w_\ast\ \sim\ (f^2)\marked d(f)\marked d(f^4)\marked u(f)
       \ \sim\ d^2 f^8 u=c_{2,1}.
\]
To reach any other eleven-site word \(w'\) with reduction \(ddu\),
first take \(w_\ast\) to \(c_{2,1}\) and then reverse the moves that
take \(w'\) to \(c_{2,1}\).

\par
\subsection{Orthogonal sectors and their projectors}\label{sec:sectors}
For \(p,q\geq0\) with \(p+q\leq L\), define
\begin{equation}\label{eq:sector}
 \begin{aligned}
  \CC_{p,q}&=\{w\in\A^L:\red(w)=d^pu^q\},\\
  \HH_{p,q}&=\operatorname{span}\{\ket w:w\in\CC_{p,q}\}.
 \end{aligned}
\end{equation}
Every \(\CC_{p,q}\) is nonempty since it contains \(c_{p,q}\).
Proposition~\ref{prop:connected} identifies these sets with the connected
components of \(\mathcal G_L\). Distinct components contain disjoint sets
of orthonormal basis vectors. Consequently,
\begin{equation}\label{eq:sum}
 \HH_L=\bigoplus_{p=0}^{L}\ \bigoplus_{q=0}^{L-p}\HH_{p,q}
       =\bigoplus_{k=0}^{L}\ \bigoplus_{p=0}^{k}\HH_{p,k-p}.
\end{equation}
Let \(N_{\mathrm{sec}}(L)\) denote the total number of
mutually orthogonal connected invariant sectors of the
spin-1 Motzkin Hamiltonian on a chain of length \(L\).
Since each sector is uniquely labeled by a reduced word
and there are \(k+1\) reduced words of length \(k\),
we obtain
\begin{equation}\label{eq:count}
 \begin{aligned}
  N_{\mathrm{sec}}(L)&=\sum_{k=0}^{L}(k+1)=\frac{(L+1)(L+2)}{2},\\
  \sum_{p+q\leq L}\dim\HH_{p,q}&=3^L.
 \end{aligned}
\end{equation}
This count refers to connectivity in the word basis. A connected sector
may itself admit further invariant subspaces in a different basis.

We can now return to the question raised in Subsection~\ref{sec:model}.
How many connected sectors lie within a subspace of fixed magnetization
\(m\)? Recall that \(p\) and \(q\) count the unmatched downs and ups,
respectively. Each matched pair contributes one up and one down, so its
contribution to the magnetization vanishes. Flats also contribute zero.
Thus, for every word \(w\) in \(\CC_{p,q}\),
\[
  m=h_L(w)=q-p,\qquad k=|\red(w)|=q+p.
\]
The magnetization measures the excess of unmatched ups over unmatched
downs, whereas the length \(k\) of the reduced word counts \emph{all}
the unmatched ups and downs. For example, \(w_\ast\) and \(df^{10}\)
both have magnetization \(-1\). Their reduced words are \(ddu\) and
\(d\), respectively, so their values of \(k\) are \(3\) and \(1\).

Knowing both \(m\) and \(k\) allows us to recover \(p\) and \(q\).
Subtracting the magnetization from the length of the reduced word
eliminates \(q\), while adding it eliminates \(p\). Explicitly,
\[
 \begin{aligned}
 k-m&=(p+q)-(q-p)=2p, &\qquad p&=\frac{k-m}{2},\\
 k+m&=(p+q)+(q-p)=2q, & q&=\frac{k+m}{2}.
 \end{aligned}
\]
Since \(p\) and \(q\) count letters, they are integers. Both \(k-m\) and
\(k+m\) are therefore even, since each is twice an integer. If one of
\(k\) and \(m\) were even and the other odd, their sum and difference
would both be odd. Hence \(k\) and \(m\) must have the same parity,
which we write as \(k\equiv m\pmod{2}\). For instance, at \(m=-1\) we cannot have
\(k=2\), since this would require \(p=3/2\) and \(q=1/2\). The choice
\(k=3\) gives \(p=2\) and \(q=1\), as in our example \(w_\ast\).

The two counts must also be nonnegative. Thus \(k\geq m\) and
\(k\geq -m\), or equivalently \(k\geq |m|\). At most \(L\) letters can
remain unmatched. Hence for a fixed magnetization \(-L\leq m\leq L\)
the allowed lengths are
\[
 k=|m|+2r,\qquad r=0,1,\ldots,
       \left\lfloor\frac{L-|m|}{2}\right\rfloor .
\]
Here \(\lfloor x\rfloor\) denotes the greatest integer less than or
equal to \(x\). At the smallest allowed length \(k=|m|\), all unmatched
letters, if any, are of the same type. Increasing \(r\) by one adds
one unmatched down and one unmatched up to the reduced word, leaving
their difference \(q-p\) unchanged. Each allowed \(k\) specifies exactly one
reduced word \(d^pu^q\), realized on \(L\) sites by \(d^pf^{L-k}u^q\).
Counting the possible values of \(r\), including zero, gives the number
of connected sectors at fixed \(m\),
\[
 N_{\mathrm{sec}}(L,m)=
 \left\lfloor\frac{L-|m|}{2}\right\rfloor+1.
\]

For the eleven-site chain at \(m=-1\), the six possible lengths are
\(1,3,5,7,9,11\). Our example \(w_\ast\) belongs to the sector with
\(k=3\), while \(df^{10}\) belongs to the one with \(k=1\).

Let \(\HH_L^{(m)}\) denote the eigenspace of \(\Sz\) with eigenvalue
\(m\). For \(L=2\) and \(m=0\), the two allowed lengths are \(0\) and \(2\).
The words \(ff\) and \(ud\) both reduce to the empty word, whereas
\(du\) retains both letters. This accounts for the decomposition
suggested by \eqref{eq:valley},
\[
 \HH_2^{(0)}
 =\underbrace{\operatorname{span}\{\ket{ff},\ket{ud}\}}_{\HH_{0,0}}
 \oplus
 \underbrace{\operatorname{span}\{\ket{du}\}}_{\HH_{1,1}}.
\]
For \(L=6\) and \(m=0\), we have \(p=q\) and \(k=2p\). The four words
in Table~\ref{tab:samemag} have \(k=0,2,4,6\), respectively. They
therefore represent all four connected sectors in
\[
 \HH_6^{(0)}=\HH_{0,0}\oplus\HH_{1,1}\oplus\HH_{2,2}\oplus\HH_{3,3}.
\]

Table~\ref{tab:fixed-m} shows how the thirteen magnetization subspaces
of the six-site chain split into connected sectors. Counting each sign
of \(m\) separately gives \(4+2(3+3+2+2+1+1)=28\) sectors, in agreement
with \eqref{eq:count}.

The orthogonal projector onto \(\HH_{p,q}\) is
\begin{equation}\label{eq:projector}
 \Pi_{p,q}=\sum_{w\in\CC_{p,q}}\ket w\bra w
           =\sum_{w\in\CC_{p,q}}\prod_{i=1}^{L} P_i^{w_i}.
\end{equation}
Orthonormality and completeness of the word basis give
\begin{equation}\label{eq:orthogonal}
 \begin{aligned}
  \Pi_{p,q}^\dagger&=\Pi_{p,q},\\
  \Pi_{p,q}\Pi_{r,s}&=\delta_{p,r}\delta_{q,s}\Pi_{p,q},\\
  \sum_{p+q\leq L}\Pi_{p,q}&=\id_{\HH_L}.
 \end{aligned}
\end{equation}
\begin{table}[!htbp]
\centering
\caption{Connected sectors at fixed magnetization for \(L=6\).
Each entry in the last column counts the sectors for one value of \(m\).
Opposite magnetizations give the same count.}\label{tab:fixed-m}
\footnotesize
\setlength{\tabcolsep}{3.25pt}
\begin{tabular}{@{}c@{\quad}c@{\quad}c@{}}
\toprule
Magnetization \(m\) & Allowed lengths \(k\) & \(N_{\mathrm{sec}}(6,m)\)\\
\midrule
\(0\)     & \(0,2,4,6\) & 4\\
\(\pm1\)  & \(1,3,5\)   & 3\\
\(\pm2\)  & \(2,4,6\)   & 3\\
\(\pm3\)  & \(3,5\)     & 2\\
\(\pm4\)  & \(4,6\)     & 2\\
\(\pm5\)  & \(5\)       & 1\\
\(\pm6\)  & \(6\)       & 1\\
\bottomrule
\end{tabular}
\end{table}

To check commutation term by term, let \(\chi_{p,q}(w)\) be the indicator
of membership in \(\CC_{p,q}\). For any operator \(B\),
\begin{equation}\label{eq:comm}
 \bra v[\Pi_{p,q},B]\ket w
 =\bigl(\chi_{p,q}(v)-\chi_{p,q}(w)\bigr)\bra v B\ket w .
\end{equation}
For \(B=U_i,D_i,F_i\), a nonzero matrix element requires \(v=w\) or a
single move between \(w\) and \(v\). In either case the two indicators
agree. For \(B=P_1^d,P_L^u\), diagonality already forces \(v=w\)
whenever the matrix element is nonzero. We conclude that
\begin{equation}\label{eq:allterms}
 \begin{aligned}
 [\Pi_{p,q},U_i]=[\Pi_{p,q},D_i]=[\Pi_{p,q},F_i]&=0,\\
 [\Pi_{p,q},P_1^d]=[\Pi_{p,q},P_L^u]&=0 .
 \end{aligned}
\end{equation}
Thus both physical boundary terms preserve every connected sector, and
\begin{equation}\label{eq:full}
 \begin{gathered}
  [\Pi_{p,q},\HM]=0,\quad
    \HM=\bigoplus_{p+q\leq L} H_{p,q},\\
  H_{p,q}=\left.\HM\right|_{\HH_{p,q}}.
 \end{gathered}
\end{equation}

We can now express the length of the reduced word as the eigenvalue
of a conserved operator. Since \(k=p+q\) throughout \(\HH_{p,q}\), we define
\begin{equation}\label{eq:length-charge}
 \widehat K=\sum_{p+q\leq L}(p+q)\Pi_{p,q},\qquad
 \widehat K\ket w=|\red(w)|\ket w.
\end{equation}
Equation~\eqref{eq:full} implies \([\widehat K,\HM]=0\).
Moreover, \(\widehat K\) and \(\Sz\) are diagonal in the same word
basis and hence commute. The joint eigenvalues \((k,m)\) of these
operators determine a unique connected sector,
\begin{equation}\label{eq:joint-sector}
 \begin{aligned}
  &\{\ket\psi\in\HH_L:\widehat K\ket\psi=k\ket\psi,\ 
                 \Sz\ket\psi=m\ket\psi\}
   \\ &\qquad{}=\HH_{(k-m)/2,\,(k+m)/2}.
 \end{aligned}
\end{equation}

The operator \(\widehat K\) can be related to the nonlocal \(U(1)\) symmetry identified in~\cite[footnote~5]{MM}. Let
\(N_{\mathrm{pairs}}(w)\) be the number of matched pairs in \(w\).
The sum \(N_u(w)+N_d(w)\) counts all non-flat letters. Removing two
letters for each matched pair leaves
\[
 k(w)=N_u(w)+N_d(w)-2N_{\mathrm{pairs}}(w).
\]
This is the second conserved number in~\cite[footnote~5]{MM}. The first is the magnetization
\(N_u(w)-N_d(w)\). Since \(\widehat K\) has integer eigenvalues, the
unitaries \(e^{-i\phi\widehat K}\) form a \(2\pi\)-periodic family of
symmetries of the open chain.

Why is this charge nonlocal? Consider two words of length \(L\geq 2\)
that differ only at the first site, \(f^L\) and \(uf^{L-1}\). In each
word, replace the last \(f\) by a \(d\). For \(f^L\), the new down remains
unmatched and \(k\) increases from \(0\) to \(1\). For \(uf^{L-1}\),
the new down pairs with the up at the first site and
\(k\) decreases from \(1\) to \(0\). Thus the effect of changing the
last letter on \(k\) can depend on the first letter, however far apart
the two sites are. The path formula \eqref{eq:minima} expresses the
same dependence through the minimum height reached along the entire path.

Finally, we can organize the same sectors by fixing \(k\) and varying \(p\) from \(0\) to \(k\). Since \(m=k-2p\), the allowed magnetizations are \(-k,-k+2,\ldots,k-2,k\). The corresponding values of \(m/2\) coincide with the weights of a spin-\(k/2\) representation of \(SU(2)\). This observation naturally raises the question of whether there is an underlying \(SU(2)\) symmetry that relates these sectors. The agreement of the labels alone, however, does not imply a spectral degeneracy. Which of these sectors can be related by symmetry operators that commute with the full open-chain Hamiltonian? As we shall see, the spin-1 Motzkin chain indeed possesses a hidden, global, nonlocal \(SU(2)\) symmetry, whose realization depends crucially on the boundary terms.

\section{The common path space and spectral degeneracies}\label{sec:common}
We will now try to confirm these degeneracies. That is equivalent to asking the question: {\it How many of the \((L+1)(L+2)/2\) Hamiltonians in \eqref{eq:full} do we
have to diagonalize?} To do this we construct a common path basis for the \(k+1\)
sectors with reduced words of length \(k\). In this basis we compare
the matrix elements of the bulk Hamiltonian and then determine how the
two boundary projectors affect the degeneracies.

\subsection{A correspondence between sectors of fixed reduced length}
\label{sec:fixed-length}

Consider our eleven-site word \(w_\ast\) in \eqref{eq:cuts-example}.
Its unmatched letters occupy sites \(3,5,10\). Suppose we change the
down at site \(5\) to an up. What happens to the matching of the other
letters? In particular, could either of the downs at sites \(8\) and
\(9\) now match the new up?

The two ups at sites \(6\) and \(7\) are more recent, so the downs at
sites \(8\) and \(9\) still match them. The new up at site \(5\) remains
unmatched. In terms of the decomposition into balanced words, the change is
\[
 \begin{aligned}
 w_\ast&=(ud)\,\marked d\,(f)\,\marked d\,(uudd)\,\marked u\,(f),\\
 w'    &=(ud)\,\marked d\,(f)\,\marked u\,(uudd)\,\marked u\,(f).
 \end{aligned}
\]
The reduced word changes from \(ddu\) to \(duu\), while all four blocks
remain the same. No sequence of local moves can connect these words.
This kind of replacement gives us a way to compare basis states in the different orthogonal sectors.

\begin{table}[!htbp]
\centering
\caption{Four words with the same ordered list of balanced blocks
\((ud,f,uudd,f)\). The letters in bold are unmatched. The third row
is the word \(w_\ast\) of \eqref{eq:sample}.}\label{tab:four-splits}
\footnotesize
\setlength{\tabcolsep}{3.25pt}
\begin{tabular}{@{}ccclc@{}}
\toprule
\(p\)&\(q\)& Reduced word & Word on eleven sites & \(m=q-p\)\\
\midrule
0&3& \(uuu\)& \((ud)\,\marked u\,(f)\,\marked u\,(uudd)\,\marked u\,(f)\)& \(3\)\\
1&2& \(duu\)& \((ud)\,\marked d\,(f)\,\marked u\,(uudd)\,\marked u\,(f)\)& \(1\)\\
2&1& \(ddu\)& \((ud)\,\marked d\,(f)\,\marked d\,(uudd)\,\marked u\,(f)\)& \(-1\)\\
3&0& \(ddd\)& \((ud)\,\marked d\,(f)\,\marked d\,(uudd)\,\marked d\,(f)\)& \(-3\)\\
\bottomrule
\end{tabular}
\end{table}

There are just four choices in Table~\ref{tab:four-splits}. This can be understood as follows.
If we changed the down at site \(3\) of \(w_\ast\) to an up while
keeping the down at site \(5\), the two would match across the flat at
site \(4\). Only the up at site \(10\) would remain unmatched. To keep
all three sites unmatched, we must put all the unmatched downs before
all the unmatched ups. We may choose how many of the three letters are downs.

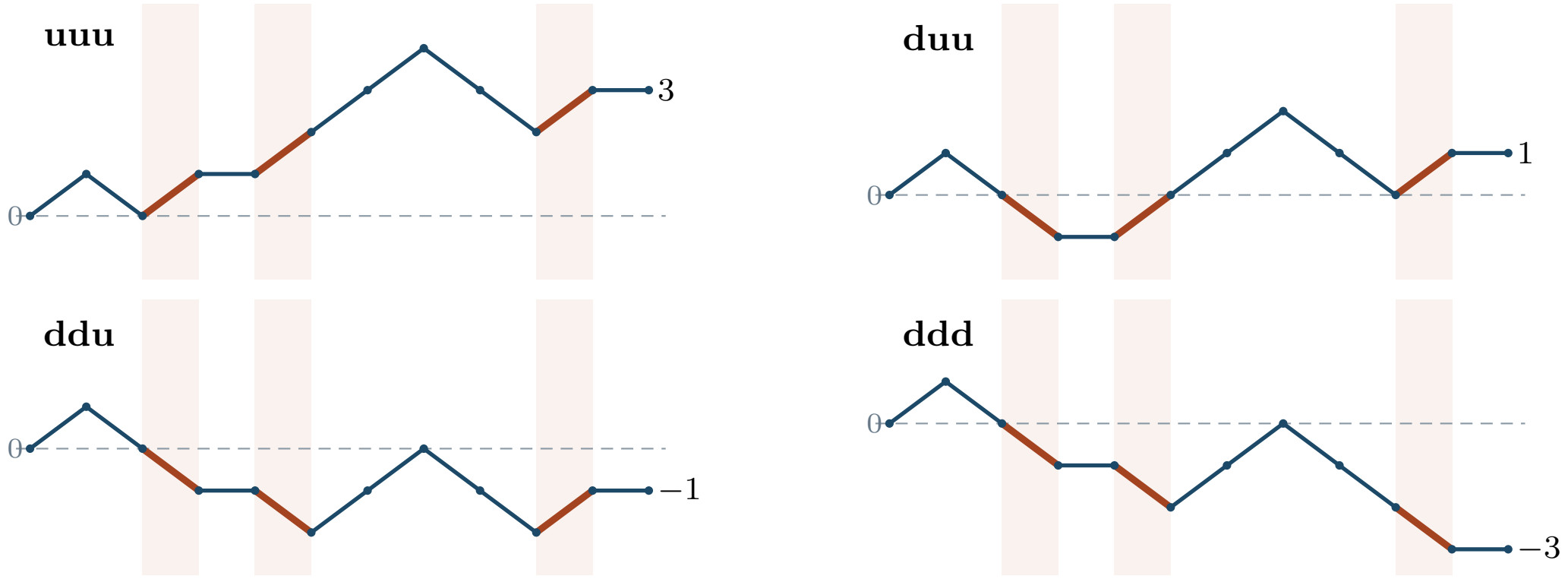
\begin{figure*}[tp]
\centering
\newcommand{\splitpath}[6]{%
 \begin{tikzpicture}[x=4.9mm,y=3.65mm,baseline=(current bounding box.center)]
 \path[use as bounding box] (-.75,#5) rectangle (13.1,#6);
 \foreach \j in {3,5,10}
   \fill[markink!7] (\j-1,{#5+.24}) rectangle (\j,{#6-.24});
 \draw[baseink!75,densely dashed] (-.25,0)--(11.3,0);
 \node[font=\scriptsize,text=baseink,left,inner sep=1.5pt] at (0,0) {\(0\)};
 \draw[pathink,line width=1pt,line join=round] (0,0)--(1,1)--(2,0)
 (3,#2)--(4,#2) (5,#3)--(6,{#3+1})--(7,{#3+2})--(8,{#3+1})--(9,#3)
 (10,#4)--(11,#4);
 \draw[markink,line width=1.7pt,line cap=round]
 (2,0)--(3,#2) (4,#2)--(5,#3) (9,#3)--(10,#4);
 \foreach \j/\h in {0/0,1/1,2/0,3/#2,4/#2,5/#3,6/{#3+1},7/{#3+2},8/{#3+1},9/#3,10/#4,11/#4}
    \fill[pathink] (\j,\h) circle (1.05pt);
 \node[right,inner sep=2pt,font=\footnotesize] at (11,#4) {\( #4 \)};
 \node[anchor=west,font=\small] at (0,{#6-1.05}) {\(\mathbf{#1}\)};
 \end{tikzpicture}}
\begin{tabular}{@{}c@{\hspace{7mm}}c@{}}
\splitpath{uuu}{1}{2}{3}{-1.75}{5.3}&
\splitpath{duu}{-1}{0}{1}{-2.25}{4.8}\\[2pt]
\splitpath{ddu}{-1}{-2}{-1}{-3.25}{3.8}&
\splitpath{ddd}{-1}{-2}{-3}{-3.85}{3.2}
\end{tabular}
\caption{The paths in Table~\ref{tab:four-splits}. The highlighted
steps are at sites \(3,5,10\). Changing one of these steps from a down
to an up raises the rest of the path by two units. Each balanced piece
keeps its shape. The dashed line marks height zero in each panel and
the number on the right gives the final height.}\label{fig:four-splits}
\end{figure*}

The same argument applies to any number \(k\) of unmatched letters.
Fix an ordered list of balanced words \((M_0,\ldots,M_k)\), allowing
empty words and requiring \(\sum_{j=0}^k|M_j|=L-k\). For each
\(p=0,\ldots,k\), form the word
\begin{equation}\label{eq:insert-split}
 w_p=M_0a_1M_1\cdots a_kM_k,\;
  a_j=\left\{\begin{array}{@{}l@{\;}l@{}}
  d,&1\leq j\leq p,\\
  u,&p<j\leq k.
  \end{array}\right.
\end{equation}
By the converse part of Proposition~\ref{prop:factor}, the \(a_j\)
are precisely the unmatched letters of \(w_p\).

\begin{proposition}\label{prop:equal-size}
For fixed \(L\) and \(k\), replacing \(d^pu^{k-p}\) by \(d^ru^{k-r}\)
at the unmatched sites, while retaining all the balanced blocks,
gives a bijection from \(\CC_{p,k-p}\) to \(\CC_{r,k-r}\). In particular,
\[
 \dim\HH_{0,k}=\dim\HH_{1,k-1}=\cdots=\dim\HH_{k,0}.
\]
\end{proposition}
\begin{proof}
The unique factorization \eqref{eq:factor} recovers the list
\((M_0,\ldots,M_k)\) from \(w_p\). Inserting the letters prescribed by
\eqref{eq:insert-split} with \(p\) replaced by \(r\) gives \(w_r\).
Factoring \(w_r\) recovers the very same list, from which we reconstruct
\(w_p\). This supplies the inverse map. The dimensions agree since each
set of words labels an orthonormal basis of its sector.
\end{proof}

Let \(\mathsf M_n\) be the \(n\)-th Motzkin number, the number of
balanced words of length \(n\), with \(\mathsf M_0=1\) for the empty
word. Writing \(\ell_j=|M_j|\), we obtain the common dimension of the
orthogonal sectors with \(p+q=k\),
\[
 \begin{aligned}
  D_{L,k}&:=\dim\HH_{p,q}=\sum_{\substack{\ell_0+\cdots+\ell_k=L-k\\ \ell_0,\ldots,\ell_k\geq0}}
        \prod_{j=0}^k\mathsf M_{\ell_j}\\
  &=\sum_{r=0}^{\lfloor(L-k)/2\rfloor}
        \binom{L}{k+2r}\frac{k+1}{k+r+1}\binom{k+2r}{r}.
  \end{aligned}
\]
The first sum groups the words by their block lengths and the second
by their number \(r\) of matched pairs. Appendix~\ref{app:dimensions}
gives both derivations.

\emph{Remark.} Every excited state can be expanded in a basis built from the
paths in Motzkin ground states. Each nonempty \(M_j\) in \eqref{eq:insert-split}
is a path in the ground state \eqref{eq:app-ground} on \(\ell_j\) sites.
Inserting the unmatched letters between the blocks gives every basis
word in the sector. The Motzkin numbers count these words, while the
Hamiltonian determines their amplitudes in an eigenstate.

\subsection{Construction of the common path space}\label{sec:path-space}

To compare the Hamiltonian matrices, we need a common way of labeling
their rows and columns. We could use the list \((M_0,\ldots,M_k)\)
itself. It is convenient to encode this list in a single path, namely
the one in which all \(k\) unmatched steps point up. For the four paths
in Fig.~\ref{fig:four-splits}, this is the path in the upper left panel.

Given any \(w\in\CC_{p,q}\), replace each unmatched down by an up.
Denote the resulting word by \(\alpha\), so that
\begin{equation}\label{eq:common-alpha}
  \alpha=M_0uM_1u\cdots uM_k .
\end{equation}
The block \(M_0\) starts at height zero and ends at zero. The next
up takes the path to height one, where \(M_1\) begins and ends.
In general, \(M_j\) starts and ends at height \(j\) and never goes
below that height. The entire path stays nonnegative and ends at \(k\).

Conversely, suppose a path stays nonnegative and ends at \(k\).
Its minimum height, including the origin, is zero. Equation~\eqref{eq:minima}
then gives \(p=0\) and \(q=k\). Hence its reduced word is \(u^k\).
This proves that the set of paths and the space they span are
\begin{equation}\label{eq:path-space}
 \begin{aligned}
   \mathcal P_{L,k}&=\{\alpha\in\A^L:h_j(\alpha)\geq0\ \text{for }0\leq j\leq L,\\
                   &\hspace{4.2em} h_L(\alpha)=k\}=\CC_{0,k},\\
   \mathcal V_{L,k}&=\operatorname{span}\{\ket\alpha:\alpha\in\mathcal P_{L,k}\}
                   =\HH_{0,k}.
 \end{aligned}
\end{equation}
We call \(\mathcal V_{L,k}\) the \emph{common path space}. At \(k=0\)
it is the space of balanced Motzkin words.

To recover the physical word from \(\alpha\) and \(p\), apply the
matching rule to \(\alpha\) and change its first \(p\) \emph{unmatched}
ups to downs. This distinction matters even in our running example. For
\[
 \alpha_\ast=(ud)\,\marked u\,(f)\,\marked u\,(uudd)\,\marked u\,(f),
\]
the first up, at site \(1\), is paired with the down at site \(2\).
To obtain \(w_\ast\) we change the ups at sites \(3\) and \(5\) to downs.
The matching inside each block is unchanged, so this procedure inverts
\eqref{eq:common-alpha} for every \(p\).

Let \(T_{p,q}\) denote the linear map that carries out this prescription
on basis states. We write
\begin{equation}\label{eq:path-unitary}
 \begin{gathered}
  T_{p,q}\colon\mathcal V_{L,k}\longrightarrow\HH_{p,q},\\
  T_{p,q}\ket\alpha=\ket{\alpha,p,q},\quad p+q=k.
 \end{gathered}
\end{equation}
Each \(T_{p,q}\) is unitary between the indicated spaces since it
maps one orthonormal basis bijectively onto the other. The ket on
the right denotes a physical word on the original \(L\) sites.

Let \(\mathcal W_{L,k}\) be the eigenspace of \(\widehat K\) with
eigenvalue \(k\). Introducing an orthonormal basis
\(\{\ket{p,k-p}:0\leq p\leq k\}\) of \(\mathbb C^{k+1}\), we obtain
\begin{equation}\label{eq:split-tensor}
 \begin{aligned}
 \mathcal W_{L,k}
   &=\bigoplus_{p=0}^{k}\HH_{p,k-p}
     \simeq\mathcal V_{L,k}\otimes\mathbb C^{k+1},\\
 \ket{\alpha,p,q}&\longleftrightarrow\ket\alpha\otimes\ket{p,q}.
 \end{aligned}
\end{equation}
Summing over the possible lengths of the reduced word gives
\begin{equation}\label{eq:all-paths}
 \HH_L\simeq\bigoplus_{k=0}^L
             \mathcal V_{L,k}\otimes\mathbb C^{k+1}.
\end{equation}
There are \(k+1\) copies of the \(D_{L,k}\)-dimensional path space in
\(\mathcal W_{L,k}\). The first factor records the balanced blocks and, through their lengths,
the positions of the unmatched letters. The second factor records how
many of those letters point down and how many point up. Both factors
refer to the whole chain. For instance, moving a flat past an unmatched
letter changes the path label \(\alpha\) while leaving \(p,q\) unchanged.
The question is whether the amplitude for such a move depends on \(p,q\).

Using \eqref{eq:all-paths} we can obtain the dimension of the full Hilbert space through
\[
 \dim\HH_L=\sum_{k=0}^{L}\dim\mathcal W_{L,k}
           =\sum_{k=0}^{L}(k+1)D_{L,k}=3^L .
\]
Appendix~\ref{app:dimensions} verifies this identity directly from
the generating function of the Motzkin numbers.

\subsection{The bulk Hamiltonian on the common path space}\label{sec:common-bulk}

We first omit the two boundary projectors. To see what the bulk
Hamiltonian can distinguish, place the same flat immediately to the
right of an unmatched up in one word and an unmatched down in another.
In the first word \(U_i\) moves the flat, while in the second \(D_i\)
does so. From \eqref{eq:actions},
\[
 \begin{aligned}
 (U+D)\ket{uf}&=\tfrac12(\ket{uf}-\ket{fu}),\\
 (U+D)\ket{df}&=\tfrac12(\ket{df}-\ket{fd}).
 \end{aligned}
\]
Both the diagonal matrix element \(1/2\) and the hopping matrix
element \(-1/2\) agree. In the language of the balanced blocks, the
move to the left transfers a flat from the beginning of \(M_j\) to the
end of \(M_{j-1}\),
\begin{equation}\label{eq:flat-transfer}
 \cdots M_{j-1}\,\marked{a_j}\,(fN)\cdots
 \ \longleftrightarrow\
 \cdots (M_{j-1}f)\,\marked{a_j}\,N\cdots ,
\end{equation}
where \(N\) is balanced. This changes the position of the unmatched
letter in exactly the same way for \(a_j=u\) and \(a_j=d\).

For example, in Table~\ref{tab:four-splits} the letter at site \(3\)
is followed by the single flat making up \(M_1\). Moving this flat
one site to the left replaces \((M_0,M_1)=(ud,f)\) by
\((udf,\emptyword)\) in all four rows. The operator \(U_3\) implements
the exchange in the first row and \(D_3\) in the other three.
It is the sum \(U_3+D_3\) that has the same action in the four path
bases. This is where the equal coefficients of \(U_i\) and \(D_i\)
in the Hamiltonian enter the argument.

\begin{proposition}\label{prop:bulk-factor}
Let \(B_{L,k}\) denote the restriction of \(\HB\) to \(\mathcal V_{L,k}\).
For every \(p+q=k\),
\begin{equation}\label{eq:bulk-matrix}
 T_{p,q}^{\dagger}\HB T_{p,q}=B_{L,k}.
\end{equation}
Consequently, under the identification \eqref{eq:split-tensor},
\begin{equation}\label{eq:bulk-factor}
 \left.\HB\right|_{\mathcal W_{L,k}}\simeq B_{L,k}\otimes I_{k+1},
\end{equation}
where \(I_n\) denotes the identity on \(\mathbb C^n\).
\end{proposition}

\begin{proof}
Compare the action of a single bond on two words with the same list
of balanced blocks. When both sites lie in the same block, the letters
on the bond agree. Moving a flat inside the block leaves the order of
its ups and downs unchanged. Replacing \(ff\) by \(ud\) inserts a peak
and the reverse move removes it. Both operations preserve balance, so
the resulting lists of blocks also agree.

It remains to examine a bond containing an unmatched letter. An
adjacent \(ud\) is necessarily a matched pair. Hence \(F_i\) cannot act
on such a bond. If the neighbour is a flat, the exchange is precisely
\eqref{eq:flat-transfer} or its reverse. If the neighbour is an up or a
down, all three projectors annihilate the word on that bond. This
exhausts the possibilities, including two consecutive unmatched letters.

Thus \(U_i+D_i\) and \(F_i\) each have the same matrix in every sector
when the rows and columns are labelled by paths. Summing over the
bonds gives \eqref{eq:bulk-matrix}. Since distinct sectors are
uncoupled by \eqref{eq:allterms}, the \(k+1\) copies give
\eqref{eq:bulk-factor}.
\end{proof}

We can now see how a degeneracy arises. Suppose
\(\ket\psi=\sum_\alpha c_\alpha\ket\alpha\) is a normalized eigenvector
of \(B_{L,k}\) with eigenvalue \(E\). Use the \emph{same coefficients}
to construct the physical states
\begin{equation}\label{eq:copy-eigenvector}
 \begin{gathered}
  \ket{\psi_{p,q}}=T_{p,q}\ket\psi
        =\sum_{\alpha\in\mathcal P_{L,k}}c_\alpha\ket{\alpha,p,q},\\
  p=0,\ldots,k,\quad q=k-p .
 \end{gathered}
\end{equation}
All \(k+1\) states have energy \(E\) under \(\HB\), and they are
mutually orthogonal because they belong to distinct sectors. Thus a
single path eigenvector supplies \(k+1\) independent bulk eigenvectors.
Does this conclusion survive when we restore the Motzkin boundary terms?

\subsection{Which sectors do the boundaries distinguish?}\label{sec:common-ends}
For \(k\geq2\) the \(k+1\) copies of the bulk Hamiltonian give
rise to two families of open-chain Hamiltonians. The two
\emph{extreme sectors}, \(\HH_{k,0}\) and \(\HH_{0,k}\), have only
one kind of unmatched letter. The \(k-1\) \emph{interior sectors}
have both unmatched downs and unmatched ups. We will show that
sectors in the same family have identical spectra.

Consider first \(L=k=4\). Each sector contains a single word and
no bulk move is possible. The words \(dddd\) and \(uuuu\) each pay
one boundary penalty. The other three, \(dddu\), \(dduu\) and \(duuu\),
all begin with a down and end with an up, so each pays two.
Thus the five bulk zero modes give a pair at energy one and a triplet
at energy two within \(\mathcal W_{4,4}\).

For \(L>k\) the first and last unmatched letters need not occupy the
ends of the chain. Recall that \(w=M_0a_1M_1\cdots a_kM_k\), with
\(a_1\cdots a_k=d^pu^q\). A nonempty balanced block can neither
begin with a down nor end with an up. Thus, for \(k>0\),
\[
 \begin{aligned}
 w_1=d &\quad\Longleftrightarrow\quad M_0=\emptyword
                                  \ \text{and}\ p>0,\\
 w_L=u &\quad\Longleftrightarrow\quad M_k=\emptyword
                                  \ \text{and}\ q>0.
 \end{aligned}
\]
The common path \(\alpha\) tells us whether an unmatched letter
reaches either end. The reduced word tells us which way it points.
We record the first piece of information by two projectors on
\(\mathcal V_{L,k}\),
\begin{equation}\label{eq:path-ends}
 A_{L,k}\ket\alpha=\id_{\{M_0=\emptyword\}}\ket\alpha,\qquad
 Z_{L,k}\ket\alpha=\id_{\{M_k=\emptyword\}}\ket\alpha .
\end{equation}
Here the indicator is one when its condition holds and zero otherwise.
Restoring the orientations with \(T_{p,q}\) as in \eqref{eq:path-unitary}
and applying \eqref{eq:ends} gives
\begin{equation}\label{eq:ends-tests}
 \begin{aligned}
  T_{p,q}^\dagger P_1^d T_{p,q}&=\id_{\{p>0\}}A_{L,k},\\
  T_{p,q}^\dagger P_L^u T_{p,q}&=\id_{\{q>0\}}Z_{L,k}.
 \end{aligned}
\end{equation}
For instance, \(\alpha=uffu\) has both end blocks empty. Its three
physical words \(uffu,dffu,dffd\) pay the right penalty, both
penalties and the left penalty, respectively.

For \(k>0\) we add these terms to the common bulk matrix in
\eqref{eq:bulk-matrix}. Suppressing the subscripts \(L,k\) on
\(B,A,Z\), we obtain
\begin{equation}\label{eq:common-full}
 T_{p,k-p}^\dagger H_{p,k-p}T_{p,k-p}
  =\left\{\begin{array}{@{}l@{\;}l@{}}
  B+Z,   &p=0,\\
  B+A+Z, &1\leq p\leq k-1,\\
  B+A,   &p=k .
  \end{array}\right.
\end{equation}
At \(k=1\) only the two extreme sectors occur. At \(k=0\) both
boundary penalties vanish on every word, so \(H_{0,0}=B_{L,0}\), which is nothing but the Hamiltonian on the ground state sector.

Omitting the right boundary projector leaves \(B+A\) for every
\(p>0\), recovering the spectral equivalence observed by Bravyi
\emph{et al.}~\cite{BCMNS} after Eq.~(25) of their Supplemental
Material. Restoring it distinguishes \(q=0\) from \(q>0\) among
these sectors.

The boundary terms are diagonal in the word basis. They leave every
edge of the connectivity graph intact and hence preserve exactly the
same connected sectors. Equation~\eqref{eq:common-full} groups these
sectors according to their Hamiltonian matrices.

\subsection{Eigenstates and spectral multiplicities}\label{sec:open-degeneracy}
For each \(k>0\) choose the representative of the extreme pair to be
\(H^{\mathrm{ext}}_{L,k}=B+A\). For \(k\geq2\) let
\(H^{\mathrm{int}}_{L,k}=B+A+Z\). We now construct the eigenstates
of each family from those of its representative.

\paragraph*{The interior sectors.}
Let \(\ket\psi=\sum_\alpha c_\alpha\ket\alpha\) be a normalized eigenvector of
\(H^{\mathrm{int}}_{L,k}\) with energy \(E\). Since the middle line of
\eqref{eq:common-full} is independent of \(p\), the \(k-1\) states
\begin{equation}\label{eq:interior-copies}
 T_{p,k-p}\ket\psi=\sum_\alpha c_\alpha\ket{\alpha,p,k-p},
 \qquad p=1,\ldots,k-1,
\end{equation}
are mutually orthogonal eigenvectors of \(\HM\) at energy \(E\).
For example, in Table~\ref{tab:four-splits} the coefficient of
\(w_\ast\) in \(\HH_{2,1}\) becomes the coefficient of \(w'\) in
\(\HH_{1,2}\). This replacement is made for every path in the
superposition. We need to determine the amplitudes \(c_\alpha\)
only once, by diagonalizing \(B+A+Z\).

\paragraph*{The extreme sectors.}
Here the two matrices \(B+A\) and \(B+Z\) differ by an exchange of
ends. Reverse the chain and interchange ups and downs by the unitary
operator
\begin{equation}\label{eq:rev-invert}
 \begin{gathered}
  \mathcal R\ket{w_1\cdots w_L}=\ket{\overline w_L\cdots\overline w_1},\\
  \overline u=d,\quad\overline d=u,\quad\overline f=f .
 \end{gathered}
\end{equation}
This operation exchanges \(U_i\) with \(D_{L-i}\), sends \(F_i\)
to \(F_{L-i}\) and exchanges \(P_1^d\) with \(P_L^u\). Hence
\([\mathcal R,\HM]=0\). It preserves matched pairs and sends the
reduced word \(d^pu^q\) to \(d^qu^p\). Thus each eigenvector
\(\ket\phi\) of \(H^{\mathrm{ext}}_{L,k}\) gives the orthogonal pair
\(T_{k,0}\ket\phi\) and \(\mathcal R T_{k,0}\ket\phi\) at the same
energy in \(\HH_{k,0}\) and \(\HH_{0,k}\), respectively.

\begin{theorem}[Spectral multiplicities of the open chain]\label{thm:open-spectrum}
For \(L\geq1\) the open colorless Motzkin Hamiltonian is unitarily
equivalent to
\begin{equation}\label{eq:spectral-sum}
 \HM\simeq B_{L,0}
 \ \oplus\ \bigoplus_{k=1}^{L}
       \bigl(H^{\mathrm{ext}}_{L,k}\otimes I_2\bigr)
 \ \oplus\ \bigoplus_{k=2}^{L}
       \bigl(H^{\mathrm{int}}_{L,k}\otimes I_{k-1}\bigr).
\end{equation}
\end{theorem}
\begin{proof}
Apply the two constructions above to an orthonormal eigenbasis of
each representative. Together with an eigenbasis of the balanced
sector these states exhaust the orthogonal sum \eqref{eq:sum}.
\end{proof}

This answers the question at the beginning of Section~\ref{sec:common}.
For the \((L+1)(L+2)/2\) connected sectors in \eqref{eq:count},
it suffices to diagonalize the balanced block, \(L\) extreme
representatives and \(L-1\) interior representatives, a total of
\(2L\) matrices.

Having established the unitary equivalence of the sectors within each family, it is natural to ask whether the extreme and interior sectors are themselves unitarily equivalent for a given \(k\geq2\). In other words, can we further reduce the spectral problem to a single representative Hamiltonian for each \(k\)?
Their matrices differ by the projector \(Z\), which is nonzero since
\(Z\ket{f^{L-k}u^k}=\ket{f^{L-k}u^k}\). Their traces therefore differ,
so their spectra, counted with multiplicity, cannot agree in full.
Individual energies may still coincide. If \(E\) has multiplicities
\(m^{\mathrm{ext}}_{L,k}(E)\) and \(m^{\mathrm{int}}_{L,k}(E)\)
in the two representatives, its multiplicity within \(\mathcal W_{L,k}\)
is
\begin{equation}\label{eq:fixed-k-multiplicity}
 m_{L,k}(E)=2m^{\mathrm{ext}}_{L,k}(E)
                 +(k-1)m^{\mathrm{int}}_{L,k}(E).
\end{equation}
Contributions at the same energy from different \(k\) add.
The factors \(2\) and \(k-1\) count copies of each eigenvector.
For instance, at \(k=2\) there is only one interior sector, so
this argument forces no degeneracy there. The energies and their
multiplicities within each representative remain to be determined.

\subsection{How large are the representative matrices?}
\label{sec:scale}
How do the \(2L\) matrices of Theorem~\ref{thm:open-spectrum}
compare in size with the original matrix of dimension \(3^L\)?
How much computational advantage do we attain? We present the answers here while Appendix~\ref{app:dimensions} gives
the derivations.

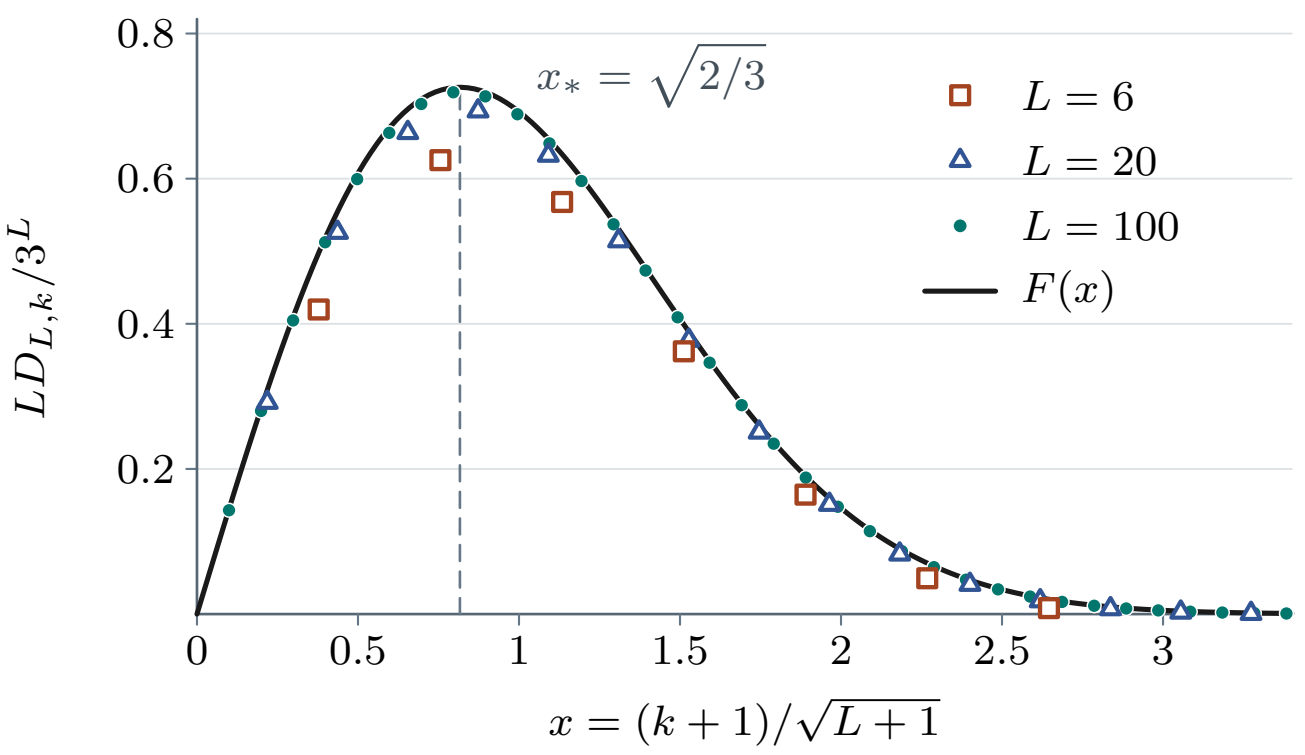
\begin{figure}[!htbp]
\centering
\begin{tikzpicture}[x=21.3mm,y=48mm,font=\footnotesize,
    line cap=round,line join=round,inner sep=1pt]
  \definecolor{scaleteal}{HTML}{00766C}
  \definecolor{scaleblue}{HTML}{315594}
  \foreach \y in {0.2,0.4,0.6,0.8}{
    \draw[baseink!24,line width=.32pt] (0,\y)--(3.4,\y);
    \draw[baseink] (0,\y)--++(-2pt,0);
    \node[anchor=east] at ([xshift=-3pt]0,\y) {\(\y\)};
  }
  \draw[baseink!85!black,line width=.5pt] (0,.82)--(0,0)--(3.4,0);
  \foreach \x in {0,0.5,1,1.5,2,2.5,3}{
    \draw[baseink] (\x,0)--++(0,-2pt);
    \node[anchor=north] at ([yshift=-3pt]\x,0) {\(\x\)};
  }
  \node[rotate=90] at (-.51,.41) {\(L D_{L,k}/3^L\)};
  \node at (1.7,-.148) {\(x=(k+1)/\sqrt{L+1}\)};
  \draw[baseink,densely dashed,line width=.5pt] (.816497,0)--(.816497,.725912);
  \node[anchor=west,text=baseink!65!black] at (1.035,.743) {\(x_\ast=\sqrt{2/3}\)};
  \draw[black!90,line width=.96pt] plot coordinates {
    (0.0000000,0.0000000) (0.0200000,0.0293074) (0.0400000,0.0585620) (0.0600000,0.0877113)
    (0.0800000,0.1167031) (0.1000000,0.1454855) (0.1200000,0.1740074) (0.1400000,0.2022185)
    (0.1600000,0.2300692) (0.1800000,0.2575112) (0.2000000,0.2844973) (0.2200000,0.3109816)
    (0.2400000,0.3369199) (0.2600000,0.3622693) (0.2800000,0.3869889) (0.3000000,0.4110393)
    (0.3200000,0.4343833) (0.3400000,0.4569856) (0.3600000,0.4788131) (0.3800000,0.4998348)
    (0.4000000,0.5200219) (0.4200000,0.5393480) (0.4400000,0.5577892) (0.4600000,0.5753237)
    (0.4800000,0.5919324) (0.5000000,0.6075986) (0.5200000,0.6223080) (0.5400000,0.6360489)
    (0.5600000,0.6488121) (0.5800000,0.6605907) (0.6000000,0.6713804) (0.6200000,0.6811795)
    (0.6400000,0.6899882) (0.6600000,0.6978095) (0.6800000,0.7046485) (0.7000000,0.7105126)
    (0.7200000,0.7154112) (0.7400000,0.7193561) (0.7600000,0.7223608) (0.7800000,0.7244409)
    (0.8000000,0.7256139) (0.8200000,0.7258988) (0.8400000,0.7253166) (0.8600000,0.7238895)
    (0.8800000,0.7216413) (0.9000000,0.7185973) (0.9200000,0.7147837) (0.9400000,0.7102281)
    (0.9600000,0.7049590) (0.9800000,0.6990057) (1.0000000,0.6923985) (1.0200000,0.6851681)
    (1.0400000,0.6773461) (1.0600000,0.6689642) (1.0800000,0.6600546) (1.1000000,0.6506499)
    (1.1200000,0.6407826) (1.1400000,0.6304853) (1.1600000,0.6197905) (1.1800000,0.6087307)
    (1.2000000,0.5973380) (1.2200000,0.5856442) (1.2400000,0.5736807) (1.2600000,0.5614784)
    (1.2800000,0.5490677) (1.3000000,0.5364782) (1.3200000,0.5237389) (1.3400000,0.5108782)
    (1.3600000,0.4979234) (1.3800000,0.4849012) (1.4000000,0.4718371) (1.4200000,0.4587560)
    (1.4400000,0.4456816) (1.4600000,0.4326366) (1.4800000,0.4196427) (1.5000000,0.4067207)
    (1.5200000,0.3938901) (1.5400000,0.3811694) (1.5600000,0.3685762) (1.5800000,0.3561267)
    (1.6000000,0.3438361) (1.6200000,0.3317188) (1.6400000,0.3197879) (1.6600000,0.3080553)
    (1.6800000,0.2965321) (1.7000000,0.2852283) (1.7200000,0.2741529) (1.7400000,0.2633139)
    (1.7600000,0.2527183) (1.7800000,0.2423723) (1.8000000,0.2322811) (1.8200000,0.2224491)
    (1.8400000,0.2128797) (1.8600000,0.2035757) (1.8800000,0.1945391) (1.9000000,0.1857711)
    (1.9200000,0.1772723) (1.9400000,0.1690424) (1.9600000,0.1610808) (1.9800000,0.1533861)
    (2.0000000,0.1459565) (2.0200000,0.1387896) (2.0400000,0.1318825) (2.0600000,0.1252319)
    (2.0800000,0.1188342) (2.1000000,0.1126853) (2.1200000,0.1067808) (2.1400000,0.1011159)
    (2.1600000,0.0956858) (2.1800000,0.0904852) (2.2000000,0.0855088) (2.2200000,0.0807509)
    (2.2400000,0.0762058) (2.2600000,0.0718677) (2.2800000,0.0677305) (2.3000000,0.0637884)
    (2.3200000,0.0600351) (2.3400000,0.0564645) (2.3600000,0.0530706) (2.3800000,0.0498472)
    (2.4000000,0.0467882) (2.4200000,0.0438875) (2.4400000,0.0411391) (2.4600000,0.0385372)
    (2.4800000,0.0360757) (2.5000000,0.0337491) (2.5200000,0.0315515) (2.5400000,0.0294775)
    (2.5600000,0.0275215) (2.5800000,0.0256784) (2.6000000,0.0239429) (2.6200000,0.0223100)
    (2.6400000,0.0207748) (2.6600000,0.0193325) (2.6800000,0.0179785) (2.7000000,0.0167084)
    (2.7200000,0.0155179) (2.7400000,0.0144028) (2.7600000,0.0133590) (2.7800000,0.0123829)
    (2.8000000,0.0114705) (2.8200000,0.0106185) (2.8400000,0.0098234) (2.8600000,0.0090819)
    (2.8800000,0.0083909) (2.9000000,0.0077475) (2.9200000,0.0071488) (2.9400000,0.0065921)
    (2.9600000,0.0060748) (2.9800000,0.0055945) (3.0000000,0.0051489) (3.0200000,0.0047356)
    (3.0400000,0.0043528) (3.0600000,0.0039983) (3.0800000,0.0036704) (3.1000000,0.0033671)
    (3.1200000,0.0030870) (3.1400000,0.0028283) (3.1600000,0.0025897) (3.1800000,0.0023697)
    (3.2000000,0.0021669) (3.2200000,0.0019803) (3.2400000,0.0018086) (3.2600000,0.0016507)
    (3.2800000,0.0015056) (3.3000000,0.0013724) (3.3200000,0.0012502) (3.3400000,0.0011382)
    (3.3600000,0.0010355) (3.3800000,0.0009415) (3.4000000,0.0008555)
  };
  \draw[scaleteal] plot[only marks,mark=*,mark size=1.30pt,
    mark options={fill=scaleteal,draw=white,line width=.28pt}] coordinates {
    (0.0995037,0.1430826) (0.1990074,0.2799063) (0.2985112,0.4046641) (0.3980149,0.5124075)
    (0.4975186,0.5993688) (0.5970223,0.6631690) (0.6965260,0.7028980) (0.7960298,0.7190662)
    (0.8955335,0.7134422) (0.9950372,0.6888020) (1.0945409,0.6486232) (1.1940446,0.5967585)
    (1.2935483,0.5371233) (1.3930521,0.4734234) (1.4925558,0.4089424) (1.5920595,0.3463994)
    (1.6915632,0.2878768) (1.7910669,0.2348123) (1.8905707,0.1880427) (1.9900744,0.1478848)
    (2.0895781,0.1142379) (2.1890818,0.0866935) (2.2885855,0.0646409) (2.3880893,0.0473602)
    (2.4875930,0.0340985) (2.5870967,0.0241265) (2.6866004,0.0167765) (2.7861041,0.0114646)
    (2.8856079,0.0076996) (2.9851116,0.0050818) (3.0846153,0.0032960) (3.1841190,0.0021007)
    (3.2836227,0.0013155) (3.3831264,0.0008095)
  };
  \draw[scaleblue] plot[only marks,mark=triangle*,mark size=2.05pt,
    mark options={fill=white,draw=scaleblue,line width=.78pt}] coordinates {
    (0.2182179,0.2916843) (0.4364358,0.5259605) (0.6546537,0.6634658) (0.8728716,0.6933054)
    (1.0910895,0.6322095) (1.3093073,0.5142974) (1.5275252,0.3771932) (1.7457431,0.2506346)
    (1.9639610,0.1511255) (2.1821789,0.0826309) (2.4003968,0.0408615) (2.6186147,0.0181936)
    (2.8368326,0.0072468) (3.0550505,0.0025594) (3.2732684,0.0007918)
  };
  \draw[markink] plot[only marks,mark=square*,mark size=1.68pt,
    mark options={fill=white,draw=markink,line width=.82pt}] coordinates {
    (0.3779645,0.4197531) (0.7559289,0.6255144) (1.1338934,0.5679012) (1.5118579,0.3621399)
    (1.8898224,0.1646091) (2.2677868,0.0493827) (2.6457513,0.0082305)
  };
  \draw[markink,line width=.82pt,fill=white] (2.37,.715) ++(-1.68pt,-1.68pt) rectangle ++(3.36pt,3.36pt);
  \draw[scaleblue,line width=.78pt,fill=white] (2.37,.625) ++(0,2.05pt) --++(1.775pt,-3.075pt)--++(-3.55pt,0)--cycle;
  \fill[scaleteal] (2.37,.535) circle[radius=1.2pt];
  \draw[black!90,line width=.96pt] (2.26,.445)--(2.48,.445);
  \foreach \v/\txt in {.715/{L=6},.625/{L=20},.535/{L=100},.445/{F(x)}}{
    \node[anchor=west] at (2.54,\v) {\(\txt\)};
  }
\end{tikzpicture}
\caption{Scaling collapse of the sector dimensions. Each symbol
shows the exact \(D_{L,k}\) for one integer \(k\), rescaled as in
Eq.~\eqref{eq:collapse}. The solid curve gives the limit \(F(x)\)
and the dashed line locates its maximum.}
\label{fig:collapse}
\end{figure}

\paragraph*{The largest sector.}
Recall that \(D_{L,k}\) counts the states in \emph{one} sector with
\(p+q=k\). It is of order \(3^L/L^{3/2}\) at fixed \(k\), while
\(D_{L,L-s}\sim L^s/s!\) at fixed \(s\). The largest sectors lie
between these limits. For \(k=O(\sqrt L)\),
put \(x=(k+1)/\sqrt{L+1}\). Then
\begin{equation}\label{eq:collapse}
 \frac{L D_{L,k}}{3^L}\sim F(x),\qquad
 F(x)=\frac{3\sqrt{3}}{2\sqrt{\pi}}\,x e^{-3x^2/4}.
\end{equation}
The data in Fig.~\ref{fig:collapse} approach a common curve. Its peak
gives the location \(k_\ast\) and dimension \(D_{\max}(L)\) of the
largest sector,
\begin{equation}\label{eq:largest-scale}
 \frac{k_\ast+1}{\sqrt{L+1}}\longrightarrow\sqrt{\frac23},
 \qquad
 D_{\max}(L)\sim\frac{3}{\sqrt{2\pi e}}\,\frac{3^L}{L}.
\end{equation}

\paragraph*{Combined dimension.}
Write \(\mathsf T_{L,m}=\dim\HH_L^{(m)}\) for the number of states
of magnetization \(m\), taking \(\mathsf T_{L,m}=0\) for \(|m|>L\).
Summing the dimensions in Eq.~\eqref{eq:spectral-sum} once per
representative gives
\begin{equation}\label{eq:sum-reps}
 \begin{aligned}
 R_L&=D_{L,0}+D_{L,1}+2\sum_{k=2}^L D_{L,k}\\
    &=\sum_{m=0}^3\mathsf T_{L,m}
      \sim 2\sqrt{\frac3\pi}\,\frac{3^L}{\sqrt L}.
 \end{aligned}
\end{equation}
The second line is a counting identity. Diagonalizing just those
four magnetization subspaces would miss, for instance, the
extreme sectors with \(k>3\). On six sites the largest block has
dimension \(76\), while \(R_6=407\) counts the eigenvalues before
we restore the copies. Different entries in this list can still
coincide, as we will see in Section~\ref{sec:six-site}.

\paragraph*{Cost of a full diagonalization.}
Dense diagonalization of a matrix of dimension \(d\) takes work of
order \(d^3\). Table~\ref{tab:scale} compares the sums of \(d^3\)
over the matrices in each decomposition.

\begin{table}[!htbp]
\caption{Four ways to compute the full spectrum. Matrix counts
are exact. The last two columns give the large-\(L\) scalings
up to constant factors.}\label{tab:scale}
\centering
\footnotesize
\setlength{\tabcolsep}{3pt}
\renewcommand{\arraystretch}{1.30}
\begin{tabular*}{\columnwidth}{@{\extracolsep{\fill}}lccc@{}}
\toprule
Method & Matrices & Largest dimension & Dense work\\
\midrule
Full space & \(1\) & \(3^L\) & \(27^L\)\\
Magnetization & \(2L+1\) & \(3^L/\sqrt L\) & \(27^L/L\)\\
All \((p,q)\) sectors & \(\frac{(L+1)(L+2)}{2}\) & \(3^L/L\) & \(27^L/L^2\)\\
Representatives & \(2L\) & \(3^L/L\) & \(27^L/L^{5/2}\)\\
\bottomrule
\end{tabular*}
\end{table}

The largest sector thus occupies a fraction approximately
\(0.726/L\) of the full Hilbert space at large \(L\).
Resolving reduced words within each magnetization block reduces
the largest dimension by a factor of order \(\sqrt L\).
Omitting equivalent copies saves
a further factor of order \(\sqrt L\) in work. The dense cost remains
exponential. Sparse calculations of a few levels require a separate
estimate.

\paragraph*{Sectors accessible to analytical study.}
Which of these matrices should we try to solve first? Let
\(s=L-k\). In a word with \(r\) matched pairs the \(s\) sites
outside the reduced word consist of \(2r\) paired steps and
\(s-2r\) flats. When \(s\) is small, only a few types of
configurations can occur, even on a long chain.

\begin{table}[!htb]
\caption{Dimension of one \((p,q)\)-sector with \(p+q=L-s\).
The leading term is for fixed \(s\) as \(L\) grows. The last
column gives the exact dimensions on six sites.}
\label{tab:small-s}
\centering
\footnotesize
\setlength{\tabcolsep}{2pt}
\renewcommand{\arraystretch}{1.48}
\begin{tabular*}{\columnwidth}{@{\extracolsep{\fill}}ccccc@{}}
\toprule
\(s\) & \(k\) & Exact \(D_{L,k}\) & Leading term & \(L=6\)\\
\midrule
\(0\) & \(L\)   & \(1\) & \(1\) & \(1\)\\
\(1\) & \(L-1\) & \(L\) & \(L\) & \(6\)\\
\(2\) & \(L-2\) & \(\binom{L}{2}+L-1\) & \(L^2/2\) & \(20\)\\
\(3\) & \(L-3\) & \(\binom{L}{3}+L(L-2)\) & \(L^3/6\) & \(44\)\\
\(4\) & \(L-4\) & \(\binom{L}{4}+L^2(L-3)/2\) & \(L^4/24\) & \(69\)\\
\bottomrule
\end{tabular*}
\end{table}

Two simplifications work together here. Counting the paths gives
the polynomial dimensions in Table~\ref{tab:small-s}, derived in
Appendix~\ref{app:scaling}. The nonlocal unitary symmetries allow
us to obtain the states in all \(L-s+1\) sectors from at most two
such matrices. For example, at \(s=1\) there are \(L\) sectors,
each with \(L\) possible positions of the flat. For \(L\geq3\)
we need only consider the motion of the flat with two different
boundary conditions. Solving these two problems gives all \(L^2\)
states, as we show in Section~\ref{sec:one-flat}.

\paragraph*{Summary.}
We can now see why \(2L\) matrices suffice to reconstruct the full spectrum.
\begin{enumerate}
 \setlength{\itemsep}{3pt}
 \setlength{\parsep}{0pt}
 \item \emph{Connected sectors.}
 The local moves connect exactly the words with the same reduction
 \(d^pu^q\). At fixed \(k=p+q\) there are \(k+1\) orthogonal sectors.

 \item \emph{Common path space.}
 The balanced blocks give a common path basis for all \(k+1\) sectors.
 Separating the path from the choice of reduced word gives
 \[
  \HH_L\simeq\bigoplus_{k=0}^L
  \underbrace{\mathcal V_{L,k}}_{\text{balanced blocks}}
  \otimes
  \underbrace{\mathbb C^{k+1}}_{\text{choice of reduced word}} .
 \]

 \item \emph{Bulk Hamiltonian.}
 The bulk acts only on the path factor, so all \(k+1\) sectors share
 the same matrix \(B_{L,k}\).

 \item \emph{Boundary terms.}
 Both boundary projectors preserve every sector. They vanish in the
 balanced sector \(k=0\). For \(k>0\) the two extreme sectors have
 unitarily equivalent matrices \(B+A\) and \(B+Z\). For \(k\geq2\)
 the \(k-1\) interior sectors all have the matrix \(B+A+Z\).

 \item \emph{Spectral multiplicities.}
 Each extreme eigenvector and its image under \(\mathcal R\) form a pair
 of equal energy. Each interior eigenvector gives \(k-1\) states of
 equal energy with identical path amplitudes and different reduced words. Recall that the extreme eigenvectors correspond to the partitions \((0,k)\) and \((k,0)\), whereas the interior eigenvectors correspond to the remaining \(k-1\) partitions, \((j,k-j)\) for \(1\leq j\leq k-1\).

 \item \emph{Remaining spectral problem.}
 For the \((L+1)(L+2)/2\) connected sectors we need one matrix for the
 balanced sector, \(L\) for the extreme pairs and \(L-1\) for the interior
 families. The largest of the \(2L\) matrices has dimension of
 order \(3^L/L\), and their dimensions sum to order
 \(3^L/\sqrt L\). For fixed \(s=L-k\), at most two
 representatives suffice and each has dimension asymptotic to
 \(L^s/s!\).
\end{enumerate}

\section{Exact spectrum at \texorpdfstring{\(k=L-1\)}{k = L - 1}}
\label{sec:one-flat}
We begin with the first two rows of Table~\ref{tab:small-s}.
For \(s=0\) every word is already reduced. No bulk move acts on
\(\ket{d^p u^{L-p}}\), so its energy is the number of boundary
penalties it incurs. The two states \(\ket{d^L}\) and \(\ket{u^L}\)
have \(E=1\). The other \(L-1\) states have \(E=2\), since each
begins with \(d\) and ends with \(u\). These multiplicities refer
to \(k=L\). Other sectors can contribute at the same energies.

For \(s=1\) the single remaining site must contain a flat, since
a matched pair requires two sites. The flat can exchange places
with its neighbors. We now solve this first dynamical problem for
every \(L\geq2\).

The motion of the flat is reminiscent of a single magnon.
For example, a single mobile peak in the Fredkin chain gives a one-magnon
problem~\cite[Sec.~2.3]{SKFredkin}. In the periodic free Motzkin
chain a single up or down propagates on a flat
background~\cite[\mbox{Eqs.~(4.4)--(4.6)}]{SalPK}. In the periodic
Motzkin chain a single flat can propagate around a cycle of
configurations as an exact spin wave~\cite[\mbox{Eqs.~(38)--(40)}]{SKB}.
Here the flat moves on an interval. Placing it at an end can remove
a boundary penalty and bind the flat to that end.

\subsection{Motion of the flat step}\label{sec:one-motion}

Fix \(a_1\cdots a_{L-1}=d^pu^q\) and denote by
\begin{equation}\label{eq:one-basis}
 \ket{j;p,q}=\ket{a_1\cdots a_{j-1}f a_j\cdots a_{L-1}}
\end{equation}
the state with the flat at site \(j\). Note that the subscripts on \(a_i\) label positions in the reduced word, while \(j\) in \(\ket{j;p,q}\) specifies the physical position of the flat \(f\). Consequently, \(a_i\) occupies physical site \(i\) for \(i<j\) and site \(i+1\) for \(i\geq j\).

The \(L\) choices of \(j\)
give a basis of \(\HH_{p,q}\). For instance, inserting the flat
into \(ddu\) gives the sequence of moves
\[
 fddu\ \longleftrightarrow\ dfdu\ \longleftrightarrow\
 ddfu\ \longleftrightarrow\ dduf .
\]
Neither \(ff\) nor \(ud\) can occur, so every \(F_i\) annihilates
this whole sector. The flat exchanges places with either neighbor
with the same matrix element \(-1/2\).

Write \(\ket j\) for the common position basis and
\(P_j=\ket j\bra j\). The bulk matrix and the two end tests
of Eq.~\eqref{eq:path-ends} become
\begin{equation}\label{eq:one-bulk}
 \begin{aligned}
 B&=\tfrac12\sum_{j=1}^{L-1}
       (\ket j-\ket{j+1})(\bra j-\bra{j+1}),\\
 A&=I-P_1,\qquad Z=I-P_L .
 \end{aligned}
\end{equation}
For \(d^{L-1}\) only the left end can cost energy. For \(p,q>0\)
the flat pays no penalty at the end it occupies, while the other
end still costs one unit of energy. Thus the two
representatives in Eq.~\eqref{eq:common-full} are
\begin{equation}\label{eq:one-matrices}
 \begin{aligned}
 H^{\mathrm{ext}}_{L,L-1}&=B+I-P_1,\\
 H^{\mathrm{int}}_{L,L-1}&=B+2I-P_1-P_L .
 \end{aligned}
\end{equation}
The second line applies for \(L\geq3\). Reflection with spin
inversion gives the partner of the first line in \(u^{L-1}\).

\subsection{Energies, eigenstates and multiplicities}
\label{sec:one-result}

Having identified the two matrices governing the motion of the
flat, we now turn to their eigenvalue problems. Let \(\psi_j\)
denote the amplitude of finding the flat at site \(j\) in an
eigenstate of energy \(E\). When the flat lies away from the two
ends, it can hop to either of its neighbouring sites with
amplitude \(-1/2\). Each of these two possible moves contributes
\(1/2\) to the diagonal matrix element of \(B\). The boundary
terms contribute an additional one or two units of energy
depending on whether we are considering the extreme or interior
family, respectively.

Thus, from Eq.~\eqref{eq:one-matrices}, the eigenvalue equation
for \(1<j<L\) reads
\[
 E\psi_j=(1+c)\psi_j
 -\frac12(\psi_{j-1}+\psi_{j+1}),
\]
where \(c=1\) for the extreme family and \(c=2\) for the interior
family. Introducing the variable
\[
 x=1+c-E,
\]
we can write the eigenvalue equation for both families in the
common form
\[
 \psi_{j+1}=2x\psi_j-\psi_{j-1}.
\]
We recognize this as the defining recurrence relation for the
Chebyshev polynomials of the second kind,
\[
 \mathsf U_{n+1}(x)
 =2x\mathsf U_n(x)-\mathsf U_{n-1}(x),
\]
with \(\mathsf U_{-1}(x)=0\) and \(\mathsf U_0(x)=1\).
Consequently, the amplitudes \(\psi_j\) can be expressed as
linear combinations of \(\mathsf U_{j-1}(x)\) and
\(\mathsf U_{j-2}(x)\). The eigenvalue equation at the left
end determines this linear combination up to an overall
normalization. The boundary condition at site \(L\) then gives
a polynomial equation in \(x\) for each representative.

We give the derivation in Appendix~\ref{app:one-flat}.
Suppressing the argument \(x\) of the Chebyshev polynomials,
we define the two quantization polynomials
\begin{equation}\label{eq:one-polys}
 \begin{aligned}
 g_{\mathrm{ext}}(x)&=\mathsf U_L-4\mathsf U_{L-1}+3\mathsf U_{L-2},\\
 g_{\mathrm{int}}(x)&=\mathsf U_L-6\mathsf U_{L-1}+9\mathsf U_{L-2}.
 \end{aligned}
\end{equation}
Each root \(x\) of \(g_{\mathrm{ext}}\) gives \(E=2-x\), and each
root \(x\) of \(g_{\mathrm{int}}\) gives \(E=3-x\).
In either representative
the corresponding normalized state is
\begin{equation}\label{eq:one-state}
 \begin{aligned}
 \ket{\Psi_x^{p,q}}&=
 \frac{\sum_{j=1}^L\phi_j(x)\ket{j;p,q}}
      {(\sum_{j=1}^L|\phi_j(x)|^2)^{1/2}},\\
 \phi_j(x)&=\mathsf U_{j-1}(x)-3\mathsf U_{j-2}(x).
 \end{aligned}
\end{equation}
The interior states have the same amplitudes for all \(p,q>0\).
For \(u^{L-1}\) reverse the amplitudes of the \(d^{L-1}\) state.

As shown in Appendix~\ref{app:one-flat}, each representative has
a simple spectrum and the two spectra are disjoint. Hence Eq.~\eqref{eq:fixed-k-multiplicity} determines
every multiplicity within \(\mathcal W_{L,L-1}\).
For \(L\geq3\) there are \(L\) distinct extreme energies
of multiplicity two and \(L\) distinct interior energies of
multiplicity \(L-2\), accounting for \(2L+L(L-2)=L^2\) states.
Sectors at other \(k\) may contribute to the same energies.

For \(x=\cos\theta\) the amplitudes describe standing waves.
There are also roots with \(x>1\). The extreme representative
has one state below its band \([1,3]\), localized at the left
end, with energy tending to \(1/3\). The interior representative
has two states below \([2,4]\). They are even and odd combinations
of waves localized at opposite ends. Both energies tend to \(4/3\),
with a splitting of order \(3^{-L}\). The amplitude of an isolated
end mode falls by a factor of three per site.

\section{The spectrum of the six-site chain}\label{sec:six-site}

We compute the spectrum of the open spin-1 Motzkin chain at \(L=6\)
in two ways. First we diagonalize the full Hamiltonian in the product
basis. We then diagonalize each connected sector separately, without
assuming that any two sectors have the same spectrum. This lets us
test the predicted equivalences before using them to reconstruct the
spectrum from just twelve matrices of reduced sizes. We use the results to independently test
the solution of Section~\ref{sec:one-flat} at \(k=5\).

\subsection{Direct diagonalization}\label{sec:six-direct}

We order the \(3^6=729\) words lexicographically using the local
ordering \(u,f,d\). Let \(I\) be the one-site identity and let
\(h=U+D+F\) be the \(9\times9\) matrix defined by \eqref{eq:bonds}.
In this basis the matrix we diagonalize is
\begin{equation}\label{eq:six-direct}
 \begin{aligned}
  \HM&=\sum_{i=1}^{5} I^{\otimes(i-1)}\otimes h\otimes I^{\otimes(5-i)}
  \\ &\quad{}+\ket d\bra d\otimes I^{\otimes5}
  +I^{\otimes5}\otimes\ket u\bra u .
 \end{aligned}
\end{equation}
We keep the full \(729\times729\) matrix throughout this calculation.
Neither the magnetization nor the reduced word enters its construction.

We count each energy once for every independent eigenstate.
For example, the first five entries of the ordered list, rounded
to eight decimal places, are
\[
 0,\,
  \underbrace{0.01070411,\,0.01070411}_{\text{first doublet}},\,
  \underbrace{0.02723948,\,0.02723948}_{\text{second doublet}},\,\ldots
\]
There is a unique ground state and the six-site gap is
\(\Delta_6\simeq0.01070411\). In Fig.~\ref{fig:six-full} we place a
tick at each distinct energy \(E\) in the row corresponding to its
multiplicity. Thus the five entries above give one tick in the
first row and two ticks in the second row. Over the entire spectrum
we find \(405\) distinct energies. One of them, \(E=2\), occurs seven
times. 

\subsection{Diagonalization by reduced word}\label{sec:six-resolved}

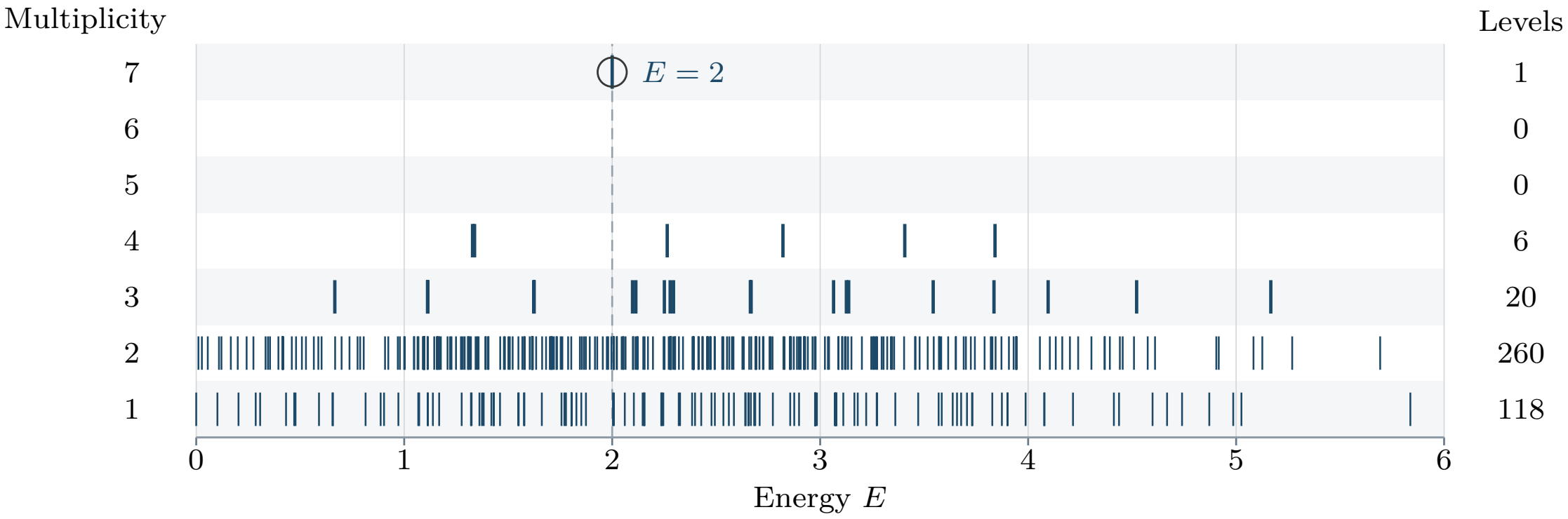
\begin{figure*}[tp]
\centering
\begin{tikzpicture}[x=1.96cm,y=1cm,font=\footnotesize,inner sep=1pt]
\path[use as bounding box] (-1.25,-.72) rectangle (6.76,4.11);
\node[anchor=east] at (-.12,3.930) {Multiplicity};
\node at (6.37,3.930) {Levels};
\fill[pathink!5] (0,0.000) rectangle (6,0.530);
\node at (-.31,0.265) {\(1\)}; \node at (6.37,0.265) {\(118\)};
\node at (-.31,0.795) {\(2\)}; \node at (6.37,0.795) {\(260\)};
\fill[pathink!5] (0,1.060) rectangle (6,1.590);
\node at (-.31,1.325) {\(3\)}; \node at (6.37,1.325) {\(20\)};
\node at (-.31,1.855) {\(4\)}; \node at (6.37,1.855) {\(6\)};
\fill[pathink!5] (0,2.120) rectangle (6,2.650);
\node at (-.31,2.385) {\(5\)}; \node at (6.37,2.385) {\(0\)};
\node at (-.31,2.915) {\(6\)}; \node at (6.37,2.915) {\(0\)};
\fill[pathink!5] (0,3.180) rectangle (6,3.710);
\node at (-.31,3.445) {\(7\)}; \node at (6.37,3.445) {\(1\)};
\foreach \e in {0,1,...,6}{
 \draw[baseink!30,line width=.3pt] (\e,0)--(\e,3.71);
 \draw[baseink,line width=.5pt] (\e,0)--++(0,-.075) node[below,text=black] {\(\e\)};
}
\draw[baseink!76,line width=.55pt] (0,0)--(6,0);
\draw[baseink!70,densely dashed,line width=.5pt] (2,0)--(2,3.71);
\node[below] at (3,-.42) {Energy \(E\)};
\draw[pathink,line width=.48pt,line cap=butt]
  (0,0.108)--++(0,0.315) (0.101955879,0.108)--++(0,0.315) (0.2033074566,0.108)--++(0,0.315) (0.2860261208,0.108)--++(0,0.315) (0.307328372,0.108)--++(0,0.315)
  (0.4318951376,0.108)--++(0,0.315) (0.4711188365,0.108)--++(0,0.315) (0.4774394702,0.108)--++(0,0.315) (0.5903058713,0.108)--++(0,0.315) (0.6550042682,0.108)--++(0,0.315)
  (0.6574321015,0.108)--++(0,0.315) (0.8142766771,0.108)--++(0,0.315) (0.8867688143,0.108)--++(0,0.315) (0.9030543362,0.108)--++(0,0.315) (0.9720086876,0.108)--++(0,0.315)
  (1.0676491326,0.108)--++(0,0.315) (1.072038008,0.108)--++(0,0.315) (1.113136706,0.108)--++(0,0.315) (1.1139238336,0.108)--++(0,0.315) (1.137929256,0.108)--++(0,0.315)
  (1.1680916155,0.108)--++(0,0.315) (1.276357087,0.108)--++(0,0.315) (1.3210743539,0.108)--++(0,0.315) (1.3240952548,0.108)--++(0,0.315) (1.3617571181,0.108)--++(0,0.315)
  (1.3739983921,0.108)--++(0,0.315) (1.3820977785,0.108)--++(0,0.315) (1.4191826222,0.108)--++(0,0.315) (1.4302625222,0.108)--++(0,0.315) (1.4308604523,0.108)--++(0,0.315)
  (1.460661102,0.108)--++(0,0.315) (1.5486538099,0.108)--++(0,0.315) (1.5503919139,0.108)--++(0,0.315) (1.5761010587,0.108)--++(0,0.315) (1.5778325781,0.108)--++(0,0.315)
  (1.6617779461,0.108)--++(0,0.315) (1.7563217724,0.108)--++(0,0.315) (1.7702592374,0.108)--++(0,0.315) (1.7779026157,0.108)--++(0,0.315) (1.8040849637,0.108)--++(0,0.315)
  (1.804567378,0.108)--++(0,0.315) (1.8046397829,0.108)--++(0,0.315) (1.8278981192,0.108)--++(0,0.315) (1.8515629663,0.108)--++(0,0.315) (1.8739000619,0.108)--++(0,0.315)
  (2.0038171214,0.108)--++(0,0.315) (2.0083605239,0.108)--++(0,0.315) (2.0606033672,0.108)--++(0,0.315) (2.1042687808,0.108)--++(0,0.315) (2.1465414872,0.108)--++(0,0.315)
  (2.1543487155,0.108)--++(0,0.315) (2.1550210925,0.108)--++(0,0.315) (2.2359121881,0.108)--++(0,0.315) (2.2387842193,0.108)--++(0,0.315) (2.2458080331,0.108)--++(0,0.315)
  (2.3200149913,0.108)--++(0,0.315) (2.326329384,0.108)--++(0,0.315) (2.3842024712,0.108)--++(0,0.315) (2.3983875716,0.108)--++(0,0.315) (2.4282204773,0.108)--++(0,0.315)
  (2.4775266323,0.108)--++(0,0.315) (2.4936595453,0.108)--++(0,0.315) (2.5347566663,0.108)--++(0,0.315) (2.5610226154,0.108)--++(0,0.315) (2.5853394024,0.108)--++(0,0.315)
  (2.6395713744,0.108)--++(0,0.315) (2.6420083557,0.108)--++(0,0.315) (2.6546148492,0.108)--++(0,0.315) (2.6557474357,0.108)--++(0,0.315) (2.6667147449,0.108)--++(0,0.315)
  (2.6827719829,0.108)--++(0,0.315) (2.687765631,0.108)--++(0,0.315) (2.70907824,0.108)--++(0,0.315) (2.7725209469,0.108)--++(0,0.315) (2.8559346759,0.108)--++(0,0.315)
  (2.8753436204,0.108)--++(0,0.315) (2.8984471753,0.108)--++(0,0.315) (2.975298805,0.108)--++(0,0.315) (2.9757945489,0.108)--++(0,0.315) (2.9774545444,0.108)--++(0,0.315)
  (2.9843951926,0.108)--++(0,0.315) (3.07128057,0.108)--++(0,0.315) (3.0717309013,0.108)--++(0,0.315) (3.0771744193,0.108)--++(0,0.315) (3.0779178291,0.108)--++(0,0.315)
  (3.1112449628,0.108)--++(0,0.315) (3.1645772482,0.108)--++(0,0.315) (3.1806395889,0.108)--++(0,0.315) (3.2212855921,0.108)--++(0,0.315) (3.271909624,0.108)--++(0,0.315)
  (3.2731327099,0.108)--++(0,0.315) (3.361326434,0.108)--++(0,0.315) (3.4713509081,0.108)--++(0,0.315) (3.5695819802,0.108)--++(0,0.315) (3.5845972142,0.108)--++(0,0.315)
  (3.6372819133,0.108)--++(0,0.315) (3.6580149064,0.108)--++(0,0.315) (3.6778064323,0.108)--++(0,0.315) (3.7059833024,0.108)--++(0,0.315) (3.7302654037,0.108)--++(0,0.315)
  (3.7316585694,0.108)--++(0,0.315) (3.827652542,0.108)--++(0,0.315) (3.8737360254,0.108)--++(0,0.315) (3.9006204179,0.108)--++(0,0.315) (3.900931779,0.108)--++(0,0.315)
  (3.9878282195,0.108)--++(0,0.315) (4.0778650054,0.108)--++(0,0.315) (4.0780470753,0.108)--++(0,0.315) (4.2156773677,0.108)--++(0,0.315) (4.4121975769,0.108)--++(0,0.315)
  (4.4370061499,0.108)--++(0,0.315) (4.598197598,0.108)--++(0,0.315) (4.6679667368,0.108)--++(0,0.315) (4.7399877018,0.108)--++(0,0.315) (4.8709927643,0.108)--++(0,0.315)
  (4.9860685737,0.108)--++(0,0.315) (5.0254927116,0.108)--++(0,0.315) (5.8376523682,0.108)--++(0,0.315)
;
\draw[pathink,line width=.48pt,line cap=butt]
  (0.0107041131,0.638)--++(0,0.315) (0.0272394804,0.638)--++(0,0.315) (0.0555367948,0.638)--++(0,0.315) (0.1094020289,0.638)--++(0,0.315) (0.121193899,0.638)--++(0,0.315)
  (0.1664713989,0.638)--++(0,0.315) (0.1996878615,0.638)--++(0,0.315) (0.2423575,0.638)--++(0,0.315) (0.2750449216,0.638)--++(0,0.315) (0.3333266433,0.638)--++(0,0.315)
  (0.3449786508,0.638)--++(0,0.315) (0.3549055282,0.638)--++(0,0.315) (0.3951690217,0.638)--++(0,0.315) (0.4142478401,0.638)--++(0,0.315) (0.4150139153,0.638)--++(0,0.315)
  (0.4163083896,0.638)--++(0,0.315) (0.4186027124,0.638)--++(0,0.315) (0.4595933445,0.638)--++(0,0.315) (0.4800210273,0.638)--++(0,0.315) (0.5080870081,0.638)--++(0,0.315)
  (0.5276349585,0.638)--++(0,0.315) (0.5654954449,0.638)--++(0,0.315) (0.5871458179,0.638)--++(0,0.315) (0.6027195636,0.638)--++(0,0.315) (0.6678195019,0.638)--++(0,0.315)
  (0.6989599054,0.638)--++(0,0.315) (0.7369451622,0.638)--++(0,0.315) (0.7757572971,0.638)--++(0,0.315) (0.7881626206,0.638)--++(0,0.315) (0.8053252188,0.638)--++(0,0.315)
  (0.907868058,0.638)--++(0,0.315) (0.9234487358,0.638)--++(0,0.315) (0.9693312031,0.638)--++(0,0.315) (0.9792592686,0.638)--++(0,0.315) (1,0.638)--++(0,0.315)
  (1.0029165917,0.638)--++(0,0.315) (1.0464665043,0.638)--++(0,0.315) (1.0484939019,0.638)--++(0,0.315) (1.0642589773,0.638)--++(0,0.315) (1.0684377514,0.638)--++(0,0.315)
  (1.089669337,0.638)--++(0,0.315) (1.0926615173,0.638)--++(0,0.315) (1.0965765091,0.638)--++(0,0.315) (1.0967661662,0.638)--++(0,0.315) (1.0972696012,0.638)--++(0,0.315)
  (1.1121409435,0.638)--++(0,0.315) (1.1133197102,0.638)--++(0,0.315) (1.1443879518,0.638)--++(0,0.315) (1.1578230852,0.638)--++(0,0.315) (1.1582670455,0.638)--++(0,0.315)
  (1.1649016631,0.638)--++(0,0.315) (1.168599139,0.638)--++(0,0.315) (1.1762439165,0.638)--++(0,0.315) (1.2083838672,0.638)--++(0,0.315) (1.2203405895,0.638)--++(0,0.315)
  (1.2274343237,0.638)--++(0,0.315) (1.2491258421,0.638)--++(0,0.315) (1.2727771767,0.638)--++(0,0.315) (1.2815683216,0.638)--++(0,0.315) (1.2908643384,0.638)--++(0,0.315)
  (1.3061926262,0.638)--++(0,0.315) (1.3084069795,0.638)--++(0,0.315) (1.3146498097,0.638)--++(0,0.315) (1.3208603652,0.638)--++(0,0.315) (1.3432555811,0.638)--++(0,0.315)
  (1.3510091457,0.638)--++(0,0.315) (1.357703569,0.638)--++(0,0.315) (1.3902193284,0.638)--++(0,0.315) (1.3925226342,0.638)--++(0,0.315) (1.4027109169,0.638)--++(0,0.315)
  (1.4053267946,0.638)--++(0,0.315) (1.4616187181,0.638)--++(0,0.315) (1.4793379811,0.638)--++(0,0.315) (1.484186721,0.638)--++(0,0.315) (1.5007551448,0.638)--++(0,0.315)
  (1.5078737943,0.638)--++(0,0.315) (1.5214403871,0.638)--++(0,0.315) (1.5491458288,0.638)--++(0,0.315) (1.5680673218,0.638)--++(0,0.315) (1.5772510135,0.638)--++(0,0.315)
  (1.5798564505,0.638)--++(0,0.315) (1.6035195787,0.638)--++(0,0.315) (1.6143284737,0.638)--++(0,0.315) (1.6150787909,0.638)--++(0,0.315) (1.6177276328,0.638)--++(0,0.315)
  (1.6178880473,0.638)--++(0,0.315) (1.6344677522,0.638)--++(0,0.315) (1.663160844,0.638)--++(0,0.315) (1.6820176426,0.638)--++(0,0.315) (1.7001112367,0.638)--++(0,0.315)
  (1.7043811147,0.638)--++(0,0.315) (1.7092360194,0.638)--++(0,0.315) (1.7114185063,0.638)--++(0,0.315) (1.719739569,0.638)--++(0,0.315) (1.7320569671,0.638)--++(0,0.315)
  (1.7344205843,0.638)--++(0,0.315) (1.7523850439,0.638)--++(0,0.315) (1.7604383869,0.638)--++(0,0.315) (1.7881385419,0.638)--++(0,0.315) (1.8032647071,0.638)--++(0,0.315)
  (1.8446740734,0.638)--++(0,0.315) (1.8542878219,0.638)--++(0,0.315) (1.8644304119,0.638)--++(0,0.315) (1.87365835,0.638)--++(0,0.315) (1.8922802917,0.638)--++(0,0.315)
  (1.9171484438,0.638)--++(0,0.315) (1.9281226641,0.638)--++(0,0.315) (1.9549141646,0.638)--++(0,0.315) (1.9742590752,0.638)--++(0,0.315) (1.980861231,0.638)--++(0,0.315)
  (1.9961916264,0.638)--++(0,0.315) (2.0065529304,0.638)--++(0,0.315) (2.007207503,0.638)--++(0,0.315) (2.0075437699,0.638)--++(0,0.315) (2.0224600409,0.638)--++(0,0.315)
  (2.0225335301,0.638)--++(0,0.315) (2.0456018442,0.638)--++(0,0.315) (2.0526870011,0.638)--++(0,0.315) (2.0546553703,0.638)--++(0,0.315) (2.064446225,0.638)--++(0,0.315)
  (2.099739569,0.638)--++(0,0.315) (2.101081523,0.638)--++(0,0.315) (2.1122685709,0.638)--++(0,0.315) (2.1209702429,0.638)--++(0,0.315) (2.122430986,0.638)--++(0,0.315)
  (2.1495178044,0.638)--++(0,0.315) (2.1560723733,0.638)--++(0,0.315) (2.1719405836,0.638)--++(0,0.315) (2.1960611158,0.638)--++(0,0.315) (2.247115129,0.638)--++(0,0.315)
  (2.2518240543,0.638)--++(0,0.315) (2.2717248083,0.638)--++(0,0.315) (2.2798548104,0.638)--++(0,0.315) (2.280158628,0.638)--++(0,0.315) (2.2821198933,0.638)--++(0,0.315)
  (2.2923182428,0.638)--++(0,0.315) (2.3010358187,0.638)--++(0,0.315) (2.3028290327,0.638)--++(0,0.315) (2.3208272991,0.638)--++(0,0.315) (2.3404970135,0.638)--++(0,0.315)
  (2.3859256529,0.638)--++(0,0.315) (2.3903299454,0.638)--++(0,0.315) (2.3911052024,0.638)--++(0,0.315) (2.3917323181,0.638)--++(0,0.315) (2.4142844011,0.638)--++(0,0.315)
  (2.4159660483,0.638)--++(0,0.315) (2.4332146405,0.638)--++(0,0.315) (2.436022613,0.638)--++(0,0.315) (2.4566275908,0.638)--++(0,0.315) (2.4570053739,0.638)--++(0,0.315)
  (2.462661664,0.638)--++(0,0.315) (2.4717972241,0.638)--++(0,0.315) (2.4731178492,0.638)--++(0,0.315) (2.4921349201,0.638)--++(0,0.315) (2.493094862,0.638)--++(0,0.315)
  (2.5290124047,0.638)--++(0,0.315) (2.5345645674,0.638)--++(0,0.315) (2.5519832684,0.638)--++(0,0.315) (2.5627358186,0.638)--++(0,0.315) (2.5756296094,0.638)--++(0,0.315)
  (2.583186562,0.638)--++(0,0.315) (2.6261015643,0.638)--++(0,0.315) (2.6329900047,0.638)--++(0,0.315) (2.6587999643,0.638)--++(0,0.315) (2.6687148642,0.638)--++(0,0.315)
  (2.6890688671,0.638)--++(0,0.315) (2.6904139846,0.638)--++(0,0.315) (2.6933110349,0.638)--++(0,0.315) (2.7079983712,0.638)--++(0,0.315) (2.7248367867,0.638)--++(0,0.315)
  (2.7276829603,0.638)--++(0,0.315) (2.7565316763,0.638)--++(0,0.315) (2.7615276326,0.638)--++(0,0.315) (2.7709171699,0.638)--++(0,0.315) (2.8234172759,0.638)--++(0,0.315)
  (2.828706702,0.638)--++(0,0.315) (2.8541840918,0.638)--++(0,0.315) (2.8559185289,0.638)--++(0,0.315) (2.860335997,0.638)--++(0,0.315) (2.8733620964,0.638)--++(0,0.315)
  (2.8885372045,0.638)--++(0,0.315) (2.897906789,0.638)--++(0,0.315) (2.9064038108,0.638)--++(0,0.315) (2.9219869581,0.638)--++(0,0.315) (2.9232059745,0.638)--++(0,0.315)
  (2.9279067321,0.638)--++(0,0.315) (2.940829737,0.638)--++(0,0.315) (2.9632931159,0.638)--++(0,0.315) (2.9736043756,0.638)--++(0,0.315) (2.9781447555,0.638)--++(0,0.315)
  (3.0228510701,0.638)--++(0,0.315) (3.0372730667,0.638)--++(0,0.315) (3.0427278034,0.638)--++(0,0.315) (3.0878375364,0.638)--++(0,0.315) (3.0884319988,0.638)--++(0,0.315)
  (3.105578135,0.638)--++(0,0.315) (3.1066017757,0.638)--++(0,0.315) (3.1188546883,0.638)--++(0,0.315) (3.1232520984,0.638)--++(0,0.315) (3.1340381809,0.638)--++(0,0.315)
  (3.1503408075,0.638)--++(0,0.315) (3.2006338113,0.638)--++(0,0.315) (3.2455957811,0.638)--++(0,0.315) (3.2544266301,0.638)--++(0,0.315) (3.2594900914,0.638)--++(0,0.315)
  (3.2681413064,0.638)--++(0,0.315) (3.2740497951,0.638)--++(0,0.315) (3.2955728489,0.638)--++(0,0.315) (3.3049038224,0.638)--++(0,0.315) (3.3223209516,0.638)--++(0,0.315)
  (3.3400844618,0.638)--++(0,0.315) (3.3458120296,0.638)--++(0,0.315) (3.3557466421,0.638)--++(0,0.315) (3.4035038578,0.638)--++(0,0.315) (3.4559669638,0.638)--++(0,0.315)
  (3.4586888954,0.638)--++(0,0.315) (3.4781099319,0.638)--++(0,0.315) (3.5171322516,0.638)--++(0,0.315) (3.5461094586,0.638)--++(0,0.315) (3.5710651813,0.638)--++(0,0.315)
  (3.5734610135,0.638)--++(0,0.315) (3.5819222534,0.638)--++(0,0.315) (3.6155762343,0.638)--++(0,0.315) (3.652031134,0.638)--++(0,0.315) (3.6529839302,0.638)--++(0,0.315)
  (3.6901389558,0.638)--++(0,0.315) (3.7008059966,0.638)--++(0,0.315) (3.7244055781,0.638)--++(0,0.315) (3.7438306494,0.638)--++(0,0.315) (3.7905790021,0.638)--++(0,0.315)
  (3.8204526583,0.638)--++(0,0.315) (3.8282482299,0.638)--++(0,0.315) (3.843485002,0.638)--++(0,0.315) (3.8717190691,0.638)--++(0,0.315) (3.9075704417,0.638)--++(0,0.315)
  (3.9301588847,0.638)--++(0,0.315) (3.9419658677,0.638)--++(0,0.315) (3.9434451591,0.638)--++(0,0.315) (3.9442476198,0.638)--++(0,0.315) (4.0565710211,0.638)--++(0,0.315)
  (4.1042887556,0.638)--++(0,0.315) (4.1327436325,0.638)--++(0,0.315) (4.1640311914,0.638)--++(0,0.315) (4.2009055624,0.638)--++(0,0.315) (4.2404974111,0.638)--++(0,0.315)
  (4.3042896037,0.638)--++(0,0.315) (4.3675011424,0.638)--++(0,0.315) (4.3686776691,0.638)--++(0,0.315) (4.392834538,0.638)--++(0,0.315) (4.4409561418,0.638)--++(0,0.315)
  (4.4546682274,0.638)--++(0,0.315) (4.5088817075,0.638)--++(0,0.315) (4.5748047319,0.638)--++(0,0.315) (4.6101337041,0.638)--++(0,0.315) (4.9046653353,0.638)--++(0,0.315)
  (4.9164456701,0.638)--++(0,0.315) (5.0834874571,0.638)--++(0,0.315) (5.1259149378,0.638)--++(0,0.315) (5.2696223613,0.638)--++(0,0.315) (5.6926040559,0.638)--++(0,0.315)
;
\draw[pathink,line width=.89pt,line cap=butt]
  (0.6663656182,1.168)--++(0,0.315) (1.112150453,1.168)--++(0,0.315) (1.1135634339,1.168)--++(0,0.315) (1.6231519826,1.168)--++(0,0.315) (1.6248987245,1.168)--++(0,0.315)
  (2.0977121914,1.168)--++(0,0.315) (2.1138384945,1.168)--++(0,0.315) (2.2508976468,1.168)--++(0,0.315) (2.2787698318,1.168)--++(0,0.315) (2.2948556617,1.168)--++(0,0.315)
  (2.6644186059,1.168)--++(0,0.315) (2.6680465883,1.168)--++(0,0.315) (3.064424116,1.168)--++(0,0.315) (3.126045509,1.168)--++(0,0.315) (3.1372286258,1.168)--++(0,0.315)
  (3.5434583922,1.168)--++(0,0.315) (3.835736989,1.168)--++(0,0.315) (4.0960834661,1.168)--++(0,0.315) (4.5216088898,1.168)--++(0,0.315) (5.1667447795,1.168)--++(0,0.315)
;
\draw[pathink,line width=.89pt,line cap=butt]
  (1.3285384586,1.698)--++(0,0.315) (1.338297862,1.698)--++(0,0.315) (2.2646582901,1.698)--++(0,0.315) (2.8210368162,1.698)--++(0,0.315) (3.4068032513,1.698)--++(0,0.315)
  (3.8406653218,1.698)--++(0,0.315)
;
\draw[pathink,line width=.89pt,line cap=butt]
  (2,3.288)--++(0,0.315)
;
\draw[black!78,line width=.53pt] (2,3.445) circle[radius=3.9pt];
\node[anchor=west,text=pathink] at (2.12,3.445) {\(E=2\)};
\end{tikzpicture}
\caption{Direct diagonalization of the \(729\times729\) open-chain
Hamiltonian. A tick in row \(r\) marks a distinct energy shared by
\(r\) eigenstates. The last column counts the ticks in that row.
The only sevenfold level occurs at \(E=2\). At the scale shown,
ticks for closely spaced energy levels may overlap.}
\label{fig:six-full}
\end{figure*}

\begin{figure*}[tp]
\centering
\begin{tikzpicture}[x=1.96cm,y=1cm,font=\footnotesize,inner sep=1pt]
\path[use as bounding box] (-1.25,-.72) rectangle (6.76,13.35);
\node at (-1.10,13.170) {\(k\)};
\node[anchor=east] at (-.12,13.170) {\(\operatorname{red}(w)\)};
\node at (6.37,13.170) {\(D_{6,k}\)};
\fill[baseink!7] (-1.21,12.510) rectangle (6.62,12.950);
\node at (-1.10,12.730) {\(0\)};
\node[anchor=east,text=black!88] at (-.12,12.730) {\(\emptyword\)}; \node at (6.37,12.730) {\(51\)};
\draw[baseink!50,line width=.3pt] (-1.21,12.458)--(6.62,12.458);
\node at (-1.10,11.965) {\(1\)};
\node[anchor=east,text=pathink] at (-.12,12.185) {\(u\)}; \node at (6.37,12.185) {\(76\)};
\node[anchor=east,text=pathink] at (-.12,11.745) {\(d\)}; \node at (6.37,11.745) {\(76\)};
\fill[baseink!7] (-1.21,10.100) rectangle (6.62,11.420);
\draw[baseink!50,line width=.3pt] (-1.21,11.473)--(6.62,11.473);
\node at (-1.10,10.760) {\(2\)};
\node[anchor=east,text=pathink] at (-.12,11.200) {\(uu\)}; \node at (6.37,11.200) {\(69\)};
\node[anchor=east,text=markink] at (-.12,10.760) {\(du\)}; \node at (6.37,10.760) {\(69\)};
\node[anchor=east,text=pathink] at (-.12,10.320) {\(dd\)}; \node at (6.37,10.320) {\(69\)};
\draw[baseink!50,line width=.3pt] (-1.21,10.047)--(6.62,10.047);
\node at (-1.10,9.115) {\(3\)};
\node[anchor=east,text=pathink] at (-.12,9.775) {\(uuu\)}; \node at (6.37,9.775) {\(44\)};
\node[anchor=east,text=markink] at (-.12,9.335) {\(duu\)}; \node at (6.37,9.335) {\(44\)};
\node[anchor=east,text=markink] at (-.12,8.895) {\(ddu\)}; \node at (6.37,8.895) {\(44\)};
\node[anchor=east,text=pathink] at (-.12,8.455) {\(ddd\)}; \node at (6.37,8.455) {\(44\)};
\fill[baseink!7] (-1.21,5.930) rectangle (6.62,8.130);
\draw[baseink!50,line width=.3pt] (-1.21,8.182)--(6.62,8.182);
\node at (-1.10,7.030) {\(4\)};
\node[anchor=east,text=pathink] at (-.12,7.910) {\(uuuu\)}; \node at (6.37,7.910) {\(20\)};
\node[anchor=east,text=markink] at (-.12,7.470) {\(duuu\)}; \node at (6.37,7.470) {\(20\)};
\node[anchor=east,text=markink] at (-.12,7.030) {\(dduu\)}; \node at (6.37,7.030) {\(20\)};
\node[anchor=east,text=markink] at (-.12,6.590) {\(dddu\)}; \node at (6.37,6.590) {\(20\)};
\node[anchor=east,text=pathink] at (-.12,6.150) {\(dddd\)}; \node at (6.37,6.150) {\(20\)};
\draw[baseink!50,line width=.3pt] (-1.21,5.877)--(6.62,5.877);
\node at (-1.10,4.505) {\(5\)};
\node[anchor=east,text=pathink] at (-.12,5.605) {\(uuuuu\)}; \node at (6.37,5.605) {\(6\)};
\node[anchor=east,text=markink] at (-.12,5.165) {\(duuuu\)}; \node at (6.37,5.165) {\(6\)};
\node[anchor=east,text=markink] at (-.12,4.725) {\(dduuu\)}; \node at (6.37,4.725) {\(6\)};
\node[anchor=east,text=markink] at (-.12,4.285) {\(ddduu\)}; \node at (6.37,4.285) {\(6\)};
\node[anchor=east,text=markink] at (-.12,3.845) {\(ddddu\)}; \node at (6.37,3.845) {\(6\)};
\node[anchor=east,text=pathink] at (-.12,3.405) {\(ddddd\)}; \node at (6.37,3.405) {\(6\)};
\fill[baseink!7] (-1.21,-0.000) rectangle (6.62,3.080);
\draw[baseink!50,line width=.3pt] (-1.21,3.132)--(6.62,3.132);
\node at (-1.10,1.540) {\(6\)};
\node[anchor=east,text=pathink] at (-.12,2.860) {\(uuuuuu\)}; \node at (6.37,2.860) {\(1\)};
\node[anchor=east,text=markink] at (-.12,2.420) {\(duuuuu\)}; \node at (6.37,2.420) {\(1\)};
\node[anchor=east,text=markink] at (-.12,1.980) {\(dduuuu\)}; \node at (6.37,1.980) {\(1\)};
\node[anchor=east,text=markink] at (-.12,1.540) {\(ddduuu\)}; \node at (6.37,1.540) {\(1\)};
\node[anchor=east,text=markink] at (-.12,1.100) {\(dddduu\)}; \node at (6.37,1.100) {\(1\)};
\node[anchor=east,text=markink] at (-.12,0.660) {\(dddddu\)}; \node at (6.37,0.660) {\(1\)};
\node[anchor=east,text=pathink] at (-.12,0.220) {\(dddddd\)}; \node at (6.37,0.220) {\(1\)};
\foreach \e in {0,1,...,6}{
 \draw[baseink!30,line width=.3pt] (\e,0)--(\e,12.95);
 \draw[baseink,line width=.5pt] (\e,0)--++(0,-.075) node[below,text=black] {\(\e\)};
}
\draw[baseink!76,line width=.55pt] (0,0)--(6,0);
\draw[baseink!70,densely dashed,line width=.5pt] (2,0)--(2,12.95);
\node[below] at (3,-.42) {Energy \(E\)};
\draw[black!88,line width=.61pt,line cap=butt]
  (0,12.609)--++(0,0.243) (0.101955879,12.609)--++(0,0.243) (0.2860261208,12.609)--++(0,0.243) (0.307328372,12.609)--++(0,0.243) (0.4711188365,12.609)--++(0,0.243)
  (0.5903058713,12.609)--++(0,0.243) (0.6550042682,12.609)--++(0,0.243) (0.6574321015,12.609)--++(0,0.243) (0.8867688143,12.609)--++(0,0.243) (0.9030543362,12.609)--++(0,0.243)
  (1.0676491326,12.609)--++(0,0.243) (1.137929256,12.609)--++(0,0.243) (1.1680916155,12.609)--++(0,0.243) (1.276357087,12.609)--++(0,0.243) (1.3820977785,12.609)--++(0,0.243)
  (1.4191826222,12.609)--++(0,0.243) (1.4308604523,12.609)--++(0,0.243) (1.5486538099,12.609)--++(0,0.243) (1.5778325781,12.609)--++(0,0.243) (1.6617779461,12.609)--++(0,0.243)
  (1.7779026157,12.609)--++(0,0.243) (1.8046397829,12.609)--++(0,0.243) (1.8515629663,12.609)--++(0,0.243) (1.8739000619,12.609)--++(0,0.243) (2,12.609)--++(0,0.243)
  (2,12.609)--++(0,0.243) (2.1042687808,12.609)--++(0,0.243) (2.1543487155,12.609)--++(0,0.243) (2.1550210925,12.609)--++(0,0.243) (2.2458080331,12.609)--++(0,0.243)
  (2.3842024712,12.609)--++(0,0.243) (2.4282204773,12.609)--++(0,0.243) (2.4936595453,12.609)--++(0,0.243) (2.5610226154,12.609)--++(0,0.243) (2.6395713744,12.609)--++(0,0.243)
  (2.6667147449,12.609)--++(0,0.243) (2.70907824,12.609)--++(0,0.243) (2.7725209469,12.609)--++(0,0.243) (2.8984471753,12.609)--++(0,0.243) (2.975298805,12.609)--++(0,0.243)
  (2.9843951926,12.609)--++(0,0.243) (3.0717309013,12.609)--++(0,0.243) (3.1645772482,12.609)--++(0,0.243) (3.361326434,12.609)--++(0,0.243) (3.4713509081,12.609)--++(0,0.243)
  (3.5845972142,12.609)--++(0,0.243) (3.6372819133,12.609)--++(0,0.243) (3.827652542,12.609)--++(0,0.243) (3.9878282195,12.609)--++(0,0.243) (4.2156773677,12.609)--++(0,0.243)
  (4.6679667368,12.609)--++(0,0.243)
;
\draw[black!78,line width=.53pt] (2,12.730) circle[radius=3.9pt];
\draw[pathink,line width=.61pt,line cap=butt]
  (0.0107041131,12.064)--++(0,0.243) (0.121193899,12.064)--++(0,0.243) (0.1996878615,12.064)--++(0,0.243) (0.3549055282,12.064)--++(0,0.243) (0.4150139153,12.064)--++(0,0.243)
  (0.5080870081,12.064)--++(0,0.243) (0.6027195636,12.064)--++(0,0.243) (0.6678195019,12.064)--++(0,0.243) (0.6989599054,12.064)--++(0,0.243) (0.7757572971,12.064)--++(0,0.243)
  (1.0029165917,12.064)--++(0,0.243) (1.0684377514,12.064)--++(0,0.243) (1.1121409435,12.064)--++(0,0.243) (1.1443879518,12.064)--++(0,0.243) (1.1582670455,12.064)--++(0,0.243)
  (1.1649016631,12.064)--++(0,0.243) (1.2274343237,12.064)--++(0,0.243) (1.2491258421,12.064)--++(0,0.243) (1.3146498097,12.064)--++(0,0.243) (1.3510091457,12.064)--++(0,0.243)
  (1.4053267946,12.064)--++(0,0.243) (1.484186721,12.064)--++(0,0.243) (1.5772510135,12.064)--++(0,0.243) (1.6178880473,12.064)--++(0,0.243) (1.663160844,12.064)--++(0,0.243)
  (1.6820176426,12.064)--++(0,0.243) (1.7043811147,12.064)--++(0,0.243) (1.7344205843,12.064)--++(0,0.243) (1.7604383869,12.064)--++(0,0.243) (1.8542878219,12.064)--++(0,0.243)
  (1.8922802917,12.064)--++(0,0.243) (1.9549141646,12.064)--++(0,0.243) (1.9961916264,12.064)--++(0,0.243) (2.0075437699,12.064)--++(0,0.243) (2.0225335301,12.064)--++(0,0.243)
  (2.0526870011,12.064)--++(0,0.243) (2.1122685709,12.064)--++(0,0.243) (2.1719405836,12.064)--++(0,0.243) (2.2717248083,12.064)--++(0,0.243) (2.2923182428,12.064)--++(0,0.243)
  (2.3028290327,12.064)--++(0,0.243) (2.3404970135,12.064)--++(0,0.243) (2.4159660483,12.064)--++(0,0.243) (2.4731178492,12.064)--++(0,0.243) (2.4921349201,12.064)--++(0,0.243)
  (2.5345645674,12.064)--++(0,0.243) (2.583186562,12.064)--++(0,0.243) (2.6261015643,12.064)--++(0,0.243) (2.6587999643,12.064)--++(0,0.243) (2.6904139846,12.064)--++(0,0.243)
  (2.7248367867,12.064)--++(0,0.243) (2.7615276326,12.064)--++(0,0.243) (2.860335997,12.064)--++(0,0.243) (2.8733620964,12.064)--++(0,0.243) (2.9279067321,12.064)--++(0,0.243)
  (2.9781447555,12.064)--++(0,0.243) (3.0427278034,12.064)--++(0,0.243) (3.0878375364,12.064)--++(0,0.243) (3.1232520984,12.064)--++(0,0.243) (3.1503408075,12.064)--++(0,0.243)
  (3.3049038224,12.064)--++(0,0.243) (3.3223209516,12.064)--++(0,0.243) (3.4035038578,12.064)--++(0,0.243) (3.4781099319,12.064)--++(0,0.243) (3.5461094586,12.064)--++(0,0.243)
  (3.5734610135,12.064)--++(0,0.243) (3.7008059966,12.064)--++(0,0.243) (3.7244055781,12.064)--++(0,0.243) (3.8204526583,12.064)--++(0,0.243) (3.9442476198,12.064)--++(0,0.243)
  (4.1327436325,12.064)--++(0,0.243) (4.2009055624,12.064)--++(0,0.243) (4.4409561418,12.064)--++(0,0.243) (4.5088817075,12.064)--++(0,0.243) (4.5748047319,12.064)--++(0,0.243)
  (5.2696223613,12.064)--++(0,0.243)
;
\draw[pathink,line width=.61pt,line cap=butt]
  (0.0107041131,11.624)--++(0,0.243) (0.121193899,11.624)--++(0,0.243) (0.1996878615,11.624)--++(0,0.243) (0.3549055282,11.624)--++(0,0.243) (0.4150139153,11.624)--++(0,0.243)
  (0.5080870081,11.624)--++(0,0.243) (0.6027195636,11.624)--++(0,0.243) (0.6678195019,11.624)--++(0,0.243) (0.6989599054,11.624)--++(0,0.243) (0.7757572971,11.624)--++(0,0.243)
  (1.0029165917,11.624)--++(0,0.243) (1.0684377514,11.624)--++(0,0.243) (1.1121409435,11.624)--++(0,0.243) (1.1443879518,11.624)--++(0,0.243) (1.1582670455,11.624)--++(0,0.243)
  (1.1649016631,11.624)--++(0,0.243) (1.2274343237,11.624)--++(0,0.243) (1.2491258421,11.624)--++(0,0.243) (1.3146498097,11.624)--++(0,0.243) (1.3510091457,11.624)--++(0,0.243)
  (1.4053267946,11.624)--++(0,0.243) (1.484186721,11.624)--++(0,0.243) (1.5772510135,11.624)--++(0,0.243) (1.6178880473,11.624)--++(0,0.243) (1.663160844,11.624)--++(0,0.243)
  (1.6820176426,11.624)--++(0,0.243) (1.7043811147,11.624)--++(0,0.243) (1.7344205843,11.624)--++(0,0.243) (1.7604383869,11.624)--++(0,0.243) (1.8542878219,11.624)--++(0,0.243)
  (1.8922802917,11.624)--++(0,0.243) (1.9549141646,11.624)--++(0,0.243) (1.9961916264,11.624)--++(0,0.243) (2.0075437699,11.624)--++(0,0.243) (2.0225335301,11.624)--++(0,0.243)
  (2.0526870011,11.624)--++(0,0.243) (2.1122685709,11.624)--++(0,0.243) (2.1719405836,11.624)--++(0,0.243) (2.2717248083,11.624)--++(0,0.243) (2.2923182428,11.624)--++(0,0.243)
  (2.3028290327,11.624)--++(0,0.243) (2.3404970135,11.624)--++(0,0.243) (2.4159660483,11.624)--++(0,0.243) (2.4731178492,11.624)--++(0,0.243) (2.4921349201,11.624)--++(0,0.243)
  (2.5345645674,11.624)--++(0,0.243) (2.583186562,11.624)--++(0,0.243) (2.6261015643,11.624)--++(0,0.243) (2.6587999643,11.624)--++(0,0.243) (2.6904139846,11.624)--++(0,0.243)
  (2.7248367867,11.624)--++(0,0.243) (2.7615276326,11.624)--++(0,0.243) (2.860335997,11.624)--++(0,0.243) (2.8733620964,11.624)--++(0,0.243) (2.9279067321,11.624)--++(0,0.243)
  (2.9781447555,11.624)--++(0,0.243) (3.0427278034,11.624)--++(0,0.243) (3.0878375364,11.624)--++(0,0.243) (3.1232520984,11.624)--++(0,0.243) (3.1503408075,11.624)--++(0,0.243)
  (3.3049038224,11.624)--++(0,0.243) (3.3223209516,11.624)--++(0,0.243) (3.4035038578,11.624)--++(0,0.243) (3.4781099319,11.624)--++(0,0.243) (3.5461094586,11.624)--++(0,0.243)
  (3.5734610135,11.624)--++(0,0.243) (3.7008059966,11.624)--++(0,0.243) (3.7244055781,11.624)--++(0,0.243) (3.8204526583,11.624)--++(0,0.243) (3.9442476198,11.624)--++(0,0.243)
  (4.1327436325,11.624)--++(0,0.243) (4.2009055624,11.624)--++(0,0.243) (4.4409561418,11.624)--++(0,0.243) (4.5088817075,11.624)--++(0,0.243) (4.5748047319,11.624)--++(0,0.243)
  (5.2696223613,11.624)--++(0,0.243)
;
\draw[pathink,line width=.61pt,line cap=butt]
  (0.0272394804,11.079)--++(0,0.243) (0.1664713989,11.079)--++(0,0.243) (0.2750449216,11.079)--++(0,0.243) (0.3449786508,11.079)--++(0,0.243) (0.4163083896,11.079)--++(0,0.243)
  (0.4595933445,11.079)--++(0,0.243) (0.5654954449,11.079)--++(0,0.243) (0.8053252188,11.079)--++(0,0.243) (0.907868058,11.079)--++(0,0.243) (0.9693312031,11.079)--++(0,0.243)
  (1.0464665043,11.079)--++(0,0.243) (1.0926615173,11.079)--++(0,0.243) (1.1133197102,11.079)--++(0,0.243) (1.1578230852,11.079)--++(0,0.243) (1.2083838672,11.079)--++(0,0.243)
  (1.3084069795,11.079)--++(0,0.243) (1.3208603652,11.079)--++(0,0.243) (1.3432555811,11.079)--++(0,0.243) (1.3925226342,11.079)--++(0,0.243) (1.4616187181,11.079)--++(0,0.243)
  (1.4793379811,11.079)--++(0,0.243) (1.5007551448,11.079)--++(0,0.243) (1.5680673218,11.079)--++(0,0.243) (1.6344677522,11.079)--++(0,0.243) (1.7523850439,11.079)--++(0,0.243)
  (1.7881385419,11.079)--++(0,0.243) (1.8032647071,11.079)--++(0,0.243) (1.8644304119,11.079)--++(0,0.243) (1.87365835,11.079)--++(0,0.243) (1.980861231,11.079)--++(0,0.243)
  (2.0065529304,11.079)--++(0,0.243) (2.0224600409,11.079)--++(0,0.243) (2.0456018442,11.079)--++(0,0.243) (2.122430986,11.079)--++(0,0.243) (2.1560723733,11.079)--++(0,0.243)
  (2.1960611158,11.079)--++(0,0.243) (2.2518240543,11.079)--++(0,0.243) (2.3208272991,11.079)--++(0,0.243) (2.3903299454,11.079)--++(0,0.243) (2.4332146405,11.079)--++(0,0.243)
  (2.5290124047,11.079)--++(0,0.243) (2.5627358186,11.079)--++(0,0.243) (2.5756296094,11.079)--++(0,0.243) (2.6687148642,11.079)--++(0,0.243) (2.6890688671,11.079)--++(0,0.243)
  (2.7079983712,11.079)--++(0,0.243) (2.7709171699,11.079)--++(0,0.243) (2.9064038108,11.079)--++(0,0.243) (2.9232059745,11.079)--++(0,0.243) (2.9632931159,11.079)--++(0,0.243)
  (3.0228510701,11.079)--++(0,0.243) (3.0372730667,11.079)--++(0,0.243) (3.1066017757,11.079)--++(0,0.243) (3.1188546883,11.079)--++(0,0.243) (3.2455957811,11.079)--++(0,0.243)
  (3.2681413064,11.079)--++(0,0.243) (3.3458120296,11.079)--++(0,0.243) (3.4586888954,11.079)--++(0,0.243) (3.6529839302,11.079)--++(0,0.243) (3.6901389558,11.079)--++(0,0.243)
  (3.7438306494,11.079)--++(0,0.243) (3.843485002,11.079)--++(0,0.243) (3.9301588847,11.079)--++(0,0.243) (3.9419658677,11.079)--++(0,0.243) (4.1042887556,11.079)--++(0,0.243)
  (4.1640311914,11.079)--++(0,0.243) (4.4546682274,11.079)--++(0,0.243) (4.9164456701,11.079)--++(0,0.243) (5.0834874571,11.079)--++(0,0.243)
;
\draw[markink,line width=.61pt,line cap=butt]
  (0.2033074566,10.639)--++(0,0.243) (0.4318951376,10.639)--++(0,0.243) (0.4774394702,10.639)--++(0,0.243) (0.8142766771,10.639)--++(0,0.243) (0.9720086876,10.639)--++(0,0.243)
  (1.072038008,10.639)--++(0,0.243) (1.113136706,10.639)--++(0,0.243) (1.1139238336,10.639)--++(0,0.243) (1.3210743539,10.639)--++(0,0.243) (1.3240952548,10.639)--++(0,0.243)
  (1.3617571181,10.639)--++(0,0.243) (1.3739983921,10.639)--++(0,0.243) (1.4302625222,10.639)--++(0,0.243) (1.460661102,10.639)--++(0,0.243) (1.5503919139,10.639)--++(0,0.243)
  (1.5761010587,10.639)--++(0,0.243) (1.7563217724,10.639)--++(0,0.243) (1.7702592374,10.639)--++(0,0.243) (1.8040849637,10.639)--++(0,0.243) (1.804567378,10.639)--++(0,0.243)
  (1.8278981192,10.639)--++(0,0.243) (2.0038171214,10.639)--++(0,0.243) (2.0083605239,10.639)--++(0,0.243) (2.0606033672,10.639)--++(0,0.243) (2.1465414872,10.639)--++(0,0.243)
  (2.2359121881,10.639)--++(0,0.243) (2.2387842193,10.639)--++(0,0.243) (2.3200149913,10.639)--++(0,0.243) (2.326329384,10.639)--++(0,0.243) (2.3983875716,10.639)--++(0,0.243)
  (2.4775266323,10.639)--++(0,0.243) (2.5347566663,10.639)--++(0,0.243) (2.5853394024,10.639)--++(0,0.243) (2.6420083557,10.639)--++(0,0.243) (2.6546148492,10.639)--++(0,0.243)
  (2.6557474357,10.639)--++(0,0.243) (2.6827719829,10.639)--++(0,0.243) (2.687765631,10.639)--++(0,0.243) (2.8559346759,10.639)--++(0,0.243) (2.8753436204,10.639)--++(0,0.243)
  (2.9757945489,10.639)--++(0,0.243) (2.9774545444,10.639)--++(0,0.243) (3.07128057,10.639)--++(0,0.243) (3.0771744193,10.639)--++(0,0.243) (3.0779178291,10.639)--++(0,0.243)
  (3.1112449628,10.639)--++(0,0.243) (3.1806395889,10.639)--++(0,0.243) (3.2212855921,10.639)--++(0,0.243) (3.271909624,10.639)--++(0,0.243) (3.2731327099,10.639)--++(0,0.243)
  (3.5695819802,10.639)--++(0,0.243) (3.6580149064,10.639)--++(0,0.243) (3.6778064323,10.639)--++(0,0.243) (3.7059833024,10.639)--++(0,0.243) (3.7302654037,10.639)--++(0,0.243)
  (3.7316585694,10.639)--++(0,0.243) (3.8737360254,10.639)--++(0,0.243) (3.9006204179,10.639)--++(0,0.243) (3.900931779,10.639)--++(0,0.243) (4.0778650054,10.639)--++(0,0.243)
  (4.0780470753,10.639)--++(0,0.243) (4.4121975769,10.639)--++(0,0.243) (4.4370061499,10.639)--++(0,0.243) (4.598197598,10.639)--++(0,0.243) (4.7399877018,10.639)--++(0,0.243)
  (4.8709927643,10.639)--++(0,0.243) (4.9860685737,10.639)--++(0,0.243) (5.0254927116,10.639)--++(0,0.243) (5.8376523682,10.639)--++(0,0.243)
;
\draw[pathink,line width=.61pt,line cap=butt]
  (0.0272394804,10.199)--++(0,0.243) (0.1664713989,10.199)--++(0,0.243) (0.2750449216,10.199)--++(0,0.243) (0.3449786508,10.199)--++(0,0.243) (0.4163083896,10.199)--++(0,0.243)
  (0.4595933445,10.199)--++(0,0.243) (0.5654954449,10.199)--++(0,0.243) (0.8053252188,10.199)--++(0,0.243) (0.907868058,10.199)--++(0,0.243) (0.9693312031,10.199)--++(0,0.243)
  (1.0464665043,10.199)--++(0,0.243) (1.0926615173,10.199)--++(0,0.243) (1.1133197102,10.199)--++(0,0.243) (1.1578230852,10.199)--++(0,0.243) (1.2083838672,10.199)--++(0,0.243)
  (1.3084069795,10.199)--++(0,0.243) (1.3208603652,10.199)--++(0,0.243) (1.3432555811,10.199)--++(0,0.243) (1.3925226342,10.199)--++(0,0.243) (1.4616187181,10.199)--++(0,0.243)
  (1.4793379811,10.199)--++(0,0.243) (1.5007551448,10.199)--++(0,0.243) (1.5680673218,10.199)--++(0,0.243) (1.6344677522,10.199)--++(0,0.243) (1.7523850439,10.199)--++(0,0.243)
  (1.7881385419,10.199)--++(0,0.243) (1.8032647071,10.199)--++(0,0.243) (1.8644304119,10.199)--++(0,0.243) (1.87365835,10.199)--++(0,0.243) (1.980861231,10.199)--++(0,0.243)
  (2.0065529304,10.199)--++(0,0.243) (2.0224600409,10.199)--++(0,0.243) (2.0456018442,10.199)--++(0,0.243) (2.122430986,10.199)--++(0,0.243) (2.1560723733,10.199)--++(0,0.243)
  (2.1960611158,10.199)--++(0,0.243) (2.2518240543,10.199)--++(0,0.243) (2.3208272991,10.199)--++(0,0.243) (2.3903299454,10.199)--++(0,0.243) (2.4332146405,10.199)--++(0,0.243)
  (2.5290124047,10.199)--++(0,0.243) (2.5627358186,10.199)--++(0,0.243) (2.5756296094,10.199)--++(0,0.243) (2.6687148642,10.199)--++(0,0.243) (2.6890688671,10.199)--++(0,0.243)
  (2.7079983712,10.199)--++(0,0.243) (2.7709171699,10.199)--++(0,0.243) (2.9064038108,10.199)--++(0,0.243) (2.9232059745,10.199)--++(0,0.243) (2.9632931159,10.199)--++(0,0.243)
  (3.0228510701,10.199)--++(0,0.243) (3.0372730667,10.199)--++(0,0.243) (3.1066017757,10.199)--++(0,0.243) (3.1188546883,10.199)--++(0,0.243) (3.2455957811,10.199)--++(0,0.243)
  (3.2681413064,10.199)--++(0,0.243) (3.3458120296,10.199)--++(0,0.243) (3.4586888954,10.199)--++(0,0.243) (3.6529839302,10.199)--++(0,0.243) (3.6901389558,10.199)--++(0,0.243)
  (3.7438306494,10.199)--++(0,0.243) (3.843485002,10.199)--++(0,0.243) (3.9301588847,10.199)--++(0,0.243) (3.9419658677,10.199)--++(0,0.243) (4.1042887556,10.199)--++(0,0.243)
  (4.1640311914,10.199)--++(0,0.243) (4.4546682274,10.199)--++(0,0.243) (4.9164456701,10.199)--++(0,0.243) (5.0834874571,10.199)--++(0,0.243)
;
\draw[pathink,line width=.61pt,line cap=butt]
  (0.0555367948,9.653)--++(0,0.243) (0.2423575,9.653)--++(0,0.243) (0.4186027124,9.653)--++(0,0.243) (0.5276349585,9.653)--++(0,0.243) (0.5871458179,9.653)--++(0,0.243)
  (0.7881626206,9.653)--++(0,0.243) (0.9234487358,9.653)--++(0,0.243) (1.089669337,9.653)--++(0,0.243) (1.0972696012,9.653)--++(0,0.243) (1.1762439165,9.653)--++(0,0.243)
  (1.2815683216,9.653)--++(0,0.243) (1.3061926262,9.653)--++(0,0.243) (1.357703569,9.653)--++(0,0.243) (1.5491458288,9.653)--++(0,0.243) (1.6035195787,9.653)--++(0,0.243)
  (1.6143284737,9.653)--++(0,0.243) (1.7001112367,9.653)--++(0,0.243) (1.7320569671,9.653)--++(0,0.243) (1.8446740734,9.653)--++(0,0.243) (2.007207503,9.653)--++(0,0.243)
  (2.0546553703,9.653)--++(0,0.243) (2.064446225,9.653)--++(0,0.243) (2.1209702429,9.653)--++(0,0.243) (2.2798548104,9.653)--++(0,0.243) (2.3010358187,9.653)--++(0,0.243)
  (2.436022613,9.653)--++(0,0.243) (2.4570053739,9.653)--++(0,0.243) (2.493094862,9.653)--++(0,0.243) (2.5519832684,9.653)--++(0,0.243) (2.6329900047,9.653)--++(0,0.243)
  (2.7276829603,9.653)--++(0,0.243) (2.8559185289,9.653)--++(0,0.243) (2.9219869581,9.653)--++(0,0.243) (2.940829737,9.653)--++(0,0.243) (2.9736043756,9.653)--++(0,0.243)
  (3.2006338113,9.653)--++(0,0.243) (3.2955728489,9.653)--++(0,0.243) (3.4559669638,9.653)--++(0,0.243) (3.5171322516,9.653)--++(0,0.243) (3.6155762343,9.653)--++(0,0.243)
  (3.8717190691,9.653)--++(0,0.243) (4.0565710211,9.653)--++(0,0.243) (4.3675011424,9.653)--++(0,0.243) (4.9046653353,9.653)--++(0,0.243)
;
\draw[markink,line width=.61pt,line cap=butt]
  (0.4142478401,9.213)--++(0,0.243) (0.4800210273,9.213)--++(0,0.243) (0.9792592686,9.213)--++(0,0.243) (1.0965765091,9.213)--++(0,0.243) (1.0967661662,9.213)--++(0,0.243)
  (1.4027109169,9.213)--++(0,0.243) (1.5078737943,9.213)--++(0,0.243) (1.5214403871,9.213)--++(0,0.243) (1.6150787909,9.213)--++(0,0.243) (1.6177276328,9.213)--++(0,0.243)
  (1.7092360194,9.213)--++(0,0.243) (1.7114185063,9.213)--++(0,0.243) (1.9281226641,9.213)--++(0,0.243) (2.099739569,9.213)--++(0,0.243) (2.101081523,9.213)--++(0,0.243)
  (2.280158628,9.213)--++(0,0.243) (2.2821198933,9.213)--++(0,0.243) (2.3911052024,9.213)--++(0,0.243) (2.3917323181,9.213)--++(0,0.243) (2.4142844011,9.213)--++(0,0.243)
  (2.462661664,9.213)--++(0,0.243) (2.4717972241,9.213)--++(0,0.243) (2.8234172759,9.213)--++(0,0.243) (2.828706702,9.213)--++(0,0.243) (2.8885372045,9.213)--++(0,0.243)
  (2.897906789,9.213)--++(0,0.243) (3.105578135,9.213)--++(0,0.243) (3.1340381809,9.213)--++(0,0.243) (3.2594900914,9.213)--++(0,0.243) (3.2740497951,9.213)--++(0,0.243)
  (3.3400844618,9.213)--++(0,0.243) (3.3557466421,9.213)--++(0,0.243) (3.5710651813,9.213)--++(0,0.243) (3.5819222534,9.213)--++(0,0.243) (3.7905790021,9.213)--++(0,0.243)
  (3.8282482299,9.213)--++(0,0.243) (3.9075704417,9.213)--++(0,0.243) (3.9434451591,9.213)--++(0,0.243) (4.3042896037,9.213)--++(0,0.243) (4.3686776691,9.213)--++(0,0.243)
  (4.392834538,9.213)--++(0,0.243) (4.6101337041,9.213)--++(0,0.243) (5.1259149378,9.213)--++(0,0.243) (5.6926040559,9.213)--++(0,0.243)
;
\draw[markink,line width=.61pt,line cap=butt]
  (0.4142478401,8.774)--++(0,0.243) (0.4800210273,8.774)--++(0,0.243) (0.9792592686,8.774)--++(0,0.243) (1.0965765091,8.774)--++(0,0.243) (1.0967661662,8.774)--++(0,0.243)
  (1.4027109169,8.774)--++(0,0.243) (1.5078737943,8.774)--++(0,0.243) (1.5214403871,8.774)--++(0,0.243) (1.6150787909,8.774)--++(0,0.243) (1.6177276328,8.774)--++(0,0.243)
  (1.7092360194,8.774)--++(0,0.243) (1.7114185063,8.774)--++(0,0.243) (1.9281226641,8.774)--++(0,0.243) (2.099739569,8.774)--++(0,0.243) (2.101081523,8.774)--++(0,0.243)
  (2.280158628,8.774)--++(0,0.243) (2.2821198933,8.774)--++(0,0.243) (2.3911052024,8.774)--++(0,0.243) (2.3917323181,8.774)--++(0,0.243) (2.4142844011,8.774)--++(0,0.243)
  (2.462661664,8.774)--++(0,0.243) (2.4717972241,8.774)--++(0,0.243) (2.8234172759,8.774)--++(0,0.243) (2.828706702,8.774)--++(0,0.243) (2.8885372045,8.774)--++(0,0.243)
  (2.897906789,8.774)--++(0,0.243) (3.105578135,8.774)--++(0,0.243) (3.1340381809,8.774)--++(0,0.243) (3.2594900914,8.774)--++(0,0.243) (3.2740497951,8.774)--++(0,0.243)
  (3.3400844618,8.774)--++(0,0.243) (3.3557466421,8.774)--++(0,0.243) (3.5710651813,8.774)--++(0,0.243) (3.5819222534,8.774)--++(0,0.243) (3.7905790021,8.774)--++(0,0.243)
  (3.8282482299,8.774)--++(0,0.243) (3.9075704417,8.774)--++(0,0.243) (3.9434451591,8.774)--++(0,0.243) (4.3042896037,8.774)--++(0,0.243) (4.3686776691,8.774)--++(0,0.243)
  (4.392834538,8.774)--++(0,0.243) (4.6101337041,8.774)--++(0,0.243) (5.1259149378,8.774)--++(0,0.243) (5.6926040559,8.774)--++(0,0.243)
;
\draw[pathink,line width=.61pt,line cap=butt]
  (0.0555367948,8.333)--++(0,0.243) (0.2423575,8.333)--++(0,0.243) (0.4186027124,8.333)--++(0,0.243) (0.5276349585,8.333)--++(0,0.243) (0.5871458179,8.333)--++(0,0.243)
  (0.7881626206,8.333)--++(0,0.243) (0.9234487358,8.333)--++(0,0.243) (1.089669337,8.333)--++(0,0.243) (1.0972696012,8.333)--++(0,0.243) (1.1762439165,8.333)--++(0,0.243)
  (1.2815683216,8.333)--++(0,0.243) (1.3061926262,8.333)--++(0,0.243) (1.357703569,8.333)--++(0,0.243) (1.5491458288,8.333)--++(0,0.243) (1.6035195787,8.333)--++(0,0.243)
  (1.6143284737,8.333)--++(0,0.243) (1.7001112367,8.333)--++(0,0.243) (1.7320569671,8.333)--++(0,0.243) (1.8446740734,8.333)--++(0,0.243) (2.007207503,8.333)--++(0,0.243)
  (2.0546553703,8.333)--++(0,0.243) (2.064446225,8.333)--++(0,0.243) (2.1209702429,8.333)--++(0,0.243) (2.2798548104,8.333)--++(0,0.243) (2.3010358187,8.333)--++(0,0.243)
  (2.436022613,8.333)--++(0,0.243) (2.4570053739,8.333)--++(0,0.243) (2.493094862,8.333)--++(0,0.243) (2.5519832684,8.333)--++(0,0.243) (2.6329900047,8.333)--++(0,0.243)
  (2.7276829603,8.333)--++(0,0.243) (2.8559185289,8.333)--++(0,0.243) (2.9219869581,8.333)--++(0,0.243) (2.940829737,8.333)--++(0,0.243) (2.9736043756,8.333)--++(0,0.243)
  (3.2006338113,8.333)--++(0,0.243) (3.2955728489,8.333)--++(0,0.243) (3.4559669638,8.333)--++(0,0.243) (3.5171322516,8.333)--++(0,0.243) (3.6155762343,8.333)--++(0,0.243)
  (3.8717190691,8.333)--++(0,0.243) (4.0565710211,8.333)--++(0,0.243) (4.3675011424,8.333)--++(0,0.243) (4.9046653353,8.333)--++(0,0.243)
;
\draw[pathink,line width=.86pt,line cap=butt]
  (0.1094020289,7.788)--++(0,0.243) (0.3951690217,7.788)--++(0,0.243) (0.7369451622,7.788)--++(0,0.243) (1.0642589773,7.788)--++(0,0.243) (1.168599139,7.788)--++(0,0.243)
  (1.2203405895,7.788)--++(0,0.243) (1.2727771767,7.788)--++(0,0.243) (1.2908643384,7.788)--++(0,0.243) (1.5798564505,7.788)--++(0,0.243) (1.719739569,7.788)--++(0,0.243)
  (1.9742590752,7.788)--++(0,0.243) (2.1495178044,7.788)--++(0,0.243) (2.247115129,7.788)--++(0,0.243) (2.3859256529,7.788)--++(0,0.243) (2.6933110349,7.788)--++(0,0.243)
  (2.7565316763,7.788)--++(0,0.243) (3.0884319988,7.788)--++(0,0.243) (3.2544266301,7.788)--++(0,0.243) (3.652031134,7.788)--++(0,0.243) (4.2404974111,7.788)--++(0,0.243)
;
\draw[markink,line width=.86pt,line cap=butt]
  (0.6663656182,7.348)--++(0,0.243) (1.112150453,7.348)--++(0,0.243) (1.1135634339,7.348)--++(0,0.243) (1.6231519826,7.348)--++(0,0.243) (1.6248987245,7.348)--++(0,0.243)
  (2.0977121914,7.348)--++(0,0.243) (2.1138384945,7.348)--++(0,0.243) (2.2508976468,7.348)--++(0,0.243) (2.2787698318,7.348)--++(0,0.243) (2.2948556617,7.348)--++(0,0.243)
  (2.6644186059,7.348)--++(0,0.243) (2.6680465883,7.348)--++(0,0.243) (3.064424116,7.348)--++(0,0.243) (3.126045509,7.348)--++(0,0.243) (3.1372286258,7.348)--++(0,0.243)
  (3.5434583922,7.348)--++(0,0.243) (3.835736989,7.348)--++(0,0.243) (4.0960834661,7.348)--++(0,0.243) (4.5216088898,7.348)--++(0,0.243) (5.1667447795,7.348)--++(0,0.243)
;
\draw[markink,line width=.86pt,line cap=butt]
  (0.6663656182,6.908)--++(0,0.243) (1.112150453,6.908)--++(0,0.243) (1.1135634339,6.908)--++(0,0.243) (1.6231519826,6.908)--++(0,0.243) (1.6248987245,6.908)--++(0,0.243)
  (2.0977121914,6.908)--++(0,0.243) (2.1138384945,6.908)--++(0,0.243) (2.2508976468,6.908)--++(0,0.243) (2.2787698318,6.908)--++(0,0.243) (2.2948556617,6.908)--++(0,0.243)
  (2.6644186059,6.908)--++(0,0.243) (2.6680465883,6.908)--++(0,0.243) (3.064424116,6.908)--++(0,0.243) (3.126045509,6.908)--++(0,0.243) (3.1372286258,6.908)--++(0,0.243)
  (3.5434583922,6.908)--++(0,0.243) (3.835736989,6.908)--++(0,0.243) (4.0960834661,6.908)--++(0,0.243) (4.5216088898,6.908)--++(0,0.243) (5.1667447795,6.908)--++(0,0.243)
;
\draw[markink,line width=.86pt,line cap=butt]
  (0.6663656182,6.468)--++(0,0.243) (1.112150453,6.468)--++(0,0.243) (1.1135634339,6.468)--++(0,0.243) (1.6231519826,6.468)--++(0,0.243) (1.6248987245,6.468)--++(0,0.243)
  (2.0977121914,6.468)--++(0,0.243) (2.1138384945,6.468)--++(0,0.243) (2.2508976468,6.468)--++(0,0.243) (2.2787698318,6.468)--++(0,0.243) (2.2948556617,6.468)--++(0,0.243)
  (2.6644186059,6.468)--++(0,0.243) (2.6680465883,6.468)--++(0,0.243) (3.064424116,6.468)--++(0,0.243) (3.126045509,6.468)--++(0,0.243) (3.1372286258,6.468)--++(0,0.243)
  (3.5434583922,6.468)--++(0,0.243) (3.835736989,6.468)--++(0,0.243) (4.0960834661,6.468)--++(0,0.243) (4.5216088898,6.468)--++(0,0.243) (5.1667447795,6.468)--++(0,0.243)
;
\draw[pathink,line width=.86pt,line cap=butt]
  (0.1094020289,6.028)--++(0,0.243) (0.3951690217,6.028)--++(0,0.243) (0.7369451622,6.028)--++(0,0.243) (1.0642589773,6.028)--++(0,0.243) (1.168599139,6.028)--++(0,0.243)
  (1.2203405895,6.028)--++(0,0.243) (1.2727771767,6.028)--++(0,0.243) (1.2908643384,6.028)--++(0,0.243) (1.5798564505,6.028)--++(0,0.243) (1.719739569,6.028)--++(0,0.243)
  (1.9742590752,6.028)--++(0,0.243) (2.1495178044,6.028)--++(0,0.243) (2.247115129,6.028)--++(0,0.243) (2.3859256529,6.028)--++(0,0.243) (2.6933110349,6.028)--++(0,0.243)
  (2.7565316763,6.028)--++(0,0.243) (3.0884319988,6.028)--++(0,0.243) (3.2544266301,6.028)--++(0,0.243) (3.652031134,6.028)--++(0,0.243) (4.2404974111,6.028)--++(0,0.243)
;
\draw[pathink,line width=.86pt,line cap=butt]
  (0.3333266433,5.483)--++(0,0.243) (1.0484939019,5.483)--++(0,0.243) (1.3902193284,5.483)--++(0,0.243) (1.9171484438,5.483)--++(0,0.243) (2.4566275908,5.483)--++(0,0.243)
  (2.8541840918,5.483)--++(0,0.243)
;
\draw[markink,line width=.86pt,line cap=butt]
  (1.3285384586,5.043)--++(0,0.243) (1.338297862,5.043)--++(0,0.243) (2.2646582901,5.043)--++(0,0.243) (2.8210368162,5.043)--++(0,0.243) (3.4068032513,5.043)--++(0,0.243)
  (3.8406653218,5.043)--++(0,0.243)
;
\draw[markink,line width=.86pt,line cap=butt]
  (1.3285384586,4.603)--++(0,0.243) (1.338297862,4.603)--++(0,0.243) (2.2646582901,4.603)--++(0,0.243) (2.8210368162,4.603)--++(0,0.243) (3.4068032513,4.603)--++(0,0.243)
  (3.8406653218,4.603)--++(0,0.243)
;
\draw[markink,line width=.86pt,line cap=butt]
  (1.3285384586,4.163)--++(0,0.243) (1.338297862,4.163)--++(0,0.243) (2.2646582901,4.163)--++(0,0.243) (2.8210368162,4.163)--++(0,0.243) (3.4068032513,4.163)--++(0,0.243)
  (3.8406653218,4.163)--++(0,0.243)
;
\draw[markink,line width=.86pt,line cap=butt]
  (1.3285384586,3.723)--++(0,0.243) (1.338297862,3.723)--++(0,0.243) (2.2646582901,3.723)--++(0,0.243) (2.8210368162,3.723)--++(0,0.243) (3.4068032513,3.723)--++(0,0.243)
  (3.8406653218,3.723)--++(0,0.243)
;
\draw[pathink,line width=.86pt,line cap=butt]
  (0.3333266433,3.283)--++(0,0.243) (1.0484939019,3.283)--++(0,0.243) (1.3902193284,3.283)--++(0,0.243) (1.9171484438,3.283)--++(0,0.243) (2.4566275908,3.283)--++(0,0.243)
  (2.8541840918,3.283)--++(0,0.243)
;
\draw[pathink,line width=1.12pt,line cap=butt]
  (1,2.738)--++(0,0.243)
;
\draw[markink,line width=1.12pt,line cap=butt]
  (2,2.298)--++(0,0.243)
;
\draw[black!78,line width=.53pt] (2,2.420) circle[radius=3.9pt];
\draw[markink,line width=1.12pt,line cap=butt]
  (2,1.858)--++(0,0.243)
;
\draw[black!78,line width=.53pt] (2,1.980) circle[radius=3.9pt];
\draw[markink,line width=1.12pt,line cap=butt]
  (2,1.418)--++(0,0.243)
;
\draw[black!78,line width=.53pt] (2,1.540) circle[radius=3.9pt];
\draw[markink,line width=1.12pt,line cap=butt]
  (2,0.978)--++(0,0.243)
;
\draw[black!78,line width=.53pt] (2,1.100) circle[radius=3.9pt];
\draw[markink,line width=1.12pt,line cap=butt]
  (2,0.538)--++(0,0.243)
;
\draw[black!78,line width=.53pt] (2,0.660) circle[radius=3.9pt];
\draw[pathink,line width=1.12pt,line cap=butt]
  (1,0.098)--++(0,0.243)
;
\end{tikzpicture}
\caption{Independent diagonalizations of the \(28\) connected sectors
on the same energy scale as Fig.~\ref{fig:six-full}. Each row gives
the spectrum for one reduced word. The last column gives the
dimension \(D_{6,k}\) of that sector. The balanced sector is black.
At each \(k>0\), the first and last rows are the extreme sectors
(blue) and the intervening rows are the interior sectors (red).
The circles at \(E=2\) mark two states in the balanced row and
one in each of five interior rows at \(k=6\).
At the scale shown, ticks for closely spaced energy levels may overlap.}
\label{fig:six-sectors}
\end{figure*}
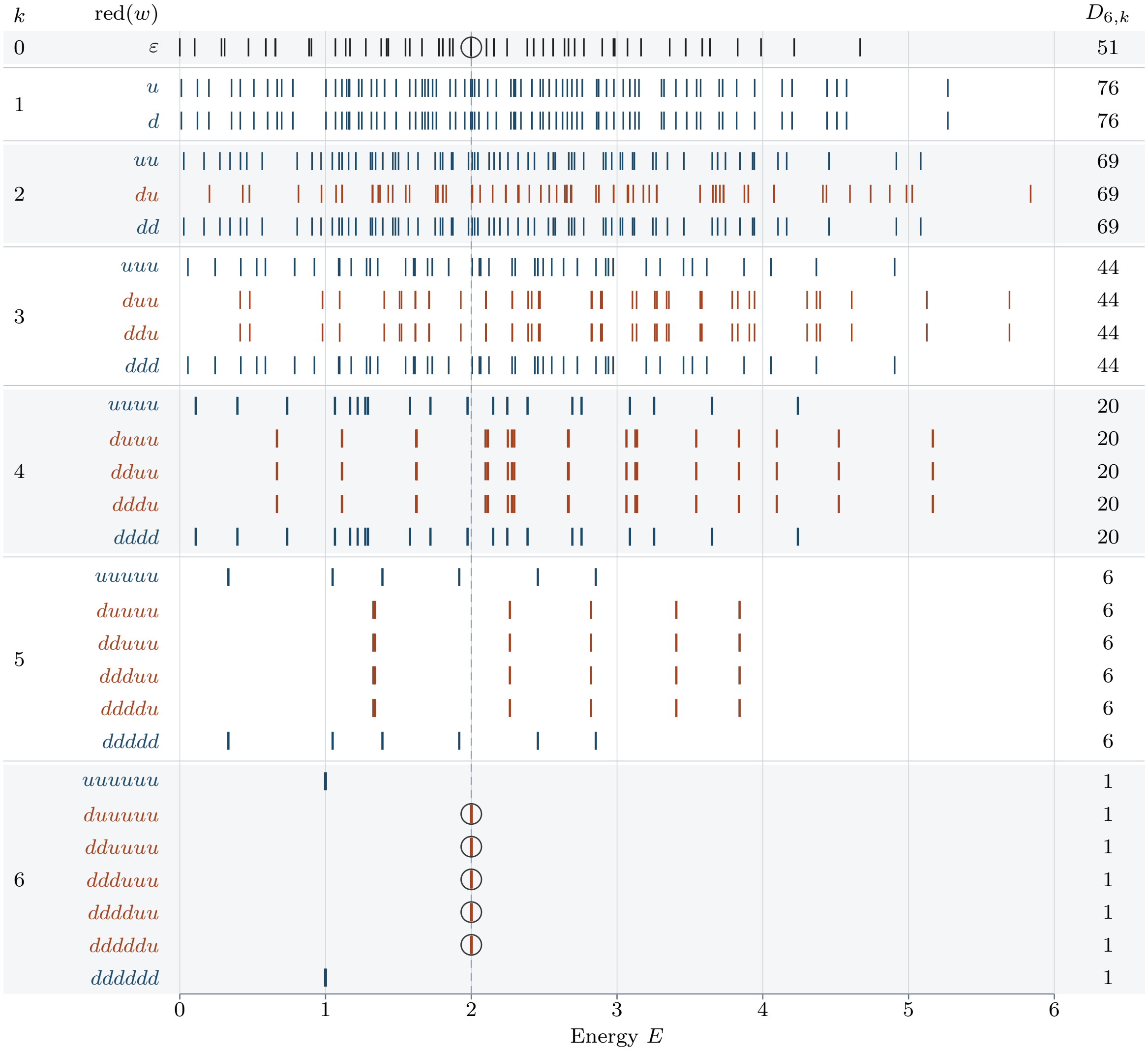

We now apply the matching rule to each of the \(729\) words. For
each reduced word \(d^pu^q\) we retain the corresponding rows and
columns of the full matrix. This gives the \(28\) blocks counted in
Table~\ref{tab:fixed-m}. We diagonalize all of them and display their
spectra in Fig.~\ref{fig:six-sectors} on the same energy scale as
Fig.~\ref{fig:six-full}.

The first excitation illustrates how to read the two figures.
The tick at \(E\simeq0.01070411\) in the row of multiplicity two
comes from the two sectors with reduced words \(u\) and \(d\).
The next doublet comes from \(uu\) and \(dd\). Both doublets have
the same multiplicity, but they belong to different eigenspaces
of \(\widehat K\).

At fixed \(k>0\), compare the first and last rows of each group in
Fig.~\ref{fig:six-sectors}. Their levels agree throughout the spectrum.
The same holds among the intervening rows. For instance, at \(k=3\)
both families give doublets. The lowest energies of the two families
are quite different, \(0.05553679\) for \(uuu,ddd\) and
\(0.41424784\) for \(duu,ddu\).

The ticks in a plot can be much wider than the separation between
two energies. We use the unrounded eigenvalues for all comparisons,
grouping consecutive entries that differ by less than \(10^{-9}\).
The smallest separation between distinct levels is approximately
\(9.51\times10^{-6}\). We check the multiplicities independently
using integer arithmetic in Subsection~\ref{sec:six-counts}.

\subsection{Reconstruction from twelve representatives}\label{sec:six-rebuild}

We next build the representatives independently of the full matrix.
For each \(k\) we generate the nonnegative paths ending at height \(k\).
Each allowed move between two paths adds \(1/2\) to their two diagonal
entries and \(-1/2\) to the two entries connecting them. This constructs
\(B_{6,k}\). Testing whether the first and last balanced blocks are empty
gives \(A_{6,k}\) and \(Z_{6,k}\) as in \eqref{eq:path-ends}.
Table~\ref{tab:six-values} lists the matrices that we diagonalize.

\begin{table}[!htbp]
\centering
\caption{Reconstruction of the six-site spectrum. At fixed \(k\) each
representative has dimension \(D_{6,k}\). The pair of entries for each
family gives the number of copies and the lowest energy of one copy.
The balanced sector at \(k=0\) occurs once and has lowest energy zero.}
\label{tab:six-values}
\footnotesize
\setlength{\tabcolsep}{3.25pt}
\begin{tabular}{@{}cr@{\hspace{6pt}}cr@{\hspace{6pt}}cr@{\hspace{6pt}}r@{}}
\toprule
 &&\multicolumn{2}{c}{Extreme \(B+A\)}&
 \multicolumn{2}{c}{Interior \(B+A+Z\)}&\\
\cmidrule(lr){3-4}\cmidrule(lr){5-6}
 \(k\)& \(D_{6,k}\)&Copies&\(E_{\min}\)&Copies&\(E_{\min}\)&States\\
\midrule
 0&51&---&---&---&---&51\\
 1&76&2&0.010704&---&---&152\\
 2&69&2&0.027239&1&0.203307&207\\
 3&44&2&0.055537&2&0.414248&176\\
 4&20&2&0.109402&3&0.666366&100\\
 5& 6&2&0.333327&4&1.328538&36\\
 6& 1&2&1.000000&5&2.000000&7\\
\midrule
 \multicolumn{6}{l}{Total number of states}&729\\
\bottomrule
\end{tabular}
\end{table}

\paragraph*{Five sectors at \(k=4\).}
Consider the five reduced words of the four-site example in
Subsection~\ref{sec:common-ends}. On six sites there is room for
two flats in any two positions or a peak \(ud\) in any of the five
balanced blocks. Hence
\begin{equation}\label{eq:six-dimension}
 D_{6,4}=\binom62+5=20,\qquad
 \dim\mathcal W_{6,4}=5\cdot20=100 .
\end{equation}
The two types of configuration mix. All three local moves act on
\(ddffuu\) in \(\HH_{2,2}\), giving
\begin{equation}\label{eq:six-row}
 \begin{aligned}
   &\HM\ket{ddffuu}=\tfrac72\ket{ddffuu}
   \\ &\quad{}-\tfrac12\bigl(\ket{dfdfuu}+\ket{dduduu}+\ket{ddfufu}\bigr).
  \end{aligned}
\end{equation}
The three neighbours arise from \(D_2,F_3,U_4\), respectively.
Each contributes \(1/2\) to the diagonal entry and the two boundary
projectors contribute one each.

The five rows at \(k=4\) in Fig.~\ref{fig:six-sectors} now have a
simple interpretation. Every level of \(B+A\) occurs in \(dddd\)
and \(uuuu\). Every level of \(B+A+Z\) occurs in \(dddu,dduu,duuu\).
The two \(20\times20\) matrices have forty distinct energies between
them. Thus \(\mathcal W_{6,4}\) contains twenty doublets and twenty
triplets, accounting for \(2\cdot20+3\cdot20=100\) states.

\paragraph*{The six sectors at \(k=5\).}
The \(k=5\) rows of Fig.~\ref{fig:six-sectors} allow a direct
test of the solution in Section~\ref{sec:one-flat}.
We find the roots of the two degree-six polynomials in
Eq.~\eqref{eq:one-polys} and compare \(2-x\) and \(3-x\),
respectively, with the ordered list \(E_1,\ldots,E_{729}\)
from the full Hamiltonian. Table~\ref{tab:one-six} locates each
prediction in this list. Every entry agrees to within \(10^{-12}\)
before rounding.

\begin{table}[!htbp]
\caption{The twelve energies at \(L=6,\ k=5\). The indices \(j\)
refer to the full spectrum in increasing order, starting with
\(E_1=0\) and counting every copy. Energies from the two
quantization polynomials are rounded to eight decimal places.
Asterisks mark the edge modes shown in Fig.~\ref{fig:one-bound-modes}.}
\label{tab:one-six}
\centering
\footnotesize
\setlength{\tabcolsep}{4pt}
\renewcommand{\arraystretch}{1.12}
\begin{tabular*}{\columnwidth}{@{\extracolsep{\fill}}cccc@{}}
\toprule
\multicolumn{2}{c}{Extreme doublets}&
\multicolumn{2}{c}{Interior quartets}\\
\cmidrule(lr){1-2}\cmidrule(lr){3-4}
\(j\)& \(2-x\) & \(j\) & \(3-x\)\\
\midrule
 24--25 & \(0.33332664^{\ast}\) & 162--165 & \(1.32853846^{\ast}\)\\
 93--94 & \(1.04849390\) & 166--169 & \(1.33829786^{\ast}\)\\
 179--180 & \(1.39021933\) & 357--360 & \(2.26465829\)\\
 279--280 & \(1.91714844\) & 478--481 & \(2.82103682\)\\
 406--407 & \(2.45662759\) & 589--592 & \(3.40680325\)\\
 486--487 & \(2.85418409\) & 645--648 & \(3.84066532\)\\
\bottomrule
\end{tabular*}
\end{table}

For instance, entries \(162\)--\(165\) and \(166\)--\(169\)
are the even and odd bound states of the flat, respectively.
Each occurs once in \(duuuu,dduuu,ddduu,ddddu\).
The splitting between the two quartets is approximately
\(0.00975940\). The six interior energies account for all the
quartets in Fig.~\ref{fig:six-full}.

\paragraph*{Comparison of all the levels.}
Let \(E_j\), \(S_j\) and \(R_j\) denote the ordered energies obtained
from the full matrix, the \(28\) individual sectors and the \(12\)
representatives, respectively. To form the last list, we repeat
every eigenvalue according to Table~\ref{tab:six-values} before
sorting. Each list then has \(729\) entries. In double precision we find
\begin{equation}\label{eq:six-error}
 \begin{gathered}
  \max_{1\leq j\leq729}|E_j-S_j|<10^{-12},\\
  \max_{1\leq j\leq729}|E_j-R_j|<10^{-12}.
 \end{gathered}
\end{equation}
The largest matrix in the last calculation is \(76\times76\).
We also compare each of the \(28\) sectors with its assigned
representative. The maximum difference between corresponding
ordered eigenvalues is less than \(10^{-12}\) in every sector.

\subsection{Where do the multiplicities come from?}\label{sec:six-counts}

Two energies that look identical in a plot may be distinct. For
example, the closest pair of levels in the full spectrum consists of
a doublet at \(E\simeq1.11214094\) from the extreme sectors at \(k=1\)
and a triplet at \(E\simeq1.11215045\) from the interior sectors at
\(k=4\). We now examine an exact coincidence.

\paragraph*{The seven states at \(E=2\).}
Follow the vertical line at \(E=2\) in Fig.~\ref{fig:six-sectors}.
At \(k=6\) the five interior sectors each contain a single word,
\[
 duuuuu,\quad dduuuu,\quad ddduuu,\quad dddduu,\quad dddddu .
\]
No bulk move is possible. Each word begins with a down and ends
with an up, so both boundary projectors contribute one unit of energy.
This accounts for five of the seven states. The \(k=5\) sectors
cannot contribute, as shown in Appendix~\ref{app:one-disjoint}.
The remaining two are
in the balanced sector. Indeed, direct row reduction gives
\[
 \begin{aligned}
  \operatorname{rank}(B_{6,0}-2I_{51})&=49,\\
  \dim\ker(B_{6,0}-2I_{51})&=51-49=2 .
 \end{aligned}
\]
Thus the observed multiplicity is \(5+2=7\). The five product states
have distinct reduced words. The two balanced states are independent
superpositions within a single sector. Appendix~\ref{app:six-e2}
gives all seven eigenstates explicitly.

\begin{table}[!htbp]
\centering
\caption{Origin of the multiplicities in Fig.~\ref{fig:six-full}.
The last column counts states by multiplying the number of distinct
energies by their multiplicity \(r\).}\label{tab:six-counts}
\footnotesize
\setlength{\tabcolsep}{3pt}
\begin{tabular}{@{}clrr@{}}
\toprule
\(r\)&Contributing sectors&\shortstack[r]{Distinct\\energies}&States\\
\midrule
1 & \shortstack[l]{Balanced, excluding \(E=2\),\\and interior at \(k=2\)} & \(49+69=118\)&118\\[3pt]
2 & \shortstack[l]{All extreme pairs and\\interior at \(k=3\)} & \(216+44=260\)&520\\[2pt]
3 & Interior at \(k=4\) & 20&60\\
4 & Interior at \(k=5\) & 6&24\\[3pt]
7 & \shortstack[l]{Balanced and interior at \(k=6\),\\both at \(E=2\)}&1&7\\
\midrule
\multicolumn{2}{l}{Total}&405&729\\
\bottomrule
\end{tabular}
\end{table}

\paragraph*{An exact check.}
The matrix \(2\HM\) has integer entries. We computed its characteristic
polynomial directly and also as the product of the characteristic
polynomials of the doubled representatives, each raised to its
copy number in \eqref{eq:spectral-sum}. The two polynomials agree
coefficient by coefficient. Grouping the roots by multiplicity gives
\begin{equation}\label{eq:six-poly}
 \begin{aligned}
  &\det(tI_{729}-2\HM)\\ &\quad{}=Q_1(t)\,Q_2(t)^2\,Q_3(t)^3\,Q_4(t)^4\,(t-4)^7 .
 \end{aligned}
\end{equation}
The monic factors \(Q_1,Q_2,Q_3,Q_4,t-4\) have simple roots and no two share
a root. Their degrees are \(118,260,20,6,1\), respectively. A root
of \(Q_r\) gives an energy \(E=t/2\) of multiplicity \(r\). Thus the
multiplicities in Fig.~\ref{fig:six-full} can be checked without
choosing a numerical tolerance. In particular, by
Eq.~\eqref{eq:one-char} the entire factor \(Q_4(t)\) is
\(g_{\mathrm{int}}(3-t/2)\) at \(L=6\), while
\(g_{\mathrm{ext}}(2-t/2)\) divides \(Q_2(t)\).

\paragraph*{Accounting for every state.}
Before we restore the copies, the twelve representatives give
\(51+76+2(69+44+20+6+1)=407\) eigenvalues. The energy \(E=2\)
appears three times in this list, twice in the balanced block and
once in the interior representative at \(k=6\). This already explains
the difference between \(407\) entries and \(405\) distinct energies.
For every other energy, the copy number alone fixes its full
multiplicity, as shown in Table~\ref{tab:six-counts}.

We return to the interior family at arbitrary \(L\) and \(k\geq2\). Here \(m=k-2p\), so the values of \(m/2\)
run in unit steps from \(-(k-2)/2\) to \((k-2)/2\).
These are the weights of a spin-\((k-2)/2\) representation of \(SU(2)\).
Equation~\eqref{eq:interior-copies} supplies an eigenstate of the same
energy at each weight. This suggests constructing the symmetry
generators by changing \(p\) while keeping the common path fixed.

\section{Nonlocal symmetries of the open chain}\label{sec:hidden-su2}

Each term of the form \(H_*\otimes I_n\) in Eq.~\eqref{eq:spectral-sum} allows us to mix the \(n\) equivalent sectors by any \(U(n)\) rotation, provided we use the same rotation for every path. We can choose these rotations independently for each extreme pair and each interior family.  For instance, consider the three interior sectors \(dddu,dduu,duuu\) in
Fig.~\ref{fig:six-sectors}. A \(U(3)\) rotation can mix all three.
Their magnetizations give them a natural order. The values of \(m/2\)
are \(-1,0,1\), and each step to the right changes the last unmatched
down into an up. Can a single set of generators, like the ladder operators of \(SU(2)\), connect states of
equal energy in this way for every interior family?

We show how to construct such ladder operators in the presence of the
boundaries to obtain precisely such a nonlocal \(SU(2)\) symmetry.
Its two quantum numbers have a direct meaning for the spin chain.
The weight \(\mu=m/2\) measures half the magnetization, and the spin
\(j=(k-2)/2\) determines the length of the reduced word. Reflection
combined with spin inversion gives a second, commuting \(SU(2)\)
on the extreme pairs. Finally, we show how both actions fit into the
independent \(U(2)\) and \(U(k-1)\) rotations of the extreme and
interior sectors, respectively.

\subsection{From reduced words to \texorpdfstring{\(SU(2)\)}{SU(2)} multiplets}
\label{sec:su2-weights}

Fix a common path \(\alpha\) and let \(k=p+q\). By
Eq.~\eqref{eq:bulk-factor}, the bulk Hamiltonian acts identically
on all \(k+1\) sectors. As \(p\) decreases from \(k\) to zero,
\(m/2=k/2-p\) increases from \(-k/2\) to \(k/2\) in unit steps.
We can therefore take \(m/2\) as the weight \(\mu\), the eigenvalue of
\(J^z_{\mathrm{bulk}}\) in a spin-\(k/2\) multiplet. With \(\hbar=1\),
the raising operator acts as
\begin{equation}\label{eq:su2-bulk}
 J^+_{\mathrm{bulk}}\ket{\alpha,p,q}
  =\sqrt{p(q+1)}\,\ket{\alpha,p-1,q+1}\;(p>0)
\end{equation}
and vanishes at \(p=0\). Appendix~\ref{app:bulk-ladder} explains the
normalization.

This ladder operator changes when we include the boundaries.
At \(L=2\), \(J^+_{\mathrm{bulk}}\ket{du}=\sqrt2\ket{uu}\).
Neither word admits a bulk move, yet the boundaries assign energy
two to \(du\) and one to \(uu\). This step takes us from an interior
sector to an extreme one. To stay within the family of identical
Hamiltonians in Eq.~\eqref{eq:common-full}, we restrict the ladder
to \(1\leq p\leq k-1\).

Every interior reduced word has the form
\begin{equation}\label{eq:su2-inner-string}
 d^pu^q=d\bigl(d^{p-1}u^{q-1}\bigr)u,\qquad p,q\geq1 .
\end{equation}
The outer \(d\) and \(u\) contribute zero net magnetization. The
\(k-2\) inner letters give \(k-1\) successive weights, as shown in
Table~\ref{tab:su2-interior}. Since a spin-\(j\) multiplet has
\(2j+1\) weights, we obtain
\begin{equation}\label{eq:su2-weights}
 \begin{gathered}
  j=\frac{k-2}{2},\quad \mu=\frac{q-p}{2}=\frac{m}{2},\\
  \mu=-j,-j+1,\ldots,j .
 \end{gathered}
\end{equation}

\begin{table*}[tp]
\centering
\caption{Interior reduced words in order of increasing weight.
For each fixed common path \(\alpha\), one row gives a complete
spin multiplet.}\label{tab:su2-interior}
\small
\setlength{\tabcolsep}{7pt}
\begin{tabular}{@{}clccc@{}}
\toprule
\(k\)& Reduced words & \(\mu=m/2\) & \(j\) & Multiplet\\
\midrule
2 & \(du\) & \(0\) & \(0\) & Singlet\\
3 & \(ddu,\,duu\) & \(-\tfrac12,\tfrac12\) & \(\tfrac12\) & Doublet\\
4 & \(dddu,\,dduu,\,duuu\) & \(-1,0,1\) & \(1\) & Triplet\\
5 & \(ddddu,\,ddduu,\,dduuu,\,duuuu\) &
 \(-\tfrac32,-\tfrac12,\tfrac12,\tfrac32\) & \(\tfrac32\) & Quartet\\
6 & \(dddddu,\,dddduu,\,ddduuu,\,dduuuu,\,duuuuu\) &
 \(-2,-1,0,1,2\) & \(2\) & Quintet\\
\bottomrule
\end{tabular}
\end{table*}

Moving one place to the right in a row changes the \emph{last
unmatched down} into an up. This raises \(\mu\) by one and leaves
all balanced blocks fixed. The reverse step changes the \emph{first
unmatched up} into a down. Using this we can construct the desired ladder operators as follows.

Write \(\ket p=\ket{\alpha,p,k-p}\) and
\(J^+\ket p=c_p\ket{p-1}\) with \(c_p\geq0\). Raising stops at
\(p=1\), so \(c_1=0\). Since \(J^-=(J^+)^\dagger\) lowers with
amplitude \(c_{p+1}\), the relation \([J^+,J^-]=2J^z\) gives
\[
 c_{p+1}^2-c_p^2=k-2p,\qquad
 c_p^2=\sum_{r=1}^{p-1}(k-2r)=(p-1)q .
\]
Hence, for \(p,q\geq1\),
\begin{equation}\label{eq:su2-action}
\begin{aligned}
 J^+\ket{\alpha,p,q}
   &=\sqrt{(p-1)q}\,\ket{\alpha,p-1,q+1},\\
 J^-\ket{\alpha,p,q}
   &=\sqrt{p(q-1)}\,\ket{\alpha,p+1,q-1},\\
 J^z\ket{\alpha,p,q}
   &=\tfrac12(q-p)\ket{\alpha,p,q}.
\end{aligned}
\end{equation}
Thus \(J^+\) vanishes at \(p=1\) and \(J^-\) at \(q=1\).
We set all three generators to zero on the balanced and extreme
sectors.

\begin{figure*}[tp]
\centering
\begin{tikzpicture}[x=5.35mm,y=5mm,font=\small]
\newcommand{\chargepath}[5]{%
\begin{scope}[shift={(#1,0)}]
  \node at (5.5,3.10) {#5};
  \fill[markink!10] (4,-3.15) rectangle (5,2.38);
  \draw[baseink!70,densely dashed] (-.18,0)--(11.24,0);
  \draw[pathink,line width=1.15pt,line join=round]
     (0,0)--(1,1)--(2,0)--(3,-1)--(4,-1)
     (5,#2)--(6,{#2+1})--(7,{#2+2})--(8,{#2+1})--(9,#2)
     --(10,#3)--(11,#3);
  \draw[markink,line width=1.9pt,line cap=round] (4,-1)--(5,#2);
  \foreach \site/\lev in {0/0,1/1,2/0,3/-1,4/-1,5/#2,6/{#2+1},
        7/{#2+2},8/{#2+1},9/#2,10/#3,11/#3}
     \fill[pathink] (\site,\lev) circle (1.15pt);
  \foreach \site/\letter in {1/u,2/d,3/d,4/f,6/u,7/u,8/d,9/d,10/u,11/f}
     \node[font=\footnotesize] at (\site-.5,-2.76) {\(\letter\)};
  \node[text=markink] at (4.5,-2.76) {\(\mathbf{#4}\)};
  \node[font=\scriptsize,text=markink] at (4.5,1.82) {\(5\)};
\end{scope}}
\chargepath{0}{-2}{-1}{d}{\(\ket{w_\ast}\in\HH_{2,1},\quad \mu=-\tfrac12\)}
\chargepath{15}{0}{1}{u}{\(\ket{w'}\in\HH_{1,2},\quad \mu=+\tfrac12\)}
\draw[-{Latex[length=2mm]},semithick] (11.55,.45)--(14.45,.45)
   node[midway,above] {\(J^+\)};
\draw[-{Latex[length=2mm]},semithick] (14.45,-.45)--(11.55,-.45)
   node[midway,below] {\(J^-\)};
\end{tikzpicture}
\caption{The spin-\(\tfrac12\) doublet with common path \(\alpha_\ast\).
The two words differ only at site 5. Raising the weight by one lifts
the path from that site onwards by two height units. The blocks
\(ud,f,uudd,f\) retain their shapes.}\label{fig:su2-raise}
\end{figure*}
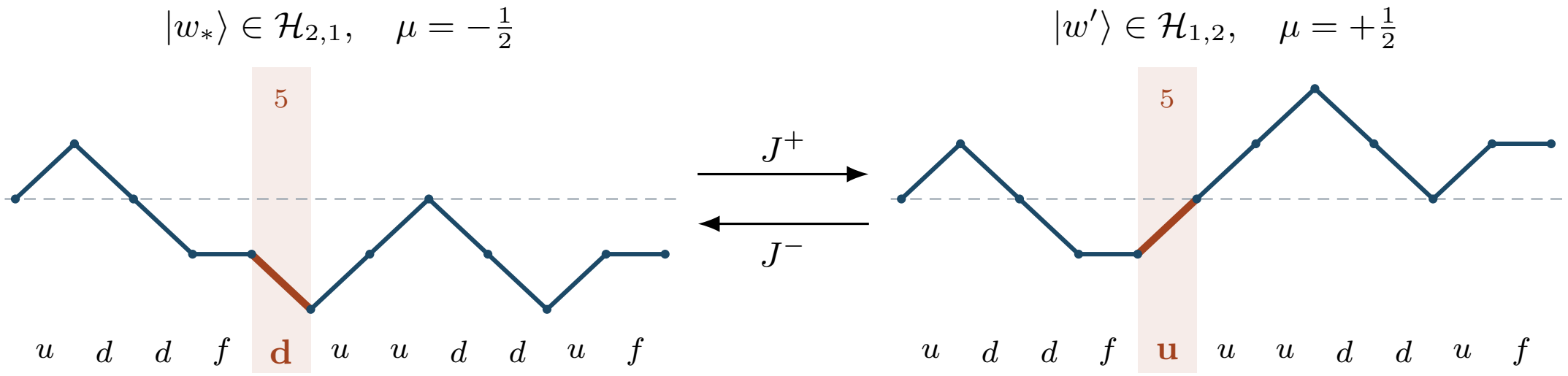

As an example consider the eleven-site word \(w_\ast\). The last unmatched down is at site 5. Since
\((p,q)=(2,1)\), the amplitude is one and \(J^+\ket{w_\ast}=\ket{w'}\),
as shown in Fig.~\ref{fig:su2-raise}. These two words form a spin
doublet even though neither is an energy eigenstate.

Each ladder step changes \(\mu\) by one, so
\([J^z,J^\pm]=\pm J^\pm\). Together with \([J^+,J^-]=2J^z\) this
completes the angular momentum algebra, with
\(J^x=(J^++J^-)/2\) and \(J^y=(J^+-J^-)/(2i)\).
All consecutive weights are connected, so each row of
Table~\ref{tab:su2-interior} forms one irreducible multiplet at fixed
\(\alpha\).

How do the two conserved quantities that label a sector enter this
description? Recall that \(\widehat K\), introduced in
Eq.~\eqref{eq:length-charge}, counts the unmatched letters. Its
eigenvalue \(k\) and the magnetization \(m\) together specify the
sector by Eq.~\eqref{eq:joint-sector}. In Fig.~\ref{fig:su2-raise},
applying \(J^+\) changes \(m\) from \(-1\) to \(+1\) while leaving
\(k=3\) unchanged. We have moved between the two weights of the
same doublet.

In general, \(m\) fixes the position on the ladder through the
eigenvalue \(\mu=m/2\) of \(J^z\), while \(k\) fixes the size of
the multiplet through \(2j+1=k-1\). The quadratic Casimir
\(\mathbf J^2\) therefore has eigenvalue \(j(j+1)=k(k-2)/4\)
throughout the multiplet.

Why must we restrict these relations to the interior sectors?
The extreme word \(u^L\) has \(k=m=L\), yet all three generators
annihilate it. To write the two identities on the full Hilbert
space, we therefore project onto the interior sectors using
\(\Pi_{\mathrm{int}}=\sum_{p,q\geq1,\,p+q\leq L}\Pi_{p,q}\).
We obtain
\begin{equation}\label{eq:su2-charges}
 J^z=\tfrac12\Pi_{\mathrm{int}}\Sz,\qquad
 \mathbf J^2=\tfrac14\Pi_{\mathrm{int}}
             \bigl(\widehat K^2-2\widehat K\bigr).
\end{equation}

\subsection{\texorpdfstring{\(SU(2)\times SU(2)\)}{SU(2) x SU(2)} symmetry of the open Motzkin chain}
\label{sec:su2-symmetry}

At \(L=6\) and \(k=4\) we found twenty triplets and twenty doublets
in Fig.~\ref{fig:six-sectors}. In every triplet \(J^+/\sqrt2\)
takes us from \(dddu\) to \(dduu\) and then to \(duuu\).
The same ladder annihilates both extreme sectors, \(dddd\) and \(uuuu\).
What connects the two members of each doublet?

For every \(k>0\), the reflection with spin inversion \(\mathcal R\)
of Eq.~\eqref{eq:rev-invert} exchanges \(\HH_{k,0}\) and \(\HH_{0,k}\).
To turn this exchange into a pair of ladder operators, we project
onto the initial sector of each step. With
\(\Pi_d=\sum_{k=1}^L\Pi_{k,0}\) and \(\Pi_u=\sum_{k=1}^L\Pi_{0,k}\),
define
\begin{equation}\label{eq:su2-ext}
 \begin{gathered}
  J_{\mathrm{ext}}^+=\mathcal R\Pi_d,\quad
  J_{\mathrm{ext}}^-=\mathcal R\Pi_u,\\
  J_{\mathrm{ext}}^z=\tfrac12(\Pi_u-\Pi_d).
 \end{gathered}
\end{equation}

\begin{theorem}\label{thm:su2-open}
Equations~\eqref{eq:su2-action} and \eqref{eq:su2-ext} define two
commuting \(SU(2)\) symmetries of \(\HM\). For \(L\geq3\) they give
a faithful action of \(SU(2)\times SU(2)\). The first factor acts with spin
\((k-2)/2\) on each interior multiplet and the second with spin
\(\tfrac12\) on each extreme pair. Both act trivially on the
balanced sector.
\end{theorem}

\begin{proof}
For \(k\geq2\) the interior subspace is
\(\bigoplus_{p=1}^{k-1}\HH_{p,k-p}\simeq
\mathcal V_{L,k}\otimes\mathbb C^{k-1}\).
On this space, Eqs.~\eqref{eq:common-full} and \eqref{eq:su2-action} give
\begin{equation}\label{eq:su2-tensor}
 \begin{aligned}
  \HM&\simeq H^{\mathrm{int}}_{L,k}\otimes I_{k-1},\\
  J^a&\simeq I_{D_{L,k}}\otimes S^a_{(j)},\quad j=(k-2)/2 ,
 \end{aligned}
\end{equation}
where \(S^a_{(j)}\) are the spin-\(j\) matrices. The Hamiltonian
acts on the common path and the generators act on the reduced
word, so they commute. The proof of Proposition~\ref{prop:bulk-factor}
shows that \(U_i+D_i\) and \(F_i\) each have the same path matrix
for all interior labels. By Eq.~\eqref{eq:ends-tests} so does each
boundary projector. All these terms preserve the other sectors,
where \(J^a\) vanishes. Hence, for \(a=x,y,z\) and every bond \(i\),
\begin{equation}\label{eq:su2-terms}
 [J^a,U_i+D_i]=[J^a,F_i]=[J^a,P_1^d]=[J^a,P_L^u]=0 .
\end{equation}

The extreme generators commute with \(\HM\) since
\(\mathcal R,\Pi_d,\Pi_u\) do. Choose an orthonormal eigenbasis
in each \(\HH_{k,0}\), \(k>0\). Pair every basis vector \(\ket\phi\)
with \(\mathcal R\ket\phi\) in \(\HH_{0,k}\) at the same energy.
Their weights under \(J_{\mathrm{ext}}^z\) are \(-\tfrac12,\tfrac12\).
Since \(\mathcal R^2=I\), \(J_{\mathrm{ext}}^+\) takes the first
state to the second with unit amplitude and
\(J_{\mathrm{ext}}^-=(J_{\mathrm{ext}}^+)^\dagger\) reverses the
step. Thus every pair is a spin-\(\tfrac12\) doublet.

Each set of generators vanishes on the range of the other, so
\([J^a,J_{\mathrm{ext}}^b]=0\). For \(L\geq3\), an interior
doublet at \(k=3\) and an extreme doublet at \(k=1\) each carry a
faithful action of one factor with the other acting trivially.
The product action is therefore faithful.
\end{proof}

The two actions change the magnetization in different ways.
An interior step \(J^+\) raises \(m\) by two, whereas
\(J_{\mathrm{ext}}^+\) takes \(m=-k\) to \(m=k\). Combining these
weights with Eq.~\eqref{eq:su2-charges} gives
\begin{equation}\label{eq:su2-mag}
 \tfrac12\Sz=J^z+\widehat K J_{\mathrm{ext}}^z .
\end{equation}
Both ladders preserve \(k\). The \(k-1\) copies of each eigenvector
of \(H^{\mathrm{int}}_{L,k}\) in Eq.~\eqref{eq:interior-copies}
form one multiplet. For example, at \(L=6\) the seven states at
\(E=2\) comprise a quintet at \(k=6\) and two balanced singlets.

The interior ladder operator is nonlocal even though it changes a single
letter. For any \(\ell\geq1\), consider
\[
 w_1=d\,f^\ell\,\underline d\,f^\ell\,f\,u,\qquad
 w_2=f\,f^\ell\,\underline d\,f^\ell\,d\,u .
\]
Both reduce to \(ddu\), but only in \(w_1\) is the underlined down
the last unmatched one. Flipping it to an up gives words \(v_1,v_2\)
with \(\bra{v_1}J^+\ket{w_1}=1\) and \(\bra{v_2}J^+\ket{w_2}=0\).
No sum of terms of fixed range \(R\) can distinguish these matrix
elements. Only terms containing the flipped site contribute, and for
\(\ell\geq R\) the two transitions agree throughout their support.
For the extreme ladder operator, the single matrix element
\(\bra{u^L}J_{\mathrm{ext}}^+\ket{d^L}=1\) already requires support
on all \(L\) sites.

By Eq.~\eqref{eq:su2-terms} the interior symmetry survives for
arbitrary real couplings in
\begin{equation}\label{eq:su2-family}
 \begin{aligned}
  H(a,b,c_{\mathrm L},c_{\mathrm R})&=
  \sum_{i=1}^{L-1}\bigl[a_i(U_i+D_i)+b_i F_i\bigr]
        \\ &\quad{}+c_{\mathrm L}P_1^d+c_{\mathrm R}P_L^u .
 \end{aligned}
\end{equation}
The extreme symmetry also survives when \(a_i=a_{L-i}\),
\(b_i=b_{L-i}\) and \(c_{\mathrm L}=c_{\mathrm R}\), which preserve
\(\mathcal R\). Unequal boundary strengths split the doublet
\(\ket{d^L},\ket{u^L}\) into energies \(c_{\mathrm L},c_{\mathrm R}\).

\subsection{Independent unitary rotations of equivalent sectors}
\label{sec:copy-group}

In Theorem~\ref{thm:su2-open} a single \(SU(2)\) element acts on
every interior family in its spin-\((k-2)/2\) representation.
A second element acts on all the extreme pairs. How much freedom
do we gain by allowing independent rotations at each \(k\)?

For \(k>0\), the two extreme matrices in Eq.~\eqref{eq:common-full}
are \(B+A\) and \(B+Z\). To make them identical, we pair each state
of \(\HH_{k,0}\) with its image under \(\mathcal R\). Thus we change
only the basis of \(\HH_{0,k}\) in Eq.~\eqref{eq:path-unitary}, setting
\begin{equation}\label{eq:aligned-copies}
 S_0=\mathcal R T_{k,0},\qquad S_p=T_{p,k-p}\quad(1\leq p\leq k).
\end{equation}
We identify \(S_p\ket\alpha\) with
\(\ket\alpha\otimes\ket p\), where \(\ket p\) labels the sector
\(\HH_{p,k-p}\). Both extreme sectors now have the matrix \(B+A\).

\begin{theorem}[Unitary symmetry on the sector labels]\label{thm:copy-group}
Consider rotations that preserve \(k\) and apply the same unitary
\(V_k\) to the sector labels for every path \(\alpha\).
The groups of such symmetries of the bulk and open-chain Hamiltonians
are, respectively,
\begin{align}
 G_{\mathrm{bulk}}&\simeq\prod_{k=0}^L U(k+1),
 \label{eq:bulk-multgroup}\\
 G_{\mathrm{mult}}&\simeq U(1)\times\prod_{k=1}^L U(2)
                  \times\prod_{k=2}^L U(k-1).
 \label{eq:su2-multgroup}
\end{align}
\end{theorem}
\begin{proof}
Let \(Q_k=\sum_{p=1}^{k-1}\ket p\bra p\) project onto the interior
labels. Since \(\mathcal R\) commutes with both Hamiltonians,
Eqs.~\eqref{eq:bulk-factor} and \eqref{eq:common-full} give, for \(k>0\),
\begin{equation}\label{eq:aligned-H}
 \begin{aligned}
  \HB&\simeq B\otimes I_{k+1},\\
  \HM&\simeq(B+A)\otimes I_{k+1}+Z\otimes Q_k .
 \end{aligned}
\end{equation}
Every \(I_{D_{L,k}}\otimes V_k\) commutes with the bulk. Its
commutator with the open chain is \(Z\otimes[V_k,Q_k]\).
The path \(f^{L-k}u^k\) has empty last block, so \(Z\ne0\).
Thus \(V_k\) is a symmetry precisely when it preserves the kernel
and the range of \(Q_k\) separately. We may rotate the two extreme
labels by \(U(2)\) and the \(k-1\) interior labels independently by
\(U(k-1)\). At \(k=1\) only the pair remains.
At \(k=0\) we have a single phase on the balanced sector.
\end{proof}

We can write the generators directly in the word basis. For labels
\(r,s\) in the same family, the matrix unit \(E^{(k)}_{rs}\) transfers
a state from copy \(s\) to copy \(r\),
\[
 E^{(k)}_{rs}=S_r S_s^\dagger,\qquad
 E^{(k)}_{rs}S_t\ket\alpha=\delta_{st}S_r\ket\alpha .
\]
Together with \(\Pi_{0,0}\), these operators span the algebra
\begin{equation}\label{eq:su2-multalg}
 \mathcal A_{\mathrm{mult}}\simeq
 \mathbb C\oplus\bigoplus_{k=1}^L M_2(\mathbb C)
 \oplus\bigoplus_{k=2}^L M_{k-1}(\mathbb C).
\end{equation}
Its skew-Hermitian elements form the Lie algebra of
\(G_{\mathrm{mult}}\). Each \(U(n)\) contributes \(n^2\) generators,
giving \(1+6\cdot4+\sum_{n=1}^5 n^2=80\) at \(L=6\).

At \(k=4\), for example, the Hermitian generator
\(X=E^{(4)}_{13}+E^{(4)}_{31}\) couples \(dddu\) directly to \(duuu\)
and annihilates \(dduu\). The two coupled weights differ by two, so
no linear combination of \(J^x,J^y,J^z\) has this matrix element.
The \(SU(3)\) rotation \(e^{-i\theta X}\) mixes the two outer states
of every triplet while leaving its middle state fixed.

\paragraph*{Summary.}
At fixed \(k=p+q\), we consider rotations of the sector labels that
act in the same way for every common path.
\begin{enumerate}
 \setlength{\itemsep}{3pt}
 \setlength{\parsep}{0pt}
 \item \emph{Bulk \(SU(2)\) symmetry.}
 The \(k+1\) copies of each eigenvector of \(B_{L,k}\) form a single
 spin-\(k/2\) multiplet under a nonlocal \(SU(2)\). Its weights are
 \(m/2=(q-p)/2\).

 \item \emph{Bulk unitary rotations.}
 Since all \(k+1\) sectors share the same path matrix, any \(U(k+1)\)
 rotation of their labels commutes with \(\HB\). We can choose this
 rotation independently at each \(k\).

 \item \emph{Open-chain \(SU(2)\times SU(2)\) symmetry.}
 The boundaries distinguish the interior sectors from the extreme pair.
 For \(k\geq2\), the first \(SU(2)\) acts on the \(k-1\) interior copies
 with spin \((k-2)/2\). For \(k>0\), reflection with spin inversion
 maps each eigenstate in \(\HH_{k,0}\) to a partner in \(\HH_{0,k}\).
 Together they form a doublet of the second \(SU(2)\), which commutes
 with the first.

 \item \emph{Open-chain unitary rotations.}
 At each \(k>0\) we can rotate the extreme pair by \(U(2)\) and,
 for \(k\geq2\), the interior copies independently by \(U(k-1)\).
 At \(k=0\) only a common \(U(1)\) phase remains.
\end{enumerate}

\section{Conclusion}\label{sec:conclusion}

The reduced word \(d^pu^q\) tells us which spin configurations
the local Motzkin moves connect. The common path basis then
allows us to obtain eigenstates in sectors of different
magnetizations by solving a single eigenvalue problem for each
family. At fixed \(k=p+q\), the full open Hamiltonian
admits \(U(2)\) rotations of the extreme pair for \(k>0\) and
independent \(U(k-1)\) rotations of the interior sectors for
\(k\geq2\).

Within this unitary symmetry group we constructed two commuting
\(SU(2)\) actions. Together they give a faithful nonlocal action
of \(SU(2)\times SU(2)\) for \(L\geq3\). Each eigenvector of the
interior representative gives a spin-\((k-2)/2\) multiplet. Each extreme eigenstate and its
image under reflection combined with spin inversion form a
doublet with magnetizations \(-k\) and \(k\). The balanced
sector consists of singlets. Several multiplets can share an
energy. On six sites, for example, the seven states at \(E=2\)
form a quintet and two singlets.

Including the balanced sector, \(2L\) representative matrices
suffice to reconstruct the spectrum of the \(3^L\times3^L\)
Hamiltonian. At \(L=6\) we verified this reconstruction by
comparing the characteristic polynomials coefficient by coefficient.
The largest representative still has dimension of order
\(3^L/L\). For fixed \(s=L-k\), however, counting paths gives
\(D_{L,L-s}\sim L^s/s!\), and the symmetries reduce the \(L-s+1\)
sectors to at most two eigenvalue problems.

We solved the first two cases analytically. For \(s=0\) the
boundaries alone determine the energies of the \(L+1\) frozen
product states. For \(s=1\) and \(L\geq2\), solving for the motion
of a single flat step gives all \(L^2\) eigenstates, including
those bound to the ends.
For \(L\geq3\), the two representatives have disjoint spectra of
\(L\) distinct energies each. Within \(\mathcal W_{L,L-1}\) these
energies have multiplicities \(2\) and \(L-2\) for the extreme
and interior families, respectively. The lowest energy at \(k=L-1\)
tends to \(1/3\) as \(L\) grows, even though the gap of the full
chain closes.

At \(s=2\) two flats can move separately. When they occupy
adjacent sites they can turn into a peak \(ud\). The amplitudes
for the \(\binom{L}{2}\) positions of two flats then couple to
those for the \(L-1\) positions of a peak. More generally, only \(ff\leftrightarrow ud\) changes the
number of matched pairs, and it does so by one. Ordering the basis
by this number gives a block tridiagonal matrix with
\(\lfloor s/2\rfloor+1\) diagonal blocks. Whether this structure
leads to an analytical solution for larger \(s\) remains open.

The extreme and interior sectors respond differently to changes
in the couplings of Eq.~\eqref{eq:su2-family}. All interior \(U(k-1)\) rotations
commute separately with each \(U_i+D_i\), each \(F_i\) and both
boundary projectors. They therefore belong to the \emph{bond
commutant}~\cite{MM} and survive arbitrary changes in these
couplings. Within each extreme \(U(2)\) only independent phases
survive such changes, since \(P_1^d\) distinguishes the partners
\(\ket{d^kf^{L-k}}\) and \(\ket{f^{L-k}u^k}\).

A particularly interesting direction for future work is to obtain
the full spectrum of the open spin-1 Motzkin chain analytically
by exploiting the representation theory of the Motzkin algebra.
The common path spaces constructed in this work provide a natural
starting point for such an investigation. In particular they help relate the bulk bond algebra to the
Motzkin algebra. As shown in the proof of
Proposition~\ref{prop:bulk-factor}, the operators \(U_i+D_i\) and
\(F_i\) act identically on all \(k+1\) copies of
\(\mathcal V_{L,k}\). At loop weight three the Motzkin algebra
is semisimple and its irreducible modules have bases indexed by
the same paths in Eq.~\eqref{eq:path-space}~\cite{BH,JY}. Thus
\[
 \begin{aligned}
  &\operatorname{Alg}\{U_i+D_i,F_i:1\leq i<L\}
  \\ &\quad\subseteq \bigoplus_{k=0}^L
  \bigl(\operatorname{End}(\mathcal V_{L,k})\otimes I_{k+1}\bigr)
  \ \simeq\ \mathrm{Mot}_L(3).
 \end{aligned}
\]
By Schur's lemma the middle algebra is the commutant of the bulk
\(SU(2)\), since each \(k\) corresponds to a different spin \(k/2\).
The bulk bonds generate a subalgebra of this commutant.

Thus an interesting possibility arises. Can we use the branching rule~\cite[Eq.~(4.10)]{BH} to relate
the spectra at lengths \(L-1\) and \(L\)? Removing the last step
of a path ending at \(k\) leaves a path ending at \(k-1\), \(k\)
or \(k+1\). For example, the twenty paths at \(L=6\), \(k=4\)
split into groups of \(14\), \(5\) and \(1\), respectively. By
tracking how the last bond couples these groups and including
the boundary terms of Eq.~\eqref{eq:common-full}, we hope to
derive a closed recursion for the characteristic polynomials of
the representative matrices. This would provide a route towards
an analytical solution of the full open chain.

\begin{acknowledgments}
We used ChatGPT-6.3 Astra (OpenAI) for help with the
combinatorial derivations in Appendix~\ref{app:dimensions},
numerical checks, and the preparation of the text, figures and
tables. The authors take full responsibility for this work.
\end{acknowledgments}

\appendix
\section{Sector dimensions and the cost of diagonalization}
\label{app:dimensions}
Fix a reduced word \(d^pu^q\) with \(k=p+q\leq L\). We derive the two
expressions for \(D_{L,k}=\dim\HH_{p,q}\) given after
Proposition~\ref{prop:equal-size} by counting the same words in two ways.
We then use the magnetization subspaces to derive the scaling and
cost estimates of Section~\ref{sec:scale}.

\subsection{Counting paths with a fixed reduced word}
\label{app:exact-counts}

\paragraph*{Balanced blocks and the ground state.}
Let \(\mathcal B_n\) denote the set of balanced words of length \(n\)
and \(\mathsf M_n=|\mathcal B_n|\). We count the empty word once,
so \(\mathsf M_0=1\). For \(n\geq1\) these words enter the normalized
ground state with equal amplitudes~\cite{BCMNS},
\begin{equation}\label{eq:app-ground}
 \ket{\Omega_n}=\frac{1}{\sqrt{\mathsf M_n}}
                \sum_{M\in\mathcal B_n}\ket M .
\end{equation}
Each projector must annihilate a state of zero energy. The bulk
projectors equate the amplitudes of words related by a move, so by
Proposition~\ref{prop:connected} the amplitude is constant on each
sector. For \(p+q>0\) the word \(d^pf^{n-p-q}u^q\) incurs a boundary
penalty, forcing that constant to vanish. No balanced word starts
with \(d\) or ends with \(u\). Hence the state in
\eqref{eq:app-ground} has zero energy and is unique up to a phase.

\paragraph*{Counting by block lengths.}
Choose the \(k\) unmatched sites in \(\binom Lk\) ways and place
\(d^pu^q\) on them in order. The gaps before, between and after
these sites have lengths \(\ell_0,\ldots,\ell_k\) summing to \(L-k\).
Filling every gap with flats gives just one word for this choice of
sites. By Proposition~\ref{prop:factor} we may fill each gap
independently with any balanced word of its length, and every word
in the sector occurs exactly once. Thus
\begin{equation}\label{eq:app-spaces}
 \HH_{p,q}\simeq
 \bigoplus_{\substack{\ell_0+\cdots+\ell_k=L-k\\ \ell_j\geq0}}
 \mathcal V_{\ell_0,0}\otimes\cdots\otimes\mathcal V_{\ell_k,0}.
\end{equation}
For \(\ell_j>0\) the paths in \(\ket{\Omega_{\ell_j}}\) form a basis
of the entire factor \(\mathcal V_{\ell_j,0}\). An empty gap contributes
\(\mathcal V_{0,0}\simeq\mathbb C\). Different summands have distinct
unmatched sites and are therefore orthogonal. A move across an
unmatched letter can still connect them, as in Eq.~\eqref{eq:flat-transfer}.

Introduce \(\mathcal M(x)=\sum_{n\geq0}\mathsf M_n x^n\), the generating function for Motzkin numbers. Taking
dimensions in \eqref{eq:app-spaces} gives
\begin{equation}\label{eq:app-block-count}
 D_{L,k}
 =\sum_{\substack{\ell_0+\cdots+\ell_k=L-k\\ \ell_j\geq0}}
      \prod_{j=0}^k\mathsf M_{\ell_j}
 =[x^{L-k}]\mathcal M(x)^{k+1},
\end{equation}
where \([x^s]\) selects the coefficient of \(x^s\). To determine
\(\mathcal M(x)\), consider the first letter of a nonempty balanced
word. A leading flat leaves a balanced word. For a leading up, the
first return to zero gives the unique decomposition \(uMdN\), with
\(M,N\) balanced. Including the empty word gives
\begin{equation}\label{eq:app-gf}
 \begin{aligned}
  \mathcal M(x)&=1+x\mathcal M(x)+x^2\mathcal M(x)^2
 \\ &=1+x+2x^2+4x^3+9x^4+\cdots .
 \end{aligned}
\end{equation}
For \(L=6\) and \(k=4\), the two remaining sites can lie in two
different gaps or in a single gap. In the latter case we can insert
either \(ff\) or \(ud\). Thus \(D_{6,4}=\binom52+5\cdot2=20\), in
agreement with Eq.~\eqref{eq:six-dimension}.

\paragraph*{Counting by matched pairs.}
By Eq.~\eqref{eq:path-space}, \(D_{L,k}\) counts nonnegative paths
of length \(L\) ending at height \(k\). It is therefore the entry in
row \(L\) and column \(k\) of the \emph{Motzkin triangle}, with both
indices starting at zero~\cite[p.~293]{DS}.
Such paths with \(r\) matched pairs and \(k\) unmatched ups have \(r\) downs and
\(k+r\) ups. Choose their \(k+2r\) sites in \(\binom L{k+2r}\) ways.
The remaining steps are flat and can be ignored when testing
nonnegativity of successive heights.

Of the \(\binom{k+2r}{r}\) arrangements of ups and downs, how many
reach height \(-1\)? In each such path interchange ups and downs
up to and including the first visit to \(-1\). For example,
\[
 \underbrace{udd}_{\text{first visit to }-1}\,uuu
 \quad\longleftrightarrow\quad
 \underbrace{duu}_{\text{first visit to }+1}\,uuu .
\]
The reflected segment originally had one more down than up. The
new path therefore has \(r-1\) downs and ends at \(k+2\). Every path
with this endpoint visits \(+1\), and reflecting up to that first
visit reverses the construction. The number of allowed arrangements is
\[
 \begin{gathered}
  \binom{k+2r}{r}-\binom{k+2r}{r-1}
  =\frac{k+1}{k+r+1}\binom{k+2r}{r},\\
  \binom{a}{-1}=0 .
 \end{gathered}
\]
Restoring the choice of sites and summing over \(r\) gives
\begin{equation}\label{eq:app-explicit}
 D_{L,k}=\sum_{r=0}^{\lfloor(L-k)/2\rfloor}
     \binom{L}{k+2r}\frac{k+1}{k+r+1}\binom{k+2r}{r}.
\end{equation}
The \(r=0\) term counts precisely the \(\binom Lk\) words obtained by
filling all gaps with flats.

For our eleven-site word \(w_\ast\) in Eq.~\eqref{eq:cuts-example},
the unmatched sites \(3,5,10\) give gap lengths \((2,1,4,1)\).
There are \(\mathsf M_2\mathsf M_1\mathsf M_4\mathsf M_1=18\) words
with reduction \(ddu\) and these same unmatched sites. Allowing all
choices of sites, the terms \(r=0,\ldots,4\) give
\[
 \begin{aligned}
  D_{11,3}&=[x^8]\mathcal M(x)^4
           \\ &=165+1848+4620+2640+165=9438 .
 \end{aligned}
\]
The word \(w_\ast\) contributes to the \(r=3\) term, since its blocks
\(ud\) and \(uudd\) contain three matched pairs in all.
The four possible reductions \(uuu,duu,ddu,ddd\) thus account for
\(4\cdot9438=37\,752\) states.

\paragraph*{The full Hilbert space.}
Each of the \(k+1\) reduced words of length \(k\) contributes
\(x^k\mathcal M(x)^{k+1}\) to the generating function, with one
factor of \(x\) for each unmatched letter. Summing over \(k\) and
using \(\sum_{k\geq0}(k+1)t^k=(1-t)^{-2}\), we obtain
\begin{equation}\label{eq:app-total-gf}
 \begin{aligned}
  \sum_{L\geq0}x^L\sum_{k=0}^L(k+1)D_{L,k}
  &=\sum_{k\geq0}(k+1)x^k\mathcal M(x)^{k+1}
  \\ &=\frac{\mathcal M(x)}{(1-x\mathcal M(x))^2}.
 \end{aligned}
\end{equation}
By Eq.~\eqref{eq:app-gf}, \((1-x\mathcal M(x))^2=(1-3x)\mathcal M(x)\).
The generating function therefore reduces to \(1/(1-3x)\).
Comparing coefficients of \(x^L\) gives
\begin{equation}\label{eq:app-total}
 \dim\HH_L=\sum_{k=0}^L(k+1)D_{L,k}=3^L .
\end{equation}

\subsection{Counting sectors at fixed magnetization}
\label{app:trinomial}

The sum over all \(k\) in Eq.~\eqref{eq:app-total} counts each
sector with its full multiplicity. To find the sum with just one
copy of each representative, it is useful to count words at fixed
magnetization first. Assign weights \(z^{-1},1,z\) to \(d,f,u\),
respectively. The weight of a word is \(z^m\) by Eq.~\eqref{eq:mag}.
Thus the trinomial coefficient
\begin{equation}\label{eq:trinomial}
 \mathsf T_{L,m}=[z^m]\tau(z)^L,\qquad \tau(z)=z^{-1}+1+z,
\end{equation}
is the dimension of \(\HH_L^{(m)}\).

For each allowed \(k\), precisely one pair \((p,q)\) has
\(q-p=m\) and \(p+q=k\), as shown in
Section~\ref{sec:sectors}. Hence
\begin{equation}\label{eq:mag-sum}
 \mathsf T_{L,m}
 =\sum_{j=0}^{\lfloor(L-|m|)/2\rfloor}D_{L,|m|+2j}.
\end{equation}
Subtracting the sum for \(m=k+2\) from that for \(m=k\) cancels
every term except \(D_{L,k}\). Thus
\begin{equation}\label{eq:tri-difference}
 D_{L,k}=\mathsf T_{L,k}-\mathsf T_{L,k+2}
        =\frac{k+1}{L+1}\mathsf T_{L+1,k+1}.
\end{equation}
For the last equality compare the coefficients of \(z^{k+1}\) in
\[
 z\frac{d}{dz}\tau(z)^{L+1}
   =(L+1)(z-z^{-1})\tau(z)^L.
\]
This avoids subtracting two nearly equal numbers when \(L\) is large
and \(k\) is small.

The sums for \(m=0,1\) in Eq.~\eqref{eq:mag-sum} together include
every \(k\) once. Those for \(m=2,3\) include every \(k\geq2\)
once more. These are exactly the multiplicities in the first line
of Eq.~\eqref{eq:sum-reps}. For example,
\[
 R_6=141+126+90+50=407.
\]
The full chain has \(729\) states. The difference counts the copies
that can be restored by symmetry.

\subsection{Scaling of the sector dimensions}
\label{app:scaling}

For a chain of six sites, the dimensions of the sectors with
\(k=0,1,\ldots,6\) are \(51,76,69,44,20,6,1\), respectively.
Why does the dimension first increase and then decrease? Where
does the maximum occur on a long chain? Throughout this subsection
we count the states in \emph{one} sector \(\HH_{p,q}\). For instance,
the entry \(76\) is the dimension of each of \(\HH_{0,1}\) and
\(\HH_{1,0}\), whereas their direct sum has dimension \(152\).

\paragraph*{From words to an unrestricted walk.}
Each word describes a walk. Imagine
constructing a word of length \(n\) by independently choosing one
of the three letters \(u,d,f\) at every site, each with probability
\(1/3\). Write \(X_j=1,-1,0\) for the respective steps. The sum
\(S_n=X_1+\cdots+X_n\) is the final height, or equivalently the
magnetization of the word. We allow the walk to go below zero.

The up and down contributions to the mean cancel. Both contribute
to the mean square, so
\[
 \mathbb E[X_j]=0,\quad
 \mathbb E[X_j^2]=\tfrac13(1^2+(-1)^2+0^2)=\tfrac23 .
\]
Independence gives \(\mathbb E[S_n]=0\) and
\(\operatorname{Var}(S_n)=2n/3\). Thus the typical fluctuation
of the final height is of order \(\sqrt n\).

How can a walk that may go below zero help us count the nonnegative
paths in Eq.~\eqref{eq:path-space}? Of the \(3^n\) equally likely
words, exactly \(\mathsf T_{n,m}\) end at height \(m\). Hence
\(\mathsf T_{n,m}=3^n\Pr(S_n=m)\). Substituting this in the
last expression in Eq.~\eqref{eq:tri-difference} gives
\begin{equation}\label{eq:sector-prob}
 \frac{D_{L,k}}{3^L}
   =3\,\frac{k+1}{L+1}\Pr(S_{L+1}=k+1).
\end{equation}
This identity is exact. The nonnegativity constraint has been
taken into account in Eq.~\eqref{eq:tri-difference}. We need only
the endpoint probability of an unrestricted walk of one additional
step. The factor of three comes from \(3^{L+1}/3^L\).

\paragraph*{The probability of a given final height.}
The central limit theorem suggests a Gaussian of width
\(\sqrt{2n/3}\). Here we need the probability of ending at a
particular integer \(m\). To obtain this local estimate, put
\(z=e^{it}\) in Eq.~\eqref{eq:trinomial}. Then
\[
 \phi(t)^n=\sum_{a=-n}^n\Pr(S_n=a)e^{iat},
 \qquad \phi(t)=\frac{1+2\cos t}{3}.
\]
Multiplying by \(e^{-imt}\) and integrating over one period
removes all terms except \(a=m\). Thus
\[
 \Pr(S_n=m)=\frac{1}{2\pi}\int_{-\pi}^{\pi}
             \phi(t)^n e^{-imt}\,dt .
\]
At \(t=0\) we have \(\phi(0)=1\), while
\(|\phi(t)|<1\) for \(0<|t|\leq\pi\). Raising \(\phi(t)\) to the
\(n\)-th power therefore suppresses the contribution away from
the origin. Near the origin,
\[
 \phi(t)=1-\frac{t^2}{3}+O(t^4).
\]
The leading correction becomes appreciable in the \(n\)-th
power when \(nt^2\) is of order one. This explains the change
of variable \(t=u/\sqrt n\), which gives
\[
 \sqrt n\,\Pr(S_n=m)=
 \frac{1}{2\pi}\int_{-\pi\sqrt n}^{\pi\sqrt n}
 \phi(u/\sqrt n)^n e^{-ium/\sqrt n}\,du .
\]
For fixed \(u\), the first factor has a simple limit,
\[
 \phi(u/\sqrt n)^n
 =\left(1-\frac{u^2}{3n}+O(n^{-2})\right)^n
 \longrightarrow e^{-u^2/3}.
\]
The expansion near zero and the strict inequality
\(|\phi(t)|<1\) elsewhere give \(|\phi(t)|\leq e^{-ct^2}\) on \([-\pi,\pi]\)
for some \(c>0\). After rescaling, the integrand is bounded by
the integrable function \(e^{-cu^2}\). By dominated convergence
we can replace the first factor by its limit and extend the
integral to the real line with an error tending to zero.
Evaluating the Fourier transform of the Gaussian yields
\begin{equation}\label{eq:gauss-height}
 \begin{aligned}
 \sqrt n\,\Pr(S_n=m)&=G(m/\sqrt n)+o(1),\\
 G(x)&=\frac{1}{2\pi}\int_{\mathbb R}e^{-u^2/3-iux}\,du\\
     &=\sqrt{\frac{3}{4\pi}}\,e^{-3x^2/4}.
 \end{aligned}
\end{equation}
The error in this replacement is uniform in \(m\), since \(m\)
appears only in a phase of modulus one. On a bounded interval
of \(m/\sqrt n\), \(G\) is bounded away from zero, so the
relative error also tends to zero.

\paragraph*{Fixed \(k\) and the scale \(\sqrt L\).}
Set \(n=L+1\) and \(x=(k+1)/\sqrt n\). The factor \(1/\sqrt n\)
from the endpoint probability combines with the factor
\(3(k+1)/n\) in Eq.~\eqref{eq:sector-prob}. Thus, uniformly for
bounded \(x\),
\begin{equation}\label{eq:local-profile}
 \frac{D_{L,k}}{3^L}
 \sim\frac{3\sqrt3}{2\sqrt\pi}\,
       \frac{k+1}{(L+1)^{3/2}}e^{-3(k+1)^2/[4(L+1)]}.
\end{equation}
First keep \(k\) fixed and increase \(L\). The exponential tends
to one. At \(k=0\) we count the balanced words, recovering the
asymptotic form of the Motzkin numbers. Comparing any other
fixed \(k\) with \(k=0\) gives
\[
 \mathsf M_L\sim\frac{3\sqrt3}{2\sqrt\pi}\frac{3^L}{L^{3/2}},
 \qquad \frac{D_{L,k}}{\mathsf M_L}\longrightarrow k+1 .
\]
For example, on a sufficiently long chain each of the two sectors
at \(k=1\) has approximately twice the dimension of the balanced
sector. This explains the initial increase with \(k\).

Now let \(k\) increase on the scale of \(\sqrt L\). Substituting
\(k+1=x\sqrt{L+1}\) in Eq.~\eqref{eq:local-profile} gives
\[
 \frac{L D_{L,k}}{3^L}
 \sim\frac{L}{L+1}\,3xG(x).
\]
The factor \(L/(L+1)\) tends to one. This explains both axes
of Fig.~\ref{fig:collapse} and why the points for different \(L\)
approach the same curve \(F(x)=3xG(x)\). As \(x\) increases,
the falling Gaussian eventually outweighs the linear increase in
\(x\).

\paragraph*{Exact counts for finite chains.}
The points in Fig.~\ref{fig:collapse} can be obtained without any
Gaussian approximation. A nonnegative path ending at \(k\) must
arrive from \(k-1\) by an up, from \(k\) by a flat or from \(k+1\)
by a down. Removing this last step gives the recursion
\begin{equation}\label{eq:count-recursion}
 D_{L,k}=D_{L-1,k-1}+D_{L-1,k}+D_{L-1,k+1},
\end{equation}
with \(D_{0,0}=1\) and \(D_{L,k}=0\) outside \(0\leq k\leq L\).
For example, \(D_{6,2}=30+25+14=69\). The maxima for
\(L=6,20,100\) occur at \(k=1,3,7\), respectively.

\paragraph*{Could a larger sector occur at \(k\gg\sqrt L\)?}
The relative estimate in Eq.~\eqref{eq:local-profile} applies
only to bounded \(x\). We must still exclude a larger maximum
outside this range. We shall also use the following bound when
summing the work over all sectors in Appendix~\ref{app:dense-work}.

We first estimate the probability that the height after \(j\)
steps is \emph{at least} \(a\), where \(a\geq0\). For real \(t\),
\[
 \mathbb E[e^{tX_1}]=\frac{1+2\cosh t}{3}
             \leq\cosh t\leq e^{t^2/2}.
\]
The last inequality follows by comparing the Taylor coefficients
using \((2r)!\geq2^r r!\). Independence gives
\(\mathbb E[e^{tS_j}]\leq e^{jt^2/2}\). For \(t>0\), the event
\(S_j\geq a\) implies \(e^{tS_j}\geq e^{ta}\). Markov's inequality
therefore gives
\[
 \Pr(S_j\geq a)\leq e^{-ta}\mathbb E[e^{tS_j}]
                   \leq e^{-ta+jt^2/2}.
\]
Minimizing the exponent at \(t=a/j\) yields the bound
\(e^{-a^2/(2j)}\), which also holds trivially at \(a=0\).

To estimate the probability of ending \emph{exactly} at \(m\),
split the walk into two independent parts with sums \(Y\) and
\(Z\) over \(\lfloor n/2\rfloor\) and \(\lceil n/2\rceil\)
steps. If \(Y+Z=m\geq0\), at least one sum is at least \(m/2\).
Suppose it is \(Y\). Once \(Y=b\) is specified, \(Z\) must take
the single value \(m-b\). By Eq.~\eqref{eq:gauss-height}, the
probability of any one value of \(Z\) is at most \(C/\sqrt n\).
Hence
\[
 \begin{aligned}
 &\Pr(S_n=m,\ Y\geq m/2)\\
 &\quad=\sum_{b\geq m/2}\Pr(Y=b)\Pr(Z=m-b)\\
 &\quad\leq\frac{C}{\sqrt n}\Pr(Y\geq m/2).
 \end{aligned}
\]
The first group contains at most \(n\) steps. Substituting
\(a=m/2\) in the exponential bound therefore gives
\(\Pr(Y\geq m/2)\leq e^{-m^2/(8n)}\). Adding the analogous
bound with \(Y,Z\) interchanged and using symmetry for \(m<0\)
gives
\begin{equation}\label{eq:walk-tail}
 \Pr(S_n=m)\leq\frac{C'}{\sqrt n}\,e^{-m^2/(8n)}
\end{equation}
with \(C'\) independent of \(m,n\). By Eq.~\eqref{eq:sector-prob},
\(LD_{L,k}/3^L\) is thus bounded by a constant times
\(xe^{-x^2/8}\), which vanishes as \(x\to\infty\). In particular,
if \(k/L\to\alpha>0\), a single sector occupies an exponentially
small fraction of the full space.

\paragraph*{Locating the maximum.}
We can now find the largest sector by maximizing \(F\).
Indeed, the bound just derived confines the maximum to bounded
\(x\). There the rescaled dimensions converge uniformly to
\(F(x)\) on a grid with spacing \(1/\sqrt{L+1}\). Differentiating
gives
\[
 F'(x)=3G(x)(1-3x^2/2).
\]
Since \(G(x)>0\), the derivative changes sign from positive to
negative at \(x_\ast=\sqrt{2/3}\). At this point
\(F(x_\ast)=3/\sqrt{2\pi e}\). Thus
\[
 \frac{k_\ast+1}{\sqrt{L+1}}\longrightarrow\sqrt{\frac23},
 \qquad
 D_{\max}(L)\sim\frac{3}{\sqrt{2\pi e}}\frac{3^L}{L},
\]
as stated in Eq.~\eqref{eq:largest-scale}. For \(L=100\) the
estimate \(\sqrt{2(L+1)/3}-1\) gives \(7.21\), close to the
exact maximizing integer \(7\).

\paragraph*{Comparison with magnetization sectors.}
The largest magnetization block occurs at \(m=0\). Indeed
\(\mathsf T_{L,m}\) is symmetric in \(m\) and nonincreasing
for \(m\geq0\). This follows by induction from
\[
 \mathsf T_{L,m}-\mathsf T_{L,m+1}
  =\mathsf T_{L-1,m-1}-\mathsf T_{L-1,m+2}
\]
and the initial row \(\mathsf T_{0,m}=\delta_{m,0}\).
At any fixed \(m\), Eq.~\eqref{eq:gauss-height} gives
\(\mathsf T_{L,m}\sim G(0)3^L/\sqrt L\). Dividing the largest
sector dimension by this estimate at \(m=0\), and summing it
for the four magnetizations in Eq.~\eqref{eq:sum-reps}, gives
\[
 \frac{D_{\max}(L)}{\mathsf T_{L,0}}\sim\sqrt{\frac6{eL}},
 \qquad \frac{R_L}{3^L}\sim\frac{4G(0)}{\sqrt L}.
\]
Thus resolving reduced words within a magnetization block saves
a factor of order \(\sqrt L\) in the largest matrix dimension.

\paragraph*{A fixed number of sites outside the reduced word.}
Finally, let \(k=L-s\) and keep \(s\) fixed as \(L\) grows. The
walk now ends close to its greatest possible height. The bound
in Eq.~\eqref{eq:walk-tail} tells us that the fraction of states
is small, but how many states remain? We return to the exact
count by matched pairs in Eq.~\eqref{eq:app-explicit}.

With \(r\) pairs there are \(s-2r\) flats. Choosing their sites
and then arranging the non-flat steps gives the contribution
\[
 D^{(r)}_{L,L-s}=
 \binom{L}{s-2r}\frac{L-s+1}{L-s+r+1}
 \binom{L-s+2r}{r}.
\]
For \(r=0\) all \(s\) sites outside the reduced word contain flats.
There are \(\binom Ls\) ways to place them. Each additional pair
uses two sites that would otherwise be flats. At fixed \(s,r\)
the first binomial is of order \(L^{s-2r}\), the second is of
order \(L^r\), and the intervening factor tends to one. Thus each
successive value of \(r\) lowers the power of \(L\) by one.
Since \(0\leq r\leq\lfloor s/2\rfloor\), summing gives
\[
 D_{L,L-s}=\binom Ls+O(L^{s-1})\sim\frac{L^s}{s!}.
\]

We can now read off the entries of Table~\ref{tab:small-s}.
For \(s=0,1\) no pair is possible. For \(s=2\), either we place
two flats in \(\binom L2\) ways or we insert a peak \(ud\) at
one of \(L-1\) positions. At \(s=3\) a word with one pair also
has one flat. Removing the flat leaves \(L-2\) possible positions
for the peak. Reinserting the flat in any of \(L\) positions,
including between the up and down, gives \(L(L-2)\) words in
addition to the \(\binom L3\) words with three flats.

At \(s=4\) we can have two pairs for the first time. Summing
the contributions with \(r=0,1,2\) in this order gives
\[
 \begin{aligned}
 D_{L,L-4}
 &=\binom L4+\binom L2(L-3)+\frac{L(L-3)}2\\
 &=\binom L4+\frac{L^2(L-3)}2 .
 \end{aligned}
\]
On six sites the three contributions are \(15,45,9\), giving
\(69\) as in the last-step count above. Although configurations
with pairs are fewer at fixed \(s\) and large \(L\), they cannot
be discarded in solving the eigenvalue problem. The local move
\(ff\leftrightarrow ud\) connects configurations with consecutive
values of \(r\).

\subsection{Work required for dense diagonalization}
\label{app:dense-work}

Let \(W\) be the sum of \(d^3\) over the matrices of dimension
\(d\) that we diagonalize. This measures the leading work of a
dense eigensolver up to an algorithm-dependent constant.
A single matrix on the full space gives \(W_{\rm full}=27^L\).
For the other three rows of Table~\ref{tab:scale} we have
\begin{equation}\label{eq:cube-sums}
 \begin{aligned}
 W_{\rm mag}&=\sum_{m=-L}^{L}\mathsf T_{L,m}^3,\\
 W_{\rm sec}&=\sum_{k=0}^{L}(k+1)D_{L,k}^3,\\
 W_{\rm rep}&=D_{L,0}^3+D_{L,1}^3+2\sum_{k=2}^{L}D_{L,k}^3.
 \end{aligned}
\end{equation}
The first sum keeps all magnetizations, including both signs.
The second retains all \(k+1\) choices of reduced word. The third
uses the multiplicities of representatives in Eq.~\eqref{eq:sum-reps}.

In the first sum set \(y=m/\sqrt L\). In the other two set
\(x=(k+1)/\sqrt{L+1}\). The respective spacings are \(1/\sqrt L\)
and \(1/\sqrt{L+1}\). Replacing the rescaled dimensions by
\(G(y)\) and \(F(x)\) gives Riemann sums. Equations~\eqref{eq:walk-tail}
and~\eqref{eq:sector-prob} bound the tails by products of polynomials
and Gaussians. These are integrable, so we can extend the limits
to the full ranges and obtain
\begin{equation}\label{eq:work-limits}
 \begin{aligned}
 \frac{L W_{\rm mag}}{27^L}
 &\longrightarrow \int_{\mathbb R}G(y)^3\,dy
 =\frac{\sqrt3}{4\pi},\\
 \frac{L^2 W_{\rm sec}}{27^L}
 &\longrightarrow \int_0^\infty xF(x)^3\,dx
 =\frac{\sqrt3}{2\pi},\\
 \frac{L^{5/2}W_{\rm rep}}{27^L}
 &\longrightarrow 2\int_0^\infty F(x)^3\,dx
 =\frac{2\sqrt3}{\pi^{3/2}}.
 \end{aligned}
\end{equation}
The extra factor \(x\) in the second integral comes from
\(k+1=x\sqrt{L+1}\). In the last sum the two exceptions to the
factor of two, \(k=0,1\), contribute only \(O(27^L/L^{9/2})\).
The integrals follow by substituting \(v=9x^2/4\) in the
positive half-line integrals.

As a finite example, at \(L=20\) the largest sector occurs at
\(k=3\) and has dimension \(120\,870\,324\), about \(3.47\%\) of
\(3^{20}\). Evaluating Eq.~\eqref{eq:cube-sums} with the integer
counts gives
\[
 \frac{W_{\rm full}}{W_{\rm rep}}\simeq3411,\quad
 \frac{W_{\rm mag}}{W_{\rm rep}}\simeq23.2,\quad
 \frac{W_{\rm sec}}{W_{\rm rep}}\simeq2.19 .
\]
The last ratio isolates the saving from identifying equivalent
sectors after the reduced words have already been resolved.

\section{One flat step at \texorpdfstring{\(k=L-1\)}{k = L - 1}}
\label{app:one-flat}

We derive the quantization polynomials \(g_{\mathrm{ext}}(x)\)
and \(g_{\mathrm{int}}(x)\) in Eq.~\eqref{eq:one-polys}.
The left boundary fixes the shape of
the wavefunction at a trial energy. The right boundary selects the
allowed energies. We then count the bound states and prove that
the two families have no energy in common.

\subsection{How the boundary equations fix the amplitudes}
\label{app:one-ends}

Let \(H_1\) and \(H_2\) denote the extreme and interior
representatives in Eq.~\eqref{eq:one-matrices}, respectively.
As in Sec.~\ref{sec:one-result}, set \(x=1+c-E\) for \(H_c\).
Away from the ends, the amplitudes of an eigenstate
\(\sum_{j=1}^L\psi_j\ket j\) of energy \(E\) satisfy
\begin{equation}\label{eq:one-rec}
 \psi_{j+1}=2x\psi_j-\psi_{j-1}.
\end{equation}

At an endpoint there is only one possible hop. The flat at site
one removes the left penalty in both representatives. At site
\(L\) it removes the right penalty if there is one, leaving the
left penalty in either case. Thus the first and last rows of
Eq.~\eqref{eq:one-matrices} give
\begin{equation}\label{eq:one-rows}
 \begin{aligned}
 2E\psi_1&=(2c-1)\psi_1-\psi_2,\\
 2E\psi_L&=3\psi_L-\psi_{L-1}.
 \end{aligned}
\end{equation}

We can use the same recurrence at every site by introducing
two auxiliary amplitudes \(\psi_0,\psi_{L+1}\). They carry no
additional degrees of freedom. For example, at \(j=1\) the
recurrence would give
\[
 2E\psi_1=(2+2c)\psi_1-\psi_0-\psi_2.
\]
Comparing with the first line of Eq.~\eqref{eq:one-rows} gives
\(\psi_0=[(2+2c)-(2c-1)]\psi_1=3\psi_1\).
At the last site the same comparison gives
\(\psi_{L+1}=[(2+2c)-3]\psi_L=(2c-1)\psi_L\). Writing
\begin{equation}\label{eq:one-ghost}
 \psi_0=\alpha\psi_1,\qquad
 \psi_{L+1}=\beta\psi_L ,
\end{equation}
we obtain the following values. We include the reflected extreme
sector and the bulk alone for comparison.
\begin{center}
\small
\setlength{\tabcolsep}{5pt}
\begin{tabular}{@{}lccc@{}}
\toprule
Matrix & \(x\) & \(\alpha\) & \(\beta\)\\
\midrule
Bulk \(B\) & \(1-E\) & 1 & 1\\
Extreme \(d^{L-1}\) & \(2-E\) & 3 & 1\\
Extreme \(u^{L-1}\) & \(2-E\) & 1 & 3\\
Interior \(d^pu^q\) & \(3-E\) & 3 & 3\\
\bottomrule
\end{tabular}
\end{center}
For the bulk alone the diagonal of \(2B\) drops from two to
one at either end, giving the first row.

\subsection{Chebyshev polynomials and the spatial transfer matrix}
\label{app:one-transfer}

\paragraph*{Direct iteration.}
If \(\psi_1=0\), the left boundary gives \(\psi_0=0\) and the
recurrence forces every amplitude to vanish. We may therefore
set \(\psi_1=1\) before normalization. Starting with
\(\psi_0=\alpha\), successive applications of Eq.~\eqref{eq:one-rec}
give
\[
 \begin{aligned}
 \psi_2&=2x-\alpha,\\
 \psi_3&=(4x^2-1)-\alpha(2x),\\
 \psi_4&=(8x^3-4x)-\alpha(4x^2-1).
 \end{aligned}
\]
The polynomial multiplying \(-\alpha\) in each row is the first
polynomial in the preceding row. Both sequences obey
\[
 \mathsf U_{n+1}=2x\mathsf U_n-\mathsf U_{n-1},
 \qquad \mathsf U_{-1}=0,\quad\mathsf U_0=1 .
\]
The first two amplitudes agree with
\begin{equation}\label{eq:one-cheb}
 \psi_j=\mathsf U_{j-1}(x)-\alpha\mathsf U_{j-2}(x),
 \qquad 1\leq j\leq L+1 .
\end{equation}
Since the right side satisfies the same second-order recurrence,
the formula holds at every subsequent site. Both representatives
have \(\alpha=3\), which gives the amplitudes \(\phi_j(x)\) in
Eq.~\eqref{eq:one-state}.

\paragraph*{Transfer matrix.}
The same calculation can be performed for arbitrary initial data
by propagating two consecutive amplitudes together. Define
\[
 \mathcal T(x)=\begin{pmatrix}2x&-1\\1&0\end{pmatrix}.
\]
Then Eq.~\eqref{eq:one-rec} reads
\[
 \begin{pmatrix}\psi_{j+1}\\\psi_j\end{pmatrix}
 =\mathcal T(x)\begin{pmatrix}\psi_j\\\psi_{j-1}\end{pmatrix}
 =\mathcal T(x)^j\begin{pmatrix}\psi_1\\\psi_0\end{pmatrix}.
\]
Since \(\mathcal T^2=2x\mathcal T-I\), the powers of
\(\mathcal T\) obey the Chebyshev recurrence. Starting with
\(j=1\) and multiplying once per site gives
\begin{equation}\label{eq:one-transfer}
 \begin{aligned}
 \mathcal T^j&=\mathsf U_{j-1}\mathcal T-\mathsf U_{j-2}I\\
 &=\begin{pmatrix}
 \mathsf U_j &-\mathsf U_{j-1}\\
 \mathsf U_{j-1}&-\mathsf U_{j-2}
 \end{pmatrix}.
 \end{aligned}
\end{equation}
The second row gives
\(\psi_j=\mathsf U_{j-1}\psi_1-\mathsf U_{j-2}\psi_0\),
recovering Eq.~\eqref{eq:one-cheb}. This matrix propagates a
one-particle amplitude in space. Its construction requires no
assumption of integrability of the many-body chain.

\paragraph*{Quantization at the right end.}
After \(L\) steps the transfer matrix gives
\(\psi_{L+1}\) and \(\psi_L\). The right boundary condition
\(\psi_{L+1}=\beta\psi_L\) therefore requires
\begin{equation}\label{eq:one-quant}
 \begin{aligned}
 0&=\begin{pmatrix}1&-\beta\end{pmatrix}
       \mathcal T(x)^L\begin{pmatrix}1\\\alpha\end{pmatrix}\\
  &=\mathsf U_L-(\alpha+\beta)\mathsf U_{L-1}
                  +\alpha\beta\mathsf U_{L-2}.
 \end{aligned}
\end{equation}
Exchanging the two ends leaves this polynomial unchanged.
For \((\alpha,\beta)=(3,1)\) the last line is
\(g_{\mathrm{ext}}(x)\), while for \((3,3)\) it is
\(g_{\mathrm{int}}(x)\). This gives Eq.~\eqref{eq:one-polys}.

At fixed energy \(\psi_1\) determines
the entire state, so the eigenspace is one-dimensional. Each
real symmetric \(L\times L\) representative therefore has \(L\)
distinct energies. The corresponding \(x\)'s exhaust the roots
of Eq.~\eqref{eq:one-quant}.

Let \(g\) denote \(g_{\mathrm{ext}}\) for \(c=1\) and
\(g_{\mathrm{int}}\) for \(c=2\). Each polynomial has leading
term \(2^L x^L\). Substituting \(x=1+c-t/2\) and multiplying by
\((-1)^L\) gives a monic polynomial in \(t\) whose roots are the
eigenvalues of \(2H_c\). Hence
\begin{equation}\label{eq:one-char}
 \det(tI-2H_c)=(-1)^L g(1+c-t/2).
\end{equation}

\paragraph*{Three sites.}
For the reduced word \(du\), the flat can occupy any of the three
sites in \(fdu,dfu,duf\). The interior polynomial is
\[
 \begin{aligned}
 g_{\mathrm{int}}(x)&=\mathsf U_3-6\mathsf U_2+9\mathsf U_1\\
 &=2(2x-3)(2x^2-3x-1).
 \end{aligned}
\]
The energies are \(3/2\) and \((9\mp\sqrt{17})/4\). At \(x=3/2\)
the first three amplitudes are \(1,0,-1\), giving the normalized
state \((\ket{fdu}-\ket{duf})/\sqrt2\). At the two remaining roots
the last amplitude is \(4x^2-6x-1=1\). The states are proportional
to \(\ket{fdu}+(2x-3)\ket{dfu}+\ket{duf}\).

\subsection{Standing waves and states bound to the ends}
\label{app:one-bound}

We will now see that the positive boundary penalties can also bind the flat states to an end of
the chain. Consider the reduced word \(ddduu\). The configuration
\(ddfduu\) pays both penalties, since the first spin is \(d\) and
the last is \(u\). Moving the flat to the left end gives \(fddduu\)
and removes the first penalty. Moving it to the right end instead
gives \(ddduuf\) and removes the second. In the sector \(d^5\),
only the left end offers this reduction in energy.

When the flat lies in the bulk, the boundary terms contribute
\(c\) units of energy. Subtracting this constant from \(H_c\)
in Eq.~\eqref{eq:one-matrices} gives
\[
 H_1-I=B-P_1,\qquad H_2-2I=B-P_1-P_L.
\]
The subtraction leaves the eigenvectors unchanged. Relative to a
site in the bulk, the flat experiences an attractive potential of
unit strength at one end for \(H_1\) and at both ends for \(H_2\).
We now ask which eigenstates this attraction binds to the ends.

\paragraph*{Standing waves.}
The distinction between an extended state and a bound state can be
read off from the bulk recurrence. Substituting \(\psi_j=z^{j-1}\)
in Eq.~\eqref{eq:one-rec} gives
\[
 z^2-2xz+1=0,\qquad z_\pm=x\pm\sqrt{x^2-1}.
\]
For \(-1<x<1\), write \(x=\cos\theta\). The two roots
\(e^{\pm i\theta}\) describe waves travelling in opposite directions.
Their superposition with \(\psi_1=1\) and \(\psi_0=\alpha\) is
\begin{equation}\label{eq:one-waves}
 \psi_j=\frac{\sin(j\theta)-\alpha\sin[(j-1)\theta]}
                   {\sin\theta}.
\end{equation}
This is Eq.~\eqref{eq:one-cheb} written using
\(\mathsf U_n(\cos\theta)=\sin[(n+1)\theta]/\sin\theta\).
Since \(E=1+c-\cos\theta\), the standing-wave band is
\([1,3]\) for \(H_1\) and \([2,4]\) for \(H_2\). On a finite chain
the right boundary selects a discrete set of energies. Each band
refers to a particular family. For instance, the two starred
interior levels in Table~\ref{tab:one-six} lie inside the extreme
band but below the band of their own sectors.

For the bulk matrix \(B\) alone, \(\alpha=\beta=1\).
Equation~\eqref{eq:one-waves} then gives amplitudes proportional
to \(\cos[(j-1/2)\theta]\), and \(\psi_{L+1}=\psi_L\) gives
\(\theta=n\pi/L\), \(n=0,\ldots,L-1\). The \(n=0\) state is
constant. The largest eigenvalue of \(B\) is
\(1+\cos(\pi/L)<2\). Since \(H_c\leq B+cI\), no level can reach
or exceed the upper edge \(c+2\).

\paragraph*{How many levels lie below the band?}
The lower edge is \(E=c\). We can count all levels below it
without solving the quantization polynomials. Consider first \(H_1\).
Localizing the flat at site \(1\) costs \(1/2\) in bulk energy,
since only one hop is possible, and saves one unit of boundary
energy. Hence
\[
 \bra1(H_1-I)\ket1=\tfrac12-1=-\tfrac12 .
\]
The variational principle guarantees at least one eigenvalue
below \(1\). If there were two, we could take a nonzero linear
combination of their eigenvectors with zero amplitude at site
\(1\). Its expectation of \(H_1-I\) would still be negative.
Yet on such a vector only \(B\) contributes, and
Eq.~\eqref{eq:one-bulk} gives \(B\geq0\). Thus precisely one
level lies below the band.

For \(H_2\) take \(\ket v=a\ket1+b\ket L\). The endpoints
are nonadjacent for \(L\geq3\), so \(\bra1 B\ket L=0\) and
\[
 \bra v(H_2-2I)\ket v=-\tfrac12(|a|^2+|b|^2).
\]
Every normalized vector in this two-dimensional subspace has
mean energy \(3/2\). By the min--max principle at least two
eigenvalues lie below \(2\). Indeed, if only one did, we could
choose \(a,b\) to make \(\ket v\) orthogonal to its eigenvector.
The remaining eigenstates all have energy at least \(2\), so
no such \(\ket v\) could have mean energy \(3/2\).
A third level below \(2\) would allow us to cancel
both endpoint amplitudes, again contradicting \(B\geq0\).
There are therefore exactly two.

Finally, at \(E=c\) we have
\(x=1\). Using \(\mathsf U_n(1)=n+1\) in Eq.~\eqref{eq:one-polys}
gives \(g_{\mathrm{ext}}(1)=-2\) and
\(g_{\mathrm{int}}(1)=4(L-2)\), both nonzero in their respective
ranges of \(L\). All remaining levels lie strictly inside the band.

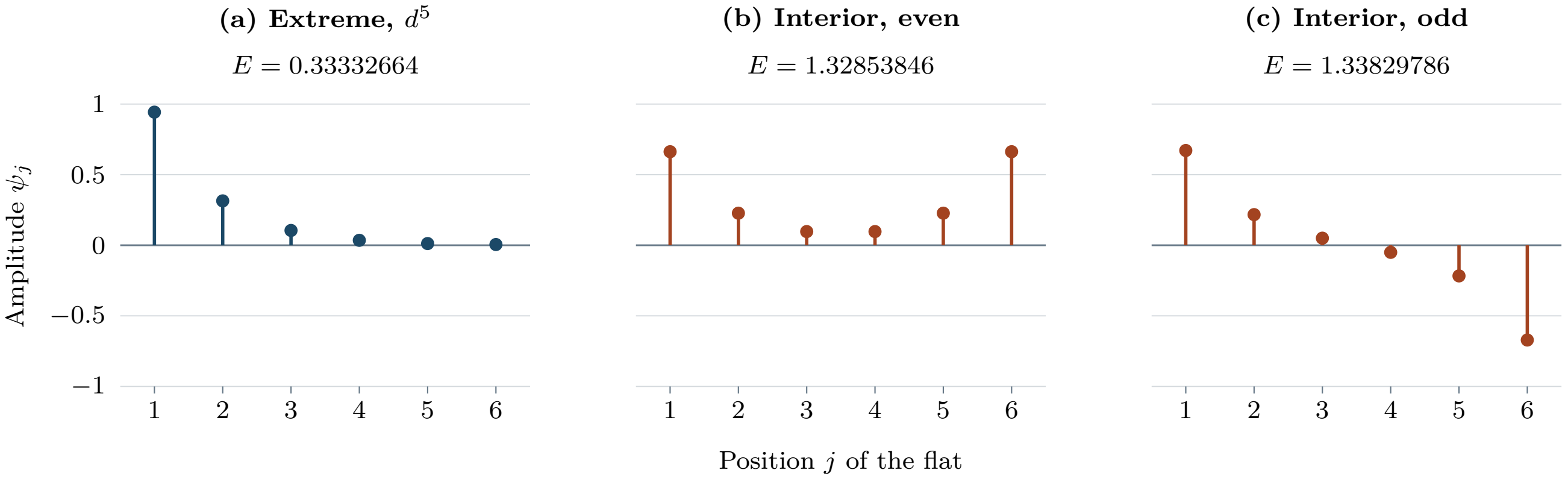
\begin{figure*}[t]
\centering
\begin{tikzpicture}[x=7.5mm,y=15.5mm,font=\footnotesize,inner sep=1pt]
  \newcommand{\edgepanel}[5]{%
    \begin{scope}[shift={(#1,0)}]
      \node at (3.5,1.60) {\textbf{#2}};
      \node at (3.5,1.28) {\(E=#3\)};
      \foreach \y in {-1,-0.5,0.5,1}
        \draw[baseink!28,line width=0.35pt] (0.5,\y)--(6.5,\y);
      \draw[baseink,line width=0.55pt] (0.5,0)--(6.5,0);
      \foreach \j in {1,...,6}{
        \draw[baseink,thin] (\j,-1)--(\j,-1.05);
        \node[below] at (\j,-1.08) {\(\j\)};
      }
      \foreach \amp [count=\j from 1] in {#5}{
        \draw[#4,line width=1.05pt] (\j,0)--(\j,\amp);
        \fill[#4] (\j,\amp) circle (2.05pt);
      }
    \end{scope}}
  \foreach \y in {-1,-0.5,0,0.5,1}
    \node[left] at (0.34,\y) {\(\y\)};
  \node[rotate=90] at (-0.99,0) {Amplitude \(\psi_j\)};
  \edgepanel{0}{(a) Extreme, \(d^5\)}{0.33332664}{pathink}{%
     0.942786572445,0.314274805383,0.104800317189,
     0.035060987484,0.012070110209,0.005172874712}
  \edgepanel{7.55}{(b) Interior, even}{1.32853846}{markink}{%
     0.662551283071,0.227204128489,0.096974642556,
     0.096974642556,0.227204128489,0.662551283071}
  \edgepanel{15.10}{(c) Interior, odd}{1.33829786}{markink}{%
     0.671099879357,0.217036570665,0.050200387659,
     -0.050200387659,-0.217036570665,-0.671099879357}
  \node at (11.05,-1.54) {Position \(j\) of the flat};
\end{tikzpicture}
\caption{Normalized wavefunctions at the three energies marked by
asterisks in Table~\ref{tab:one-six} for \(L=6\) and \(k=5\).
The dots give the signed amplitudes from Eq.~\eqref{eq:one-state},
with \(\psi_1>0\). (a) The flat is bound to the left end in the
\(d^5\) sector. Reversing the amplitudes gives its partner in \(u^5\).
In panels (b) and (c) the amplitudes at the two ends
have the same sign for the even state and opposite signs for the odd
state. Squaring the amplitudes would hide this sign change.}
\label{fig:one-bound-modes}
\end{figure*}

\paragraph*{Localization at a single end.}
For \(E<c\) we have \(x>1\). The roots \(z_\pm\) are now
positive reciprocals. Denote the smaller one by \(r\), so
\(0<r<1\) and \(2x=r+r^{-1}\). The two solutions
\(r^{j-1}\) and \(r^{-(j-1)}\) decay and grow, respectively,
as we move away from the left end.

To isolate the effect of this end, first let the chain extend
indefinitely to the right. Normalizability excludes the growing
solution. For the remaining solution \(\psi_j\propto r^{j-1}\),
the left boundary condition in Eq.~\eqref{eq:one-ghost} gives
\[
 \frac{\psi_0}{\psi_1}=\frac1r=3.
\]
The amplitude thus falls by a factor of three at each step.
Summing the geometric series gives the normalized amplitudes
and the energy
\[
 \psi_j=\frac{2\sqrt2}{3}\,3^{-(j-1)},\qquad
 E=1+c-\frac{r+r^{-1}}2=c-\frac23 .
\]
The probability of finding the flat at the first site alone is
\(8/9\). The amplitude decays as \(e^{-(j-1)/\xi}\) with
\(\xi=1/\ln 3\) in lattice units. The two limiting energies,
\(1/3\) and \(4/3\), are the same distance \(2/3\) below their
respective bands.

\paragraph*{The second boundary condition.}
On a finite chain the decaying solution alone would give
\(\psi_{L+1}/\psi_L=r<1\). The right boundary requires this
ratio to be \(1\) for \(H_1\) and \(3\) for \(H_2\).
We must therefore retain both solutions of the recurrence.

Consider \(H_2\) first. The two ends are equivalent, and reflection
of the flat position \(j\mapsto L+1-j\) exchanges \(r^{j-1}\)
and \(r^{L-j}\). The eigenstates of this position matrix can be
chosen even or odd under reflection. Their amplitudes are therefore
proportional to \(r^{j-1}+\sigma r^{L-j}\), with \(\sigma=+1\)
for the even state and \(\sigma=-1\) for the odd state. For each
parity the left boundary condition implies the right one. The
two parities need not give the same value of \(r\).

For \(H_1\) only the left end is attractive. Write
\(\psi_j=r^{j-1}+C r^{-(j-1)}\), up to normalization.
The right condition \(\psi_{L+1}=\psi_L\) gives
\[
 r^L+C r^{-L}=r^{L-1}+C r^{-(L-1)}.
\]
Hence \(C=r^{2L-1}\), so the second term is \(r^{2L-j}\).
Thus the amplitudes for both families take the form
\begin{equation}\label{eq:one-evanescent}
 \begin{aligned}
 \psi_j&\propto r^{j-1}+\sigma r^{N-j},\\
 (N,\sigma)&=
 \begin{cases}
 (2L,+1)&\text{for }H_1,\\
 (L,\pm1)&\text{for }H_2.
 \end{cases}
 \end{aligned}
\end{equation}
At the left end, \(\psi_0=3\psi_1\) now reads
\(r^{-1}+\sigma r^N=3(1+\sigma r^{N-1})\). Multiplication
by \(r\) yields the exact finite-chain equation
\begin{equation}\label{eq:one-r}
 1-3r=\sigma(3-r)r^N .
\end{equation}
For \(\sigma=+1\) the two sides cross in \((0,1/3)\).
For \(\sigma=-1\) their difference is positive at \(1/3\)
and negative just below \(1\), since it vanishes at \(1\)
with derivative \(2N-4>0\). The root in \((1/3,1)\) gives the
odd state. At \(r=1\) the odd combination itself vanishes.
The variational argument above rules out any further bound states.

\paragraph*{Finite-size splitting.}
On any closed interval about \(1/3\) in \((0,1)\), the right
side of Eq.~\eqref{eq:one-r} tends uniformly to zero as \(N\)
grows. Thus \(r\to1/3\). Writing \(r=1/3+\delta\) gives
\[
 -3\delta=\sigma(8/3-\delta)(1/3+\delta)^N.
\]
It follows first that \(\delta\) is exponentially small, so that
\(N\delta\to0\) and \(r^N=3^{-N}[1+o(1)]\). Substitution gives
\(\delta\sim-\sigma(8/9)3^{-N}\). Since
\(dE/dr=(r^{-2}-1)/2=4\) at \(r=1/3\), we obtain
\begin{equation}\label{eq:one-bound-energy}
 E=c-\tfrac23-\sigma\tfrac{32}{9}\,3^{-N}+o(3^{-N}).
\end{equation}
The extreme energy approaches \(1/3\) with a correction of
order \(3^{-2L}\). In the interior sectors the even state lies
below \(4/3\) and the odd state above it. Their separation is
\[
 E_{\mathrm{odd}}-E_{\mathrm{even}}
 =\tfrac{64}{9}\,3^{-L}+o(3^{-L}).
\]
The splitting vanishes as the two ends move apart.

\paragraph*{Counting the edge states.}
Figure~\ref{fig:one-bound-modes} shows three distinct profiles
for the two representatives at \(L=6\). How many eigenstates
of the spin chain do they describe? The state bound to the left end in
\(d^5\) has a partner bound to the right end in \(u^5\). Each of the four
interior reduced words \(duuuu,dduuu,ddduu,ddddu\) supports
both an even and an odd state. The three starred energies in
Table~\ref{tab:one-six} therefore account for \(2+4+4=10\)
orthogonal states.

For general \(L\), each extreme sector contributes one state
and each of the \(L-2\) interior sectors contributes two.
Thus the number of edge states in \(\mathcal W_{L,L-1}\) is
\[
 N_{\mathrm{edge}}(L)=2+2(L-2)=2L-2,\qquad L\geq2 .
\]
At \(L=2\) only the extreme pair occurs. The multiplicities
across sectors are exact at every finite \(L\). The exponentially
small splitting arises between the two parities within each
interior sector.

\subsection{Why the two spectra are disjoint}
\label{app:one-disjoint}

For \(L\geq3\), every interior energy is strictly greater than one.
Indeed, \(H_2-I=B+(I-P_1-P_L)\) is a sum of positive operators.
The kernel of \(B\) consists of constant vectors, and no nonzero
constant vector is supported on just the two ends. We now show
that no extreme energy above one can be shared with \(H_2\).

For the extreme matrix set \(t=2E\), \(y=4-t\). Normalize at
the right end by \(\psi_L=\psi_{L+1}=1\) and iterate backwards,
\(\psi_{j-1}=y\psi_j-\psi_{j+1}\). In particular
\(\psi_1=f(t)\) is a polynomial with integer coefficients. The
quantity
\[
 I_j=\psi_j^2+\psi_{j+1}^2-y\psi_j\psi_{j+1}
\]
is independent of \(j\), as follows by substituting the recurrence.
For an eigenvalue, \(I_L=2-y\) and \(\psi_0=3\psi_1\) gives
\(I_0=(10-3y)\psi_1^2\). Consequently
\begin{equation}\label{eq:one-invariant}
 f(2E)^2=\frac{E-1}{3E-1}\qquad(E>1).
\end{equation}
In particular \(0<|f(2E)|<1\) for every possible common energy.

Suppose that the two matrices shared an energy. The characteristic
polynomials of \(2H_1\) and \(2H_2\) are monic with integer
coefficients. Their monic greatest common divisor over the rationals
would have positive degree and, by Gauss's lemma, integer
coefficients. Let \(t_1,\ldots,t_s\) be its roots. Each \(t_i/2\)
is a common energy. The product
\(\prod_{i=1}^s f(t_i)\) is an integer, since it is a symmetric
polynomial with integer coefficients in the roots of a monic
integer polynomial. By Eq.~\eqref{eq:one-invariant} its absolute
value is strictly between zero and one, a contradiction.

\paragraph*{Exclusion of \(E=2\).}
This energy would require \(x=0\) in the extreme family. Since
\(\mathsf U_{2n}(0)=(-1)^n\) and \(\mathsf U_{2n+1}(0)=0\),
\(|g_{\mathrm{ext}}(0)|\) is two for even \(L\) and four for
odd \(L\). For the interior family it would require \(x=1\),
already excluded above. Thus no state at \(k=L-1\) contributes
to the eigenspace studied in Appendix~\ref{app:six-e2}.

\section{Six-site eigenstates at \texorpdfstring{\(E=2\)}{E = 2}}
\label{app:six-e2}

The seven states identified in Sec.~\ref{sec:six-counts} have the
same energy for two different reasons. For five of them the entire
energy comes from the boundaries. For the other two it comes from
the bulk.

\paragraph*{The five product states.}
Each interior sector at \(k=6\) contains just one word. The five
normalized states are
\begin{equation}\label{eq:six-e2-products}
 \ket{\phi_p}=\ket{d^p u^{6-p}},\qquad p=1,\ldots,5 .
\end{equation}
None of these words contains a flat or a peak \(ud\), so
\(\HB\ket{\phi_p}=0\). Each starts with \(d\) and ends with \(u\),
giving \(\Hend\ket{\phi_p}=2\ket{\phi_p}\). Their weights
\(m/2=3-p\) run from \(2\) to \(-2\). Equation~\eqref{eq:su2-action}
connects them into a spin-two quintet.

The same argument applies to every chain of length \(L\geq2\).
At \(k=L\), the \(L-1\) orthogonal product states
\(\ket{d^p u^{L-p}}\), \(1\leq p\leq L-1\), each have zero bulk
energy and receive one unit of energy from each boundary. They
form a spin-\((L-2)/2\) multiplet. Thus the multiplicity of \(E=2\)
is at least \(L-1\). Other sectors can contribute additional states,
as the balanced sector does at \(L=6\).

\paragraph*{The two balanced states.}
All 51 words in \(\HH_{0,0}\) have the same empty reduced word.
None can begin with \(d\) or end with \(u\), so \(\Hend\) vanishes
on this entire sector. To find the amplitudes \(c(w)\) of a state
\(\sum_w c(w)\ket w\), let \(N(w)\) be the set of words obtained
from \(w\) by a single move in Eq.~\eqref{eq:moves}. Each neighbor
\(v\) contributes \([c(w)-c(v)]/2\) to the amplitude at \(w\) after
applying \(\HB\). At energy two this gives
\begin{equation}\label{eq:six-e2-row}
 \bigl(|N(w)|-4\bigr)c(w)=\sum_{v\in N(w)}c(v).
\end{equation}

Row reduction leaves two free amplitudes, which we choose as
\(x=c(fffudf)\) and \(y=c(fffufd)\). Every solution is odd under
the reflection with spin inversion \(\mathcal R\) of
Eq.~\eqref{eq:rev-invert}. Thus the 13 words fixed by \(\mathcal R\)
have zero amplitude, and the other 38 words form 19 pairs with
opposite amplitudes. For example, the amplitude of \(fudfff\) is
\(-x\) since \(\mathcal R\ket{fffudf}=\ket{fudfff}\).

We list one word from each pair, grouping together words with
the same amplitude. For each set \(S=X,Y,Z\), define
\begin{equation}\label{eq:six-e2-sets}
 \ket S=\sum_{w\in S}(I-\mathcal R)\ket w .
\end{equation}
\begin{center}
\small\setlength{\tabcolsep}{4pt}
\begin{tabular}{@{}clc@{}}
\toprule
\(S\)& Representatives \(w\in S\) & \(c(w)\)\\
\midrule
\(X\)& \texttt{fffudf\quad fufffd\quad fuudfd\quad uffudd} & \(x\)\\
     & \texttt{uffdud\quad uufddf\quad uuddff\quad uduudd} & \\[2pt]
\(Y\)& \texttt{fffufd\quad fufudd\quad fufdud} & \(y\)\\
     & \texttt{fudufd\quad uffdff\quad uufdfd} & \\
     & \texttt{udffff\quad udfudf\quad ududff} & \\[2pt]
\(Z\)& \texttt{ffufdf\quad ufdfud} & \(z\)\\
\bottomrule
\end{tabular}
\end{center}

To see how \(z\) is fixed, consider \(ffufdf\in Z\). All five bonds
allow moves. Reading from left to right, the resulting words are
\(udufdf\), \(fuffdf\), \(fffudf\), \(ffudff\) and \(ffuffd\).
Equation~\eqref{eq:six-e2-row} therefore gives
\[
 (5-4)z=-y+0+x+0-y=x-2y .
\]
One can check all the equations at once by setting
\(M=2B_{6,0}-4I_{51}\). The moves give
\[
 M\ket X=-M\ket Z,\qquad M\ket Y=2M\ket Z .
\]
Hence \(x\ket X+y\ket Y+(x-2y)\ket Z\) lies in the kernel of \(M\)
for any \(x,y\). These vectors exhaust the two-dimensional kernel
found in Sec.~\ref{sec:six-counts}.

The three sets of pairs are disjoint, so \(\ket X,\ket Y,\ket Z\)
are mutually orthogonal with squared norms \(16,18,4\), respectively.
Choosing \((x,y)=(1,0)\) and \((2,5)\) and normalizing gives
\begin{equation}\label{eq:six-e2-balanced}
 \begin{aligned}
  \ket{\psi_1}&=\frac{\ket X+\ket Z}{\sqrt{20}},\\
  \ket{\psi_2}&=\frac{2\ket X+5\ket Y-8\ket Z}{\sqrt{770}} .
 \end{aligned}
\end{equation}
Their overlap vanishes since \(2(16)-8(4)=0\). Both sets of
generators in Eqs.~\eqref{eq:su2-action} and~\eqref{eq:su2-ext}
annihilate these two states. The two singlets and the quintet
in Eq.~\eqref{eq:six-e2-products} thus form an orthonormal basis
of the \(E=2\) eigenspace.

\section{Normalization of the angular momentum ladder operators}
\label{app:bulk-ladder}

Only one letter changes in Eq.~\eqref{eq:su2-bulk}. Why does the
amplitude depend on both \(p\) and \(q\)? Fix a common path \(\alpha\)
and write \(\ket p=\ket{\alpha,p,k-p}\), where \(k=p+q\).
Changing the last unmatched down into an up raises the magnetization
by two and hence the weight \(\mu=m/2\) by one. The \(k+1\) bulk
states form a single spin multiplet under the identification
\begin{equation}\label{eq:bulk-jmu}
 \ket p\longleftrightarrow\ket{j,\mu},\qquad
 j=\frac{p+q}{2},\qquad \mu=\frac{q-p}{2}.
\end{equation}
For a normalized state, the identity
\(J^-J^+=\mathbf J^2-J^z(J^z+1)\) gives the squared raising amplitude
\[
 b_p^2=\bigl\|J^+\ket{j,\mu}\bigr\|^2
 =j(j+1)-\mu(\mu+1)=(j-\mu)(j+\mu+1).
\]
Since \(j-\mu=p\) and \(j+\mu+1=q+1\), the positive square root
gives \(b_p=\sqrt{p(q+1)}\). The adjoint lowers the weight with
amplitude \(b_{p+1}=\sqrt{q(p+1)}\).

We can also see how the two ladders differ by returning to the
calculation preceding Eq.~\eqref{eq:su2-action}. The highest weight
occurs at \(p=0\) in the bulk (\(b_0=0\)) and at \(p=1\) in the
interior (\(c_1=0\)). The \(r=0\) term in the bulk sum therefore
adds \(k\) to the squared amplitude,
\[
 \begin{aligned}
  b_p^2&=\textstyle\sum_{r=0}^{p-1}(k-2r)\\
       &=k+\textstyle\sum_{r=1}^{p-1}(k-2r)=k+c_p^2,\quad 1\leq p\leq k-1 .
 \end{aligned}
\]
For \(k=4\), each column lists the raising amplitudes for the indicated
source word. A zero marks the highest weight and a dash marks a word
outside the interior family.

\par\smallskip
\noindent\begin{minipage}[b]{\columnwidth}
\centering\small\setlength{\tabcolsep}{4pt}
\begin{tabular}{@{}lccccc@{}}
\toprule
Reduced word & \(dddd\) & \(dddu\) & \(dduu\) & \(duuu\) & \(uuuu\)\\
\midrule
Weight \(m/2\) & \(-2\) & \(-1\) & \(0\) & \(1\) & \(2\)\\
Bulk \(b_p\) & \(2\) & \(\sqrt{6}\) & \(\sqrt{6}\) & \(2\) & \(0\)\\
Interior \(c_p\) & --- & \(\sqrt{2}\) & \(\sqrt{2}\) & \(0\) & ---\\
\bottomrule
\end{tabular}\par\vspace{5pt}
\end{minipage}
\par\smallskip
\noindent
For example, \(dduu\to duuu\) occurs in both ladders. Its squared
amplitude decreases from \(6\) to \(6-4=2\) when the spin changes
from two to one.

\paragraph*{Why the symmetry can be larger.}
By Eq.~\eqref{eq:bulk-factor}, every \(I_{D_{L,k}}\otimes X_k\)
commutes with \(\HB\). We could therefore give every allowed raising
step unit amplitude, using the same rule for all paths. For this
shift \(X^+\) and its adjoint \(X^-\), however,
\[
 [X^+,X^-]\ket 0=\ket 0,\qquad
 2J^z_{\mathrm{bulk}}\ket 0=k\ket 0 .
\]
For \(k>1\) this shift preserves the bulk energy but fails the
angular momentum commutator. Imposing the spin algebra fixes the
amplitudes. Theorem~\ref{thm:copy-group} gives the larger groups
of unitary rotations allowed by the bulk and open-chain Hamiltonians.

\par

\medskip
\begin{thebibliography}{99}
\setlength{\rightskip}{0pt plus 1em}
\bibitem{BCMNS}
S.~Bravyi, L.~Caha, R.~Movassagh, D.~Nagaj and P.~W.~Shor,
\emph{Criticality without frustration for quantum spin-1 chains},
\href{https://doi.org/10.1103/PhysRevLett.109.207202}{Phys.\ Rev.\ Lett.\
\textbf{109}, 207202 (2012)}, \arxiv{1203.5801}.
\bibitem{StanleyEC}
R.~P.~Stanley, \emph{Enumerative Combinatorics}, Vol.~2,
\href{https://doi.org/10.1017/CBO9780511609589}{Cambridge University
Press, Cambridge (1999)}, Exercises~6.37 and~6.38.
\bibitem{DS}
R.~Donaghey and L.~W.~Shapiro, \emph{Motzkin numbers},
\href{https://doi.org/10.1016/0097-3165(77)90020-6}{J.\ Combin.\
Theory Ser.\ A \textbf{23}, 291--301 (1977)}.
\bibitem{Movassagh}
R.~Movassagh, \emph{Entanglement and correlation functions of the quantum
Motzkin spin-chain}, \href{https://doi.org/10.1063/1.4977829}{J.\ Math.\ Phys.\
\textbf{58}, 031901 (2017)}, \arxiv{1602.07761}.
\bibitem{MS}
R.~Movassagh and P.~W.~Shor,
\emph{Supercritical entanglement in local systems: Counterexample to
the area law for quantum matter},
\href{https://doi.org/10.1073/pnas.1605716113}{Proc.\ Natl.\ Acad.\ Sci.\
USA \textbf{113}, 13278--13282 (2016)}, \arxiv{1408.1657}.
\bibitem{MGM}
V.~Menon, A.~Gu and R.~Movassagh,
\emph{Symmetries, correlation functions, and entanglement of general
quantum Motzkin spin-chains},
\href{https://doi.org/10.22331/q-2026-11-20-2279}{Quantum \textbf{10},
2279 (2026)}, \arxiv{2408.16070}.
\bibitem{Hastings}
M.~B.~Hastings, \emph{An area law for one-dimensional quantum systems},
\href{https://doi.org/10.1088/1742-5468/2007/08/P08024}{J.\ Stat.\
Mech.\ \textbf{2007}, P08024 (2007)}, \arxiv{0705.2024}.
\bibitem{DSBTK}
L.~Dell'Anna, O.~Salberger, L.~Barbiero, A.~Trombettoni and
V.~E.~Korepin, \emph{Violation of cluster decomposition and absence
of light cones in local integer and half-integer spin chains},
\href{https://doi.org/10.1103/PhysRevB.94.155140}{Phys.\ Rev.\ B
\textbf{94}, 155140 (2016)}, \arxiv{1604.08281}.
\bibitem{SKFredkin}
O.~Salberger and V.~Korepin, \emph{Entangled spin chain},
\href{https://doi.org/10.1142/S0129055X17500313}{Rev.\ Math.\ Phys.\
\textbf{29}, 1750031 (2017)}, \arxiv{1605.03842}
(\emph{Fredkin spin chain}).
\bibitem{SKRenyi}
F.~Sugino and V.~Korepin, \emph{R\'enyi entropy of highly entangled
spin chains}, \href{https://doi.org/10.1142/S021797921850306X}{Int.\
J.\ Mod.\ Phys.\ B \textbf{32}, 1850306 (2018)}, \arxiv{1806.04049}.
\bibitem{DellAnna}
L.~Dell'Anna, \emph{Long-distance entanglement in Motzkin and Fredkin
spin chains}, \href{https://doi.org/10.21468/SciPostPhys.7.4.053}{SciPost
Phys.\ \textbf{7}, 053 (2019)}, \arxiv{1904.05205}.
\bibitem{DBT}
L.~Dell'Anna, L.~Barbiero and A.~Trombettoni, \emph{Dynamics and
correlations in Motzkin and Fredkin spin chains},
\href{https://doi.org/10.1088/1742-5468/ab5703}{J.\ Stat.\ Mech.\
\textbf{2019}, 124025 (2019)}, \arxiv{1906.09515}.
\bibitem{ZAK}
Z.~Zhang, A.~Ahmadain and I.~Klich, \emph{Novel quantum phase
transition from bounded to extensive entanglement},
\href{https://doi.org/10.1073/pnas.1702029114}{Proc.\ Natl.\ Acad.\
Sci.\ USA \textbf{114}, 5142--5146 (2017)}, \arxiv{1606.07795}.
\bibitem{SUZKKK}
O.~Salberger, T.~Udagawa, Z.~Zhang, H.~Katsura, I.~Klich and
V.~Korepin, \emph{Deformed Fredkin spin chain with extensive
entanglement}, \href{https://doi.org/10.1088/1742-5468/aa6b1f}{J.\
Stat.\ Mech.\ \textbf{2017}, 063103 (2017)}, \arxiv{1611.04983}.
\bibitem{UK}
T.~Udagawa and H.~Katsura, \emph{Finite-size gap, magnetization,
and entanglement of deformed Fredkin spin chain},
\href{https://doi.org/10.1088/1751-8121/aa85b5}{J.\ Phys.\ A:
Math.\ Theor.\ \textbf{50}, 405002 (2017)}, \arxiv{1701.00346}.
\bibitem{BDTK}
L.~Barbiero, L.~Dell'Anna, A.~Trombettoni and V.~E.~Korepin,
\emph{Haldane topological orders in Motzkin spin chains},
\href{https://doi.org/10.1103/PhysRevB.96.180404}{Phys.\ Rev.\ B
\textbf{96}, 180404(R) (2017)}, \arxiv{1701.05878}.
\bibitem{ALM}
R.~Andrei, M.~Lemm and R.~Movassagh, \emph{The spin-one Motzkin
chain is gapped for any area weight \(t<1\)}, \arxiv{2204.04517} (2022).
\bibitem{WL}
F.~Wang and M.~Lemm, \emph{All colored Motzkin chains are gapped
for any area weight \(t<1\)}, \arxiv{2612.00117} (2026).
\bibitem{SP}
F.~Sugino and P.~Padmanabhan,
\emph{Area law violations and quantum phase transitions in modified
Motzkin walk spin chains},
\href{https://doi.org/10.1088/1742-5468/aa9dcb}{J.\ Stat.\ Mech.\
\textbf{2018}, 013101 (2018)}, \arxiv{1710.10426}.
\bibitem{SPK}
F.~Sugino, P.~Padmanabhan and V.~Korepin,
\emph{Highly entangled quantum spin chains and their semigroup extensions},
\href{https://doi.org/10.22323/1.340.0319}{PoS(ICHEP2018)319 (2019)}.
\bibitem{PSK}
P.~Padmanabhan, F.~Sugino and V.~Korepin,
\emph{Quantum phase transitions and localization in semigroup Fredkin
spin chain},
\href{https://doi.org/10.1007/s11128-019-2180-2}{Quantum Inf.\ Process.\
\textbf{18}, 69 (2019)}, \arxiv{1804.00978}.
\bibitem{CFW}
X.~Chen, E.~Fradkin and W.~Witczak-Krempa,
\emph{Gapless quantum spin chains: Multiple dynamics and conformal
wavefunctions},
\href{https://doi.org/10.1088/1751-8121/aa8dbc}{J.\ Phys.\ A: Math.\
Theor.\ \textbf{50}, 464002 (2017)}, \arxiv{1707.02317}.
\bibitem{ABSlow}
K.~Adhikari and K.~S.~D.~Beach, \emph{Slow dynamics of the Fredkin
spin chain}, \href{https://doi.org/10.1103/PhysRevB.104.115149}{Phys.\
Rev.\ B \textbf{104}, 115149 (2021)}, \arxiv{2011.07110}.
\bibitem{ABDeform}
K.~Adhikari and K.~S.~D.~Beach, \emph{Deforming the Fredkin spin
chain away from its frustration-free point},
\href{https://doi.org/10.1103/PhysRevB.99.054436}{Phys.\ Rev.\ B
\textbf{99}, 054436 (2019)}, \arxiv{1805.00532}.
\bibitem{MSGV}
C.~McCarthy, H.~Singh, S.~Gopalakrishnan and R.~Vasseur,
\emph{Subdiffusive transport in the Fredkin dynamical universality
class}, \href{https://doi.org/10.1103/PhysRevB.111.184317}{Phys.\
Rev.\ B \textbf{111}, 184317 (2025)}, \arxiv{2407.11110}.
\bibitem{SalPK}
O.~Salberger, P.~Padmanabhan and V.~Korepin,
\emph{Non-interacting Motzkin chain -- Periodic boundary conditions},
\arxiv{1809.00709} (2018).
\bibitem{TSHK}
B.~Tong, O.~Salberger, K.~Hao and V.~Korepin,
\emph{Shor--Movassagh chain leads to unusual integrable model},
\href{https://doi.org/10.1088/1751-8121/ac1f3f}{J.\ Phys.\ A: Math.\
Theor.\ \textbf{54}, 394002 (2021)}, \arxiv{2009.10368}.
\bibitem{HSK}
K.~Hao, O.~Salberger and V.~Korepin,
\emph{Exact solution of the quantum integrable model associated with the
Motzkin spin chain},
\href{https://doi.org/10.1007/JHEP08(2023)009}{J. High Energy Phys.\
\textbf{08} (2023) 009}, \arxiv{2202.07647}.
\bibitem{Fan}
W.-M.~Fan, K.~Hao, Y.-Y.~Chen, X.-H.~Wang, K.~Zhang and V.~Korepin,
\emph{Integrability landscape of Motzkin spin chains},
\href{https://doi.org/10.1103/t54v-hs7v}{Phys.\ Rev.\ B \textbf{114},
295124 (2026)}, \arxiv{2612.00796}.
\bibitem{SW}
S.~Sengoku and H.~Watanabe,
\emph{Absence of nontrivial local conserved quantities in a class
of \(U(1)\)-symmetric spin-1 chains}, \arxiv{2608.17548} (2026).
\bibitem{Pronko}
A.~G.~Pronko, \emph{Periodic Motzkin chain: Ground states and symmetries},
\href{https://doi.org/10.1016/j.nuclphysb.2025.116963}{Nucl.\ Phys.\ B
\textbf{1017}, 116963 (2025)}, \arxiv{2504.00835}.
\bibitem{SKB}
A.~Srinivasan, R.~Kundu and A.~C.~Balram,
\emph{MacMahon necklaces meet Motzkin spin chains},
\arxiv{2612.18751} (2026).
\bibitem{RP}
J.~Richter and A.~Pal, \emph{Anomalous hydrodynamics in a class
of scarred frustration-free Hamiltonians},
\href{https://doi.org/10.1103/PhysRevResearch.4.L012003}{Phys.\ Rev.\
Research \textbf{4}, L012003 (2022)}, \arxiv{2107.13612}.
\bibitem{MM}
S.~Moudgalya and O.~I.~Motrunich,
\emph{Hilbert space fragmentation and commutant algebras},
\href{https://doi.org/10.1103/PhysRevX.12.011050}{Phys.\ Rev.\ X
\textbf{12}, 011050 (2022)}, \arxiv{2108.10324}, footnote~5.
\bibitem{BH}
G.~Benkart and T.~Halverson, \emph{Motzkin algebras},
\href{https://doi.org/10.1016/j.ejc.2013.09.010}{European J.\ Combin.\
\textbf{36}, 473--502 (2014)}, \arxiv{1106.5277}.
\bibitem{JY}
V.~F.~R.~Jones and J.~Yang, \emph{Motzkin algebras and the \(A_n\)
tensor categories of bimodules},
\href{https://doi.org/10.1142/S0129167X21500774}{Int.\ J.\ Math.\
\textbf{32}, 2150077 (2021)}, \arxiv{2008.04487}.
\end{thebibliography}
\end{document}